\documentclass[
 reprint,
 amsmath,amssymb,
 aps,pre,
 showpacs,showkeys,
 floatfix,
]{revtex4-1}

\usepackage{graphicx}
\usepackage{dcolumn}
\usepackage{bm}
\usepackage{mathrsfs}
\usepackage{epstopdf}
\usepackage{tikz}
\graphicspath{{figures/}}

\begin{document}

\title{Exact physical spectra of breathers and rogue waves in a reverse-space nonlocal nonlinear Schr\"{o}dinger equation}

\author{Xue-Jiao Cheng}
\author{Xiu-Bin Wang}
\thanks{Corresponding author. E-mail addresses: xiubinwang@163.com, xbwang@cumt.edu.cn}
\affiliation{School of Mathematics and Jiangsu Center for Applied Mathematics, China University of Mining and Technology, Xuzhou 221116, People's Republic of China}

\date{\today}

\begin{abstract}
We investigate modulational instability (MI) and the physical spectra of breathers and rogue waves in a reverse-space nonlocal nonlinear Schr\"odinger equation. We derive the MI regions for both nonlinear signs and specialize the algebraic relation between the Lax root differences and the MI dispersion relation to the reverse-space reduction. For the focusing case, a reduction-compatible Darboux transformation and residue calculus give the exact discrete spectra of Akhmediev breathers (ABs) and continuous spectra of Kuznetsov--Ma-like (KM-like) waves. The nondegenerate KM-like branch is not strictly periodic in time; a KM solution with a strictly periodic envelope is recovered in an even-symmetric reduction. We relate rogue-wave spectral degeneracy to long-wavelength MI and derive the exact continuous spectra of two first-order rogue waves. The complex poles determine exponential spectral decay scales, while interference between the even and odd parts of the normalized field explains single-component spectral asymmetry. The combined spectral amplitude remains even under the reflection constraint. Different spatial tails produce distinct low-wavenumber spectral behaviors. Independent numerical Fourier integration confirms the new spectral formulas for representative solutions.
\end{abstract}

\pacs{02.30.Ik, 05.45.Yv.}
\keywords{Reverse-space nonlocal nonlinear Schr\"odinger equation; Modulational instability; Akhmediev breathers; Kuznetsov--Ma solitons; Rogue waves; Exact physical spectra; Spectral symmetry.}
\maketitle

\section{Introduction}

The nonlinear Schr\"odinger (NLS) equation is a basic model for nonlinear wave propagation, and the integrability of its scalar focusing form was established by Zakharov and Shabat \cite{ZVABS-1972}. NLS-type equations describe wave propagation in nonlinear optics, water waves, and Bose--Einstein condensates \cite{Kibler-2010,Peregrine-1983,Frantzeskakis-2010}. Breathers and rogue waves are important localized structures in NLS systems. Rogue waves have been observed in the ocean \cite{Dysthe-2008} and in optical systems \cite{Solli-2007,Kibler-2010}; related experiments have also been performed in a water-wave tank \cite{Chabchoub-2011}. The Peregrine wave is localized in both space and time. It can be obtained as a limiting form of breather solutions \cite{Peregrine-1983,AkhmedievKorneev-1986,Akhmediev-1987}. Higher-order rogue waves and their dynamics have also been studied \cite{Akhmediev-2009,OhtaYang-2012}.

Modulational instability (MI) is a key mechanism for the formation of localized waves on a continuous-wave background \cite{Bespalov1966,Benjamin1967}. Small perturbations can grow within certain wavenumber bands and develop into breather structures. The nonlinear stage of MI on a plane-wave background has been studied in the focusing NLS equation \cite{ZakharovGelash-2013}, and MI and rogue waves on periodic standing-wave backgrounds have also been investigated \cite{ChenPelinovsky-2020}.

Nonlocal integrable NLS equations have attracted much attention because their nonlinear terms couple wave fields at different spatial points. Ablowitz and Musslimani introduced the reverse-space nonlocal NLS equation \cite{AblowitzMusslimani-2013},
\begin{equation*}
    iq_t(x,t)+\frac{1}{2}q_{xx}(x,t)
    +\sigma q^2(x,t)q^*(-x,t)=0,
\end{equation*}
where $\sigma=\pm1$ denotes the nonlinear sign and the asterisk represents complex conjugation. The nonlinear term couples the fields at $x$ and $-x$. It generally produces a complex $\mathcal{PT}$-symmetric potential. Ablowitz and Musslimani later developed its inverse scattering theory and the symmetry relations of the scattering data \cite{AblowitzMusslimani-2016}. They also extended nonlocal reductions to reverse-time and reverse-space-time integrable systems \cite{AblowitzMusslimani-2017}. Further studies considered transformations between local and nonlocal equations \cite{YangYang-2018}, rogue waves in nonlocal $\mathcal{PT}$-symmetric systems \cite{YangYang-2019,YangYang-2020}, and multisoliton solutions \cite{Yang-2019}.

In 2018, Yang proposed another integrable reverse-space nonlocal NLS equation with a real and even nonlinear potential \cite{Yang-2018}. This equation was derived by imposing a reflection reduction on the two-component Manakov system \cite{Manakov-1974},
\begin{equation*}
\begin{aligned}
    iu_t+\frac{1}{2}u_{xx}+\sigma(|u|^2+|v|^2)u&=0,\\
    iv_t+\frac{1}{2}v_{xx}+\sigma(|u|^2+|v|^2)v&=0.
\end{aligned}
\end{equation*}
Under the spatial reflection reduction
\begin{equation*}
    v(x,t)=u(-x,t),
\end{equation*}
the system reduces to
\begin{equation}
\begin{aligned}
&iu_t(x,t)+\frac{1}{2}u_{xx}(x,t)\\
&+\sigma\left[|u(x,t)|^2+|u(-x,t)|^2\right]u(x,t)=0.
\end{aligned}
\label{eq:reverse-space-nls}
\end{equation}
Here, $u(x,t)$ is a complex wave field, and $\sigma=1$ and $\sigma=-1$ correspond to focusing and defocusing nonlinearities, respectively. Unlike the Ablowitz--Musslimani equation, Eq.~\eqref{eq:reverse-space-nls} has a real nonlinear potential,
\begin{equation*}
    V(x,t)=\sigma\left[|u(x,t)|^2+|u(-x,t)|^2\right],
\end{equation*}
which satisfies $V(-x,t)=V(x,t)$. The reduction links the two components of the Manakov system through spatial reflection and gives Eq.~\eqref{eq:reverse-space-nls} a clear physical interpretation.

Several studies have investigated Eq.~\eqref{eq:reverse-space-nls}. Yang derived its soliton and multisoliton solutions and studied the associated scattering-data symmetries \cite{Yang-2018}. Charalampidis et al. examined the stability of trapped solitary waves in a generalized model with a nonlocal nonlinear self-interaction potential and an arbitrary nonlinear power \cite{Charalampidis-2022}. Its cubic case corresponds, after rescaling, to the focusing form of Eq.~\eqref{eq:reverse-space-nls}; the stability analysis there concerns trapped solutions rather than plane-wave MI. Wu developed a Riemann--Hilbert approach based on the $t$-part of the Lax pair \cite{Wu-2023}. Khare and Saxena obtained additional exact solutions of nonlocal NLS models, including Yang's equation \cite{KhareSaxena-2024}. Wang and He constructed higher-order rogue waves using multiple and generalized Darboux transformations \cite{WangHe-2024}.

Physical spectra, obtained by spatial Fourier transformation, characterize the wavenumber content of wave fields. They differ from Lax spectra, which characterize the spectral parameters of an integrable system. Previous studies connected baseband MI with rogue-wave existence \cite{Baronio-2015}. For the Manakov system, researchers have studied MI and the existence conditions of nondegenerate Akhmediev breathers (ABs) \cite{Liu-2022}, as well as nondegenerate Kuznetsov--Ma solitons (KMSs) and their physical spectra \cite{Che-2022}. Exact physical spectra of ABs, KMSs, and Peregrine waves have been derived for the scalar NLS equation \cite{Karjanto-2023}. Analytical spectra of rogue waves have also been obtained for the Manakov system \cite{ChenLiu-2024}. In vector NLS systems with self-steepening, both individual-component and total spectra can become asymmetric \cite{WangLiu-2024}.

Although Lax spectral differences and MI have been related for vector NLS systems \cite{DegasperisLombardoSommacal-2018,LingZhao-2019}, and asymmetric component spectra with symmetric combined AB spectra have been reported for the Manakov system \cite{ChenLiuYaoZhaoAkhmediev-2021}, the corresponding spectral conditions and physical spectra under the reverse-space reduction remain insufficiently explored. In particular, the additional constraints imposed by the reflection-compatible DT and the common origin of the different low-wavenumber behaviors require clarification.

In this work, we derive the MI conditions for both focusing and defocusing cases and specialize the Lax--MI relation to the reflection-constrained background. This relation connects the AB spectral conditions, the imaginary-wavenumber continuation for KM-like waves, and the long-wavelength limit associated with rogue-wave degeneracy. Using a reduction-compatible Darboux transformation, we obtain the exact discrete spectra of ABs and the exact continuous spectra of nondegenerate KM-like waves. We distinguish this branch from the KM solution with a strictly periodic envelope recovered by an even-symmetric reduction. We also derive the spectra of two first-order rogue waves.

We then examine the physical consequences of the reflection constraint. The complex poles determine characteristic exponential decay scales, and the even--odd spectral interference explains the asymmetry of individual spectra and the symmetry of the combined amplitude. The spatial far-field behavior determines the different types of low-wavenumber spectra. We verify the analytical spectral formulas through independent numerical Fourier integration for representative solutions.

The remainder of this paper is organized as follows. Section~II presents the MI analysis of continuous-wave backgrounds. Section~III classifies fundamental breathers and establishes the unified Lax--MI relation. Section~IV investigates the existence conditions and exact discrete spectra of ABs. Section~V studies nondegenerate KM-like solutions, an even-symmetric KM branch with a strictly periodic envelope, and their continuous spectra. Section~VI examines rogue-wave spectral degeneracy, exact continuous spectra, spectral asymmetry, and numerical verification.

\section{Modulational instability of continuous waves}
We investigate the modulational instability of continuous waves in Eq.~\eqref{eq:reverse-space-nls} using standard linear stability analysis. Its continuous-wave solution is given by
\begin{equation}
u_0(x,t)=ce^{i(ax+bt)}.
\label{eq:2.1}
\end{equation}
Here, $a$, $b$, and $c$ are real parameters representing the wavenumber, frequency, and amplitude, respectively. Throughout this work, $c>0$ is assumed, since a negative amplitude can be absorbed into a constant phase and the normalized field requires a nonzero background. These parameters satisfy
\begin{equation*}
b=-\frac{a^2}{2}+2\sigma c^2.
\end{equation*}

We introduce a small perturbation to the plane-wave solution in Eq.~\eqref{eq:2.1}:
\begin{equation}
u(x,t)=[1+\eta(x,t)]u_0(x,t),
\label{eq:2.2}
\end{equation}
where $|\eta(x,t)|\ll 1$. The perturbation satisfies a linearized equation. We express it as a superposition of Fourier modes:
\begin{equation}
\eta(x,t)=f_+(t)e^{iQx}+f_-(t)e^{-iQx}.
\label{eq:2.3}
\end{equation}
Here, $Q\in\mathbb{R}$ is the perturbation wavenumber. In the two-component formulation, the normalized perturbations satisfy $\eta_1(x,t)=\eta(x,t)$ and $\eta_2(x,t)=\eta(-x,t)$. Thus, their Fourier coefficients satisfy $f_{1\pm}=f_\pm$, $f_{2+}=f_{1-}$ and $f_{2-}=f_{1+}$. For $Q\neq0$, the perturbation has four real degrees of freedom. The linearized system can be written as
\begin{equation*}
i\mathbf{f}_t=M\mathbf{f},
\end{equation*}
where
\begin{equation*}
\mathbf{f}=
\left(
f_{1+},f_{1-}^*,f_{2+},f_{2-}^*
\right)^T.
\end{equation*}
The corresponding $4\times4$ matrix is
\begin{widetext}
\begin{equation}
M=
\begin{pmatrix}
\frac{Q^2}{2}+aQ-\sigma c^2
&-\sigma c^2
&-\sigma c^2
&-\sigma c^2\\
\sigma c^2
&-\frac{Q^2}{2}+aQ+\sigma c^2
&\sigma c^2
&\sigma c^2\\
-\sigma c^2
&-\sigma c^2
&\frac{Q^2}{2}-aQ-\sigma c^2
&-\sigma c^2\\
\sigma c^2
&\sigma c^2
&\sigma c^2
&-\frac{Q^2}{2}-aQ+\sigma c^2
\end{pmatrix}
\label{eq:2.4}
\end{equation}
\end{widetext}

The physical perturbation space is the real fixed space of the antilinear involution $\mathcal{C}\mathbf f=J\overline{\mathbf f}$, where $J$ reverses the order of the four entries. Indeed, the reflection constraint gives $\mathbf f=(f_+,f_-^*,f_-,f_+^*)^T$. The real matrix $M$ satisfies $JMJ=-M$, so the evolution generator $-iM$ commutes with $\mathcal C$. Every complex four-vector is a sum $\mathbf f_1+i\mathbf f_2$ of two vectors fixed by $\mathcal C$. Thus, the matrix evolution is the complexification of the allowed real perturbation system, and its exponential growth rates apply to the reverse-space reduction.

For a given $Q$, we consider exponential modes proportional to $e^{-i\Omega t}$, where $\Omega$ is an eigenvalue of $M$. A nontrivial exponential mode requires
\begin{equation}
\det(M-\Omega I)=0.
\label{eq:2.5}
\end{equation}
This gives the quartic dispersion relation
\begin{equation}
\begin{aligned}
&\Omega^4-\frac{Q^2}{2}
\left(Q^2+4a^2-4\sigma c^2\right)\Omega^2\\
&+\frac{Q^4}{16}
\left(Q^2-4a^2\right)
\left(Q^2-4a^2-8\sigma c^2\right)=0.
\end{aligned}
\label{eq:2.6}
\end{equation}
Solving for $\Omega^2$, we obtain
\begin{equation}
\Omega_\pm^2=Q^2[a^2-\sigma c^2+\frac{Q^2}{4}\pm\sqrt{c^4-4\sigma a^2c^2+a^2Q^2}].
\label{eq:2.7}
\end{equation}
The subscripts $+$ and $-$ denote the two dispersion branches.

The exponential MI growth rate is defined as
\begin{equation}
G(Q)=\max_{\ell=1,\ldots,4}
\left|\operatorname{Im}\Omega_\ell(Q)\right|,
\label{eq:2.8}
\end{equation}
where $\Omega_\ell$ are the four roots of Eq.~\eqref{eq:2.6}. At defective eigenvalues, polynomial factors in $t$ may also occur.

We now examine the focusing and defocusing cases separately.

\subsection*{Focusing case: $\sigma=1$}

For $\sigma=1$, Eq.~\eqref{eq:2.7} becomes
\begin{equation}
\Omega_\pm^2=Q^2[a^2-c^2+\frac{Q^2}{4}\pm\sqrt{c^4-4a^2c^2+a^2Q^2}].
\label{eq:2.9}
\end{equation}

The stability properties depend on the background wavenumber $a$. We consider four cases:

\begingroup
\setlength{\abovedisplayskip}{4pt}
\setlength{\belowdisplayskip}{4pt}

\renewcommand{\labelenumi}{\textbf{(\Roman{enumi})}}
\setlength{\leftmargini}{2.3em}

\begin{enumerate}
\setlength{\itemsep}{5pt}
\setlength{\parsep}{0pt}

\item \textbf{$0\leq |a|\leq |c|/2$.}

For $0<Q^2<4a^2+8c^2$, at least one of
$\Omega_+^2$ and $\Omega_-^2$ is negative.
For $Q^2\geq4a^2+8c^2$, both branches
are nonnegative.

\item \textbf{$|c|/2<|a|<|c|/\sqrt{2}$.}

The dispersion branches satisfy
\[
\begin{aligned}
0<Q^2<4c^2-\frac{c^4}{a^2}
&:\quad \Omega_\pm^2\notin\mathbb{R},\\
4c^2-\frac{c^4}{a^2}\leq Q^2<4a^2
&:\quad \Omega_\pm^2<0,\\
4a^2\leq Q^2<4a^2+8c^2
&:\quad \Omega_+^2\geq0,\ \Omega_-^2<0,\\
Q^2\geq4a^2+8c^2
&:\quad \Omega_\pm^2\geq0.
\end{aligned}
\]

\item \textbf{$|a|=|c|/\sqrt{2}$.}

The dispersion branches satisfy
\[
\begin{aligned}
0<Q^2<2c^2
&:\quad \Omega_\pm^2\notin\mathbb{R},\\
Q^2=2c^2
&:\quad \Omega_\pm^2=0,\\
2c^2<Q^2<4a^2+8c^2
&:\quad \Omega_+^2>0,\ \Omega_-^2<0,\\
Q^2\geq4a^2+8c^2
&:\quad \Omega_\pm^2\geq0.
\end{aligned}
\]

\item \textbf{$|a|>|c|/\sqrt{2}$.}

The dispersion branches satisfy
\[
\begin{aligned}
0<Q^2<4c^2-\frac{c^4}{a^2}
&:\quad \Omega_\pm^2\notin\mathbb{R},\\
4c^2-\frac{c^4}{a^2}\leq Q^2\leq4a^2
&:\quad \Omega_\pm^2\geq0,\\
4a^2<Q^2<4a^2+8c^2
&:\quad \Omega_+^2>0,\ \Omega_-^2<0,\\
Q^2\geq4a^2+8c^2
&:\quad \Omega_\pm^2\geq0.
\end{aligned}
\]

\end{enumerate}
\endgroup

\subsection*{Defocusing case: $\sigma=-1$}

For $\sigma=-1$, Eq.~\eqref{eq:2.7} becomes
\begin{equation}
\Omega_\pm^2=Q^2[a^2+c^2+\frac{Q^2}{4}\pm\sqrt{c^4+4a^2c^2+a^2Q^2}].
\label{eq:2.10}
\end{equation}
We consider three cases:

\begingroup
\setlength{\abovedisplayskip}{4pt}
\setlength{\belowdisplayskip}{4pt}

\renewcommand{\labelenumi}{\textbf{(\Roman{enumi})}}
\setlength{\leftmargini}{2.3em}

\begin{enumerate}
\setlength{\itemsep}{5pt}
\setlength{\parsep}{0pt}

\item \textbf{$a=0$.}

The dispersion branches reduce to
\[
\Omega_+^2=Q^2\left(2c^2+\frac{Q^2}{4}\right),
\qquad
\Omega_-^2=\frac{Q^4}{4}.
\]
Both branches are nonnegative. Thus, no MI occurs.

\item \textbf{$0<|a|\leq\sqrt{2}|c|$.}

The two branches satisfy
\[
\begin{array}{ll}
0<Q^2<4a^2
    &:\quad \Omega_+^2>0,\ \Omega_-^2<0,\\[5pt]
Q^2\geq4a^2
    &:\quad \Omega_\pm^2\geq0.
\end{array}
\]
Thus, MI occurs for $0<Q^2<4a^2$.

\item \textbf{$|a|>\sqrt{2}|c|$.}

The two branches satisfy
\[
\begin{array}{@{}ll@{}}
0<Q^2\leq4a^2-8c^2
    &:\quad \Omega_\pm^2\geq0,\\[5pt]
4a^2-8c^2<Q^2<4a^2
    &:\quad \Omega_+^2>0,\ \Omega_-^2<0,\\[5pt]
Q^2\geq4a^2
    &:\quad \Omega_\pm^2\geq0.
\end{array}
\]
Thus, MI occurs only in the finite wavenumber
band $4a^2-8c^2<Q^2<4a^2$.

\end{enumerate}
\endgroup

For the focusing case, the MI region is
$0<Q^2<4a^2+8c^2$ when
$0\leq|a|<|c|/\sqrt{2}$.
At the critical value $|a|=|c|/\sqrt{2}$, the exponential MI gain vanishes at $Q^2=2c^2$, although algebraic growth is possible. When $|a|>|c|/\sqrt{2}$, the MI region splits
into two bands
\[
0<Q^2<4c^2-\frac{c^4}{a^2}
\]
and
\[
4a^2<Q^2<4a^2+8c^2.
\]

For the defocusing case, MI is absent when $a=0$.
When $0<|a|\leq\sqrt{2}|c|$, the MI region is
\[
0<Q^2<4a^2.
\]
When $|a|>\sqrt{2}|c|$, it becomes
\[
4a^2-8c^2<Q^2<4a^2.
\]

\begin{figure*}[tbp]
\centering

\begin{minipage}{0.48\textwidth}
    \centering
    \includegraphics[width=\linewidth]{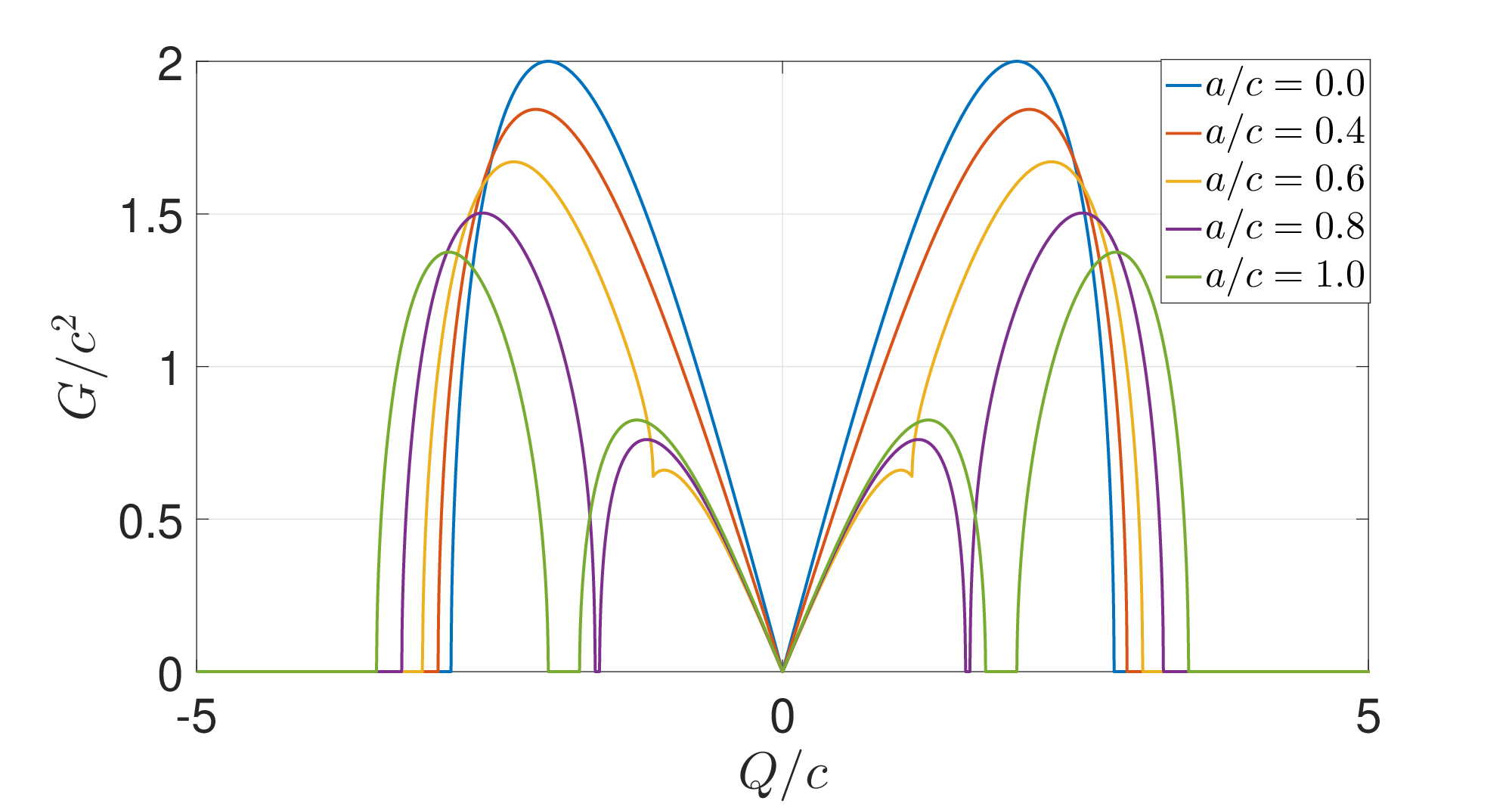}

    \small (a)
\end{minipage}
\hfill
\begin{minipage}{0.48\textwidth}
    \centering
    \includegraphics[width=\linewidth]{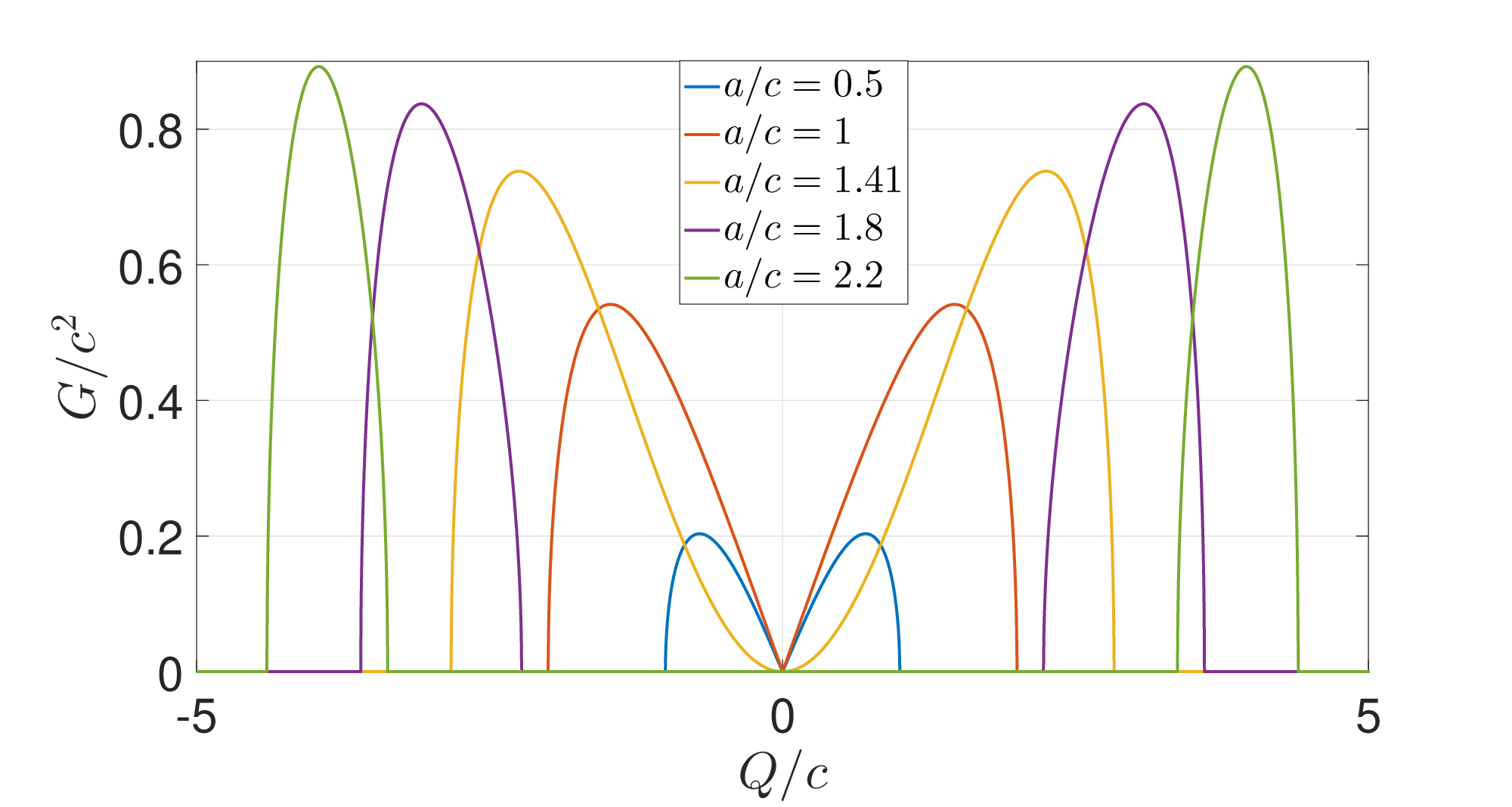}

    \small (b)
\end{minipage}

\caption{
MI gain spectra of the reverse-space nonlocal
NLS equation for different background wavenumbers.
(a) Focusing case ($\sigma=1$);
(b) defocusing case ($\sigma=-1$).
The other parameter is $c=1$.
}
\label{fig:MI}
\end{figure*}

Figure~1 shows the MI gain spectra for different background wavenumbers in the focusing and defocusing cases.

In the focusing case, increasing $|a|$ changes the instability region from a continuous band into two separated bands, as shown in Figure~1(a). In particular, when $a=0$, the maximum MI growth rate is
\[
G_{\max}=2c^2
\]
at $Q=\pm2c$.

In the defocusing case, no MI occurs when $a=0$. For $0<|a|\leq\sqrt{2}c$, the system exhibits baseband MI. When $|a|>\sqrt{2}c$, the instability changes to passband MI. The maximum growth rate also increases with $|a|$, as shown in Figure~1(b).

In both cases, the MI gain spectra are symmetric about $Q=0$.

\section{Fundamental breather solutions and their classifications}

\subsection{Fundamental breather solutions}

To construct fundamental breather solutions of the reverse-space nonlocal NLS equation, we start with the following AKNS matrix Lax pair:
\begin{equation}
\begin{aligned}
\Psi_x &= U\Psi,
& U &= -i\lambda\sigma_3+U_0,\\
\Psi_t &= V\Psi,
& V &= \lambda U+
\frac{i}{2}\sigma_3
\left(U_{0,x}-U_0^2\right).
\end{aligned}
\label{eq:3.1}
\end{equation}
Here,
\[
\sigma_3=
\begin{pmatrix}
1&0&0\\
0&-1&0\\
0&0&-1
\end{pmatrix},
\]
and
\[
U_0=
\begin{pmatrix}
0 & u(x,t) & v(x,t)\\
-\sigma u^*(x,t) & 0 & 0\\
-\sigma v^*(x,t) & 0 & 0
\end{pmatrix},
\]
with $v(x,t)=u(-x,t)$.
The spectral parameter $\lambda\in\mathbb{C}$ is arbitrary, and $*$ denotes complex conjugation.
The compatibility condition
$\Psi_{xt}=\Psi_{tx}$, or equivalently
\[
U_t-V_x+UV-VU=0,
\]
gives the original equation.

We choose a plane-wave solution as the seed:
\begin{equation}
u_0(x,t)=ce^{i(ax+bt)},
\label{eq:3.2}
\end{equation}
where
\[
b=-\frac{a^2}{2}+2\sigma c^2.
\]
The real parameters $a$, $b$, and $c$ denote the wavenumber, frequency, and amplitude, respectively.

Using the diagonal matrix
\[
G=\operatorname{diag}
\left(
1,e^{-i(ax+bt)},e^{-i(-ax+bt)}
\right),
\]
and the gauge transformation $\Psi=G\Phi$, we obtain a constant-coefficient system:
\begin{equation}
\begin{aligned}
\Phi_x&=\widetilde{U}\Phi,\\
\Phi_t&=\widetilde{V}\Phi,
\end{aligned}
\label{eq:3.3}
\end{equation}
where
\begin{equation}
\widetilde{U}=
\begin{pmatrix}
-i\lambda & c & c\\
-\sigma c & i(\lambda+a) & 0\\
-\sigma c & 0 & i(\lambda-a)
\end{pmatrix},
\label{eq:3.4}
\end{equation}
and
\begin{equation}
\widetilde{V}
=\lambda\widetilde{U}
+\frac{i}{2}\widetilde{U}^{\,2}
+\frac{i}{2}
\left(\lambda^2+4\sigma c^2\right)I.
\label{eq:3.5}
\end{equation}

The characteristic equation of the constant-coefficient matrix $\widetilde{U}$ is
\begin{equation}
\det\left(\widetilde{U}-i\mu I\right)=0.
\label{eq:3.6}
\end{equation}
Expanding the determinant gives the cubic equation
\begin{equation}
\begin{aligned}
&F(\mu;\lambda)
={}\mu^3-\lambda\mu^2-\left(a^2+2\sigma c^2+\lambda^2\right)\mu\\
&-\lambda\left(a^2-2\sigma c^2-\lambda^2\right)
=0.
\end{aligned}
\label{eq:3.7}
\end{equation}
This equation has three roots:
\begin{equation}
\mu_l,\qquad l=1,2,3.
\label{eq:3.8}
\end{equation}
Without loss of generality, we assume
\begin{equation}
i\mu_2=i\mu_1+i\alpha+\beta,
\label{eq:3.9}
\end{equation}
or equivalently,
\begin{equation}
\mu_2=\mu_1+\alpha-i\beta,
\label{eq:3.10}
\end{equation}
where $\alpha$ and $\beta$ are real parameters.

We select two roots, $\mu_1$ and $\mu_2$, and obtain their corresponding eigenvectors. For simplicity, we consider their equal-weight linear superposition, which gives the eigenfunction
$\Psi_1=(R,S,W)^T$, where
\begin{equation}
\begin{aligned}
R={}&\phi_1+\phi_2,\\[4pt]
S={}&i\sigma c e^{-i(ax+bt)}
\left(
\frac{\phi_1}{\mu_1-\lambda-a}
+\frac{\phi_2}{\mu_2-\lambda-a}
\right),\\[4pt]
W={}&i\sigma c e^{-i(-ax+bt)}
\left(
\frac{\phi_1}{\mu_1-\lambda+a}
+\frac{\phi_2}{\mu_2-\lambda+a}
\right).
\end{aligned}
\label{eq:3.11}
\end{equation}
Here
\begin{equation}
\phi_j=e^{\omega_j},
\label{eq:3.12}
\end{equation}
with
\begin{widetext}
\begin{equation}
\omega_j=i\left[
\mu_jx+
\frac{1}{2}\left[\mu_j(2\lambda-\mu_j)+\lambda^2+4\sigma c^2\right]t
\right],
\quad j=1,2.
\label{eq:3.13}
\end{equation}
\end{widetext}

The reverse-space nonlocal NLS equation satisfies the reduction
\begin{equation}
v(x,t)=u(-x,t).
\label{eq:3.14}
\end{equation}
A standard Darboux transformation (DT) does not generally preserve this reduction. We therefore use the two-step composed DT developed by Wang and He \cite{WangHe-2024}.

Starting from the plane-wave background in Eq.~\eqref{eq:3.2}, we obtain the fundamental breather solution:
\begin{equation}
u(x,t)=ce^{i(ax+bt)}
-\frac{2i\sigma P}{\Xi},
\label{eq:3.15}
\end{equation}
where
\begin{equation}
\Xi=m_{11}m_{22}-m_{12}m_{21},
\label{eq:3.16}
\end{equation}
and
\[
P={}R\left(m_{22}S^*+m_{12}W_-^*\right)-R_-\left(m_{21}S^*+m_{11}W_-^*\right).
\]
The matrix elements are
\begin{equation}
m_{11}=
\frac{
|R|^2+\sigma\left(|S|^2+|W|^2\right)
}{
\lambda-\lambda^*
},
\label{eq:3.17}
\end{equation}
\begin{equation}
m_{12}=
-\frac{
R^*R_-
-\sigma\left(S^*W_-+W^*S_-\right)
}{
\lambda+\lambda^*
},
\label{eq:3.18}
\end{equation}
\begin{equation}
m_{21}=
\frac{
R_-^*R
-\sigma\left(S_-^*W+W_-^*S\right)
}{
\lambda+\lambda^*
},
\label{eq:3.19}
\end{equation}
and
\begin{equation}
m_{22}=
-\frac{
|R_-|^2+
\sigma\left(|S_-|^2+|W_-|^2\right)
}{
\lambda-\lambda^*
}.
\label{eq:3.20}
\end{equation}
Here, $R_-$, $S_-$, and $W_-$ denote
$R(-x,t)$, $S(-x,t)$, and $W(-x,t)$,
respectively.

The nondegenerate construction requires $\lambda\pm\lambda^*\neq0$ and $\mu_j-\lambda\pm a\neq0$ ($j=1,2$). For $\sigma=1$, writing $\lambda=\xi+i\eta$, Eqs.~\eqref{eq:3.17}--\eqref{eq:3.20} yield
\[
\Xi=\frac{N_xN_{-x}}{4\eta^2}+\frac{|C|^2}{4\xi^2}>0,
\]
where $N_x=|R|^2+|S|^2+|W|^2$ and $C=R^*R_--S^*W_--W^*S_-$. Here $N_x>0$ follows from the uniqueness of the linear Lax system for a nonzero eigenfunction. Thus, the focusing nondegenerate solution is nonsingular.

Different choices of $\alpha$ and $\beta$ lead to different fundamental breather structures. We classify them as follows.

\begingroup
\setlength{\abovedisplayskip}{4pt}
\setlength{\belowdisplayskip}{4pt}
\renewcommand{\labelenumi}{\textbf{(\Roman{enumi})}}
\setlength{\leftmargini}{2.3em}

\begin{enumerate}
\setlength{\itemsep}{5pt}
\setlength{\parsep}{0pt}

\item \textbf{$\alpha\neq0,\ \beta\neq0$.}

The difference between the two spectral roots has nonzero real and imaginary parts. The solution $u(x,t)$ represents a general breather.

\item \textbf{$\alpha\neq0,\ \beta=0$.}

In this case, $\mu_2=\mu_1+\alpha$. The normalized field $u/u_0$ and its amplitude are spatially periodic. The solution reduces to an Akhmediev breather (AB) when the required temporal localization conditions are satisfied.

\item \textbf{$\alpha=0,\ \beta\neq0$.}

The difference between the two spectral roots is purely imaginary. The corresponding eigenmodes have a nontrivial exponential dependence on space. This condition can produce spatially localized KM-like oscillatory solutions. However, it does not guarantee strict temporal periodicity. A Kuznetsov--Ma (KM) soliton with a strictly periodic envelope requires additional spectral conditions. The validity of the DT must also be examined. These issues are discussed in Sec.~V.

\item \textbf{$\alpha\rightarrow0,\ \beta\rightarrow0$.}

In this limit, $\mu_2\rightarrow\mu_1$, and the two spectral roots merge. This corresponds to a degenerate limit in which the breather period tends to infinity.

\end{enumerate}
\endgroup

The above spectral analysis and DT apply to both focusing and defocusing cases. However, the existence and dynamics of nontrivial breathers depend strongly on the nonlinear sign. In particular, the reverse-space constraint introduces nontrivial component coupling. As shown in Sec.~II, MI can also occur in the defocusing case. The corresponding localized wave structures require further study.

In the following sections, we focus on the focusing case ($\sigma=1$). We investigate the existence conditions and exact physical spectra of Akhmediev breathers, Kuznetsov--Ma solitons, and rogue waves. We also analyze their spectral evolution and symmetry properties.

\subsection{A unified relation between Lax spectra and modulational instability}
\label{sec:unified-lax-mi}

We now relate the Lax root differences to the MI dispersion relation in Sec.~II. Let $d=\mu_2-\mu_1=\alpha-i\beta$, $m=(\mu_1+\mu_2)/2$, and $r=\lambda-m$. We define the relative temporal spectral parameter $\rho=dr$. From Eq.~\eqref{eq:3.13}, the two eigenmode exponents satisfy
\begin{equation}
\omega_2-\omega_1=i(dx+\rho t).
\label{eq:3.21}
\end{equation}
For $d\neq0$, both roots satisfy Eq.~\eqref{eq:3.7}. Setting $w=\mu-\lambda$ rewrites the cubic as
\[
F(\lambda+w;\lambda)=w^3+2\lambda w^2-(a^2+2\sigma c^2)w-2a^2\lambda.
\]
We substitute $w=-r\pm d/2$. Subtracting and adding the two equations give
\begin{widetext}
\begin{equation}
\begin{aligned}
0={}&3r^2+\frac{d^2}{4}-4\lambda r-a^2-2\sigma c^2,\\
0={}&-r^3-\frac{3rd^2}{4}
+2\lambda\left(r^2+\frac{d^2}{4}-a^2\right)
+(a^2+2\sigma c^2)r.
\end{aligned}
\label{eq:3.22}
\end{equation}
\end{widetext}
Eliminating the terms proportional to $\lambda$ without dividing by $r$ yields
\begin{equation}
\begin{aligned}
&0={}r^4-\left(\frac{d^2}{2}+2a^2-2\sigma c^2\right)r^2\\
&+\left(\frac{d^2}{4}-a^2\right)
\left(\frac{d^2}{4}-a^2-2\sigma c^2\right).
\end{aligned}
\label{eq:3.23}
\end{equation}
Since $\rho=dr$, we obtain the unified dispersion relation
\begin{equation}
\begin{aligned}
&0={}\rho^4-\frac{d^2}{2}(d^2+4a^2-4\sigma c^2)\rho^2\\
&+\frac{d^4}{16}(d^2-4a^2)(d^2-4a^2-8\sigma c^2).
\end{aligned}
\label{eq:3.24}
\end{equation}
Eq.~\eqref{eq:3.24} has the same algebraic form as Eq.~\eqref{eq:2.6}. For $d=Q=\alpha\in\mathbb R\setminus\{0\}$, the relative temporal parameter corresponds to a dispersion branch with $\Omega=-\rho$ in the exponent convention of Sec.~II. For $d=-i\beta$, the equation is an algebraic continuation to imaginary wavenumbers, rather than a growth rate for a real Fourier perturbation.

For coalescing roots with a finite limit of $r$, we take $d\to0$ in Eq.~\eqref{eq:3.23}, rather than in Eq.~\eqref{eq:3.24}. This gives
\begin{equation}
\begin{aligned}
&r^4-2(a^2-\sigma c^2)r^2+a^2(a^2+2\sigma c^2)=0,\\
&r_\pm^2=a^2-\sigma c^2\pm\sqrt{c^4-4\sigma a^2c^2}
=\lim_{Q\to0}\frac{\Omega_\pm^2(Q)}{Q^2}.
\end{aligned}
\label{eq:3.25}
\end{equation}
Thus, the AB, KM-like, and coalescing-root spectral conditions share a common dispersion structure. Relations between Lax spectral differences and the MI dispersion of vector NLS backgrounds have been established in Refs.~\cite{DegasperisLombardoSommacal-2018,LingZhao-2019}. Eqs.~\eqref{eq:3.23}--\eqref{eq:3.25} specialize this structure to the equal-amplitude, counterpropagating Manakov background underlying the reverse-space reduction. They are necessary spectral relations, not sufficient existence or regularity conditions for the reverse-space nonlinear waves. The reduction-compatible DT and its additional constraints must be imposed separately.

\section{Akhmediev breathers and their exact spectra}

\subsection{Existence conditions for Akhmediev breathers}

As discussed in Sec.~III, vector ABs can exist when $\alpha\neq0$ and $\beta=0$. By relabeling the roots, we take $\alpha>0$ without loss of generality. The two spectral roots satisfy
\begin{equation}
\mu_2=\mu_1+\alpha.
\label{eq:4.1}
\end{equation}

Substituting $\mu_1$ and $\mu_2$ into Eq.~\eqref{eq:3.7} gives
\begin{equation}
\begin{aligned}
3\mu_1^2+(3\alpha-2\lambda)\mu_1
+\alpha^2-\alpha\lambda
-a^2-2\sigma c^2-\lambda^2=0.
\end{aligned}
\label{eq:4.2}
\end{equation}
Solving Eq.~\eqref{eq:4.2}, we obtain two possible roots:
\begin{equation}
\mu_1^{(\pm)}
=
\frac{
2\lambda-3\alpha
\pm\sqrt{
16\lambda^2+12a^2+24\sigma c^2-3\alpha^2
}
}{6}.
\label{eq:4.3}
\end{equation}
The signs $+$ and $-$ denote the two branches associated with the square root. The corresponding second roots are
\begin{equation}
\mu_2^{(\pm)}=\mu_1^{(\pm)}+\alpha.
\label{eq:4.4}
\end{equation}

However, the candidate roots in Eq.~\eqref{eq:4.3} do not necessarily satisfy the original cubic equation simultaneously. We therefore substitute them into Eq.~\eqref{eq:3.7} and eliminate $\mu_1$.
This gives
\begin{equation}
C_2\lambda^4+C_1\lambda^2+C_0=0,
\label{eq:4.5}
\end{equation}
where
\begin{equation}
C_2=16(\alpha^2-4a^2),
\label{eq:4.6}
\end{equation}
\begin{equation}
C_1={}27B^2+18AB-13A^2+24A\alpha^2-8\alpha^4,
\label{eq:4.7}
\end{equation}
and
\begin{equation}
C_0=(\alpha^2-A)^2(\alpha^2-4A).
\label{eq:4.8}
\end{equation}
Here,
\[
A=a^2+2\sigma c^2,
\qquad
B=a^2-2\sigma c^2.
\]

For $\alpha^2\neq4a^2$, Eq.~\eqref{eq:4.5} gives
\begin{equation}
\lambda_\pm^2
=
\frac{
-C_1\pm\sqrt{C_1^2-4C_2C_0}
}{2C_2}.
\label{eq:4.9}
\end{equation}

For $\sigma=1$ and $c>0$, the discriminant of Eq.~\eqref{eq:4.5} as a quadratic in $\lambda^2$ satisfies
\[
C_1^2-4C_2C_0
=256(4a^2-c^2-\alpha^2)^2
(c^4-4a^2c^2+a^2\alpha^2),
\]
where the last factor is the MI discriminant in Eq.~\eqref{eq:2.9} at $Q=\alpha$. The nondegenerate DT in Sec.~III requires $\lambda^2\notin\mathbb{R}$, which is equivalent to $C_1^2-4C_2C_0<0$ for $\alpha^2\neq4a^2$. At $\alpha^2=4a^2$, Eq.~\eqref{eq:4.5} has no finite nonreal root in $\lambda^2$. The selected roots must also satisfy Eq.~\eqref{eq:3.7} and the remaining DT conditions in Sec.~III.

The above conditions characterize the AB branch generated by the nondegenerate two-step composed DT in Sec. III. The negative discriminant identifies the parameter region in which nonreal candidates for $\lambda^2$ exist. However, each candidate must also satisfy the original cubic spectral equation and the remaining DT regularity conditions. Therefore, these conditions should be understood within the present nondegenerate DT framework, rather than as a complete classification of all possible AB-type solutions of the reverse-space nonlocal NLS equation. Degenerate spectral limits, which violate the DT nondegeneracy conditions, require a separate analysis. In particular, for $c>0$ the strict discriminant inequality restricts the nondegenerate spectral candidates to
\[
|a|>\frac{c}{2},\qquad 0<\alpha^2<4c^2-\frac{c^4}{a^2},\qquad
\alpha^2\neq4a^2-c^2.
\]
The last exclusion comes from the squared factor in the discriminant. This candidate region is only part of the full MI region. Unlike the more general nondegenerate ABs of the Manakov system \cite{Liu-2022}, the branch considered here must also satisfy the spectral constraints of the reflection-compatible two-step DT.

We further define
\begin{equation}
\rho_A
=
\alpha\left(
\lambda-\mu_1-\frac{\alpha}{2}
\right).
\label{eq:4.10}
\end{equation}
The relative exponential factor of the two eigenmodes is then
\begin{equation}
e^{\omega_2-\omega_1}
=
e^{i\alpha x+i\rho_A t}.
\label{eq:4.11}
\end{equation}
Therefore, the AB branch must also satisfy
\begin{equation}
G_A
=
\left|\operatorname{Im}\rho_A\right|
=
\left|
\alpha\operatorname{Im}(\lambda-\mu_1)
\right|>0.
\label{eq:4.12}
\end{equation}
By Eq.~\eqref{eq:3.24}, $\rho_A$ belongs to the MI dispersion branches at $Q=\alpha$. In the admissible nondegenerate focusing AB region above, the two values of $\Omega^2$ in Eq.~\eqref{eq:2.9} are nonreal complex conjugates. Their four square roots therefore have the same nonzero imaginary-part magnitude. Consequently, $G_A=G(\alpha)>0$.

Under Eq.~\eqref{eq:4.12}, the relative mode factor tends to zero or infinity as $t\to\pm\infty$. The single-mode limits of $u/u_0$ are spatial constants, uniformly over one period, with nonvanishing denominators by the positivity of $\Xi$ in Sec.~III. The derivatives also vanish in these limits. The normalized equation then gives either zero or unit modulus; conservation of mass over one period excludes zero for a nontrivial AB.

To illustrate these conditions, Figure~2 shows a representative AB solution. The normalized field $u_{AB}/u_0$ and the amplitude $|u_{AB}|$ are spatially periodic, with period
\begin{equation}
T=\left|\frac{2\pi}{\alpha}\right|.
\label{eq:4.13}
\end{equation}
The full field satisfies $u_{AB}(x+T,t)=e^{iaT}u_{AB}(x,t)$.

\begin{figure*}[tbp]
\centering

\makebox[\textwidth][c]{

\begin{minipage}[c]{0.32\textwidth}
    \centering
    \includegraphics[
        width=\linewidth,
    ]{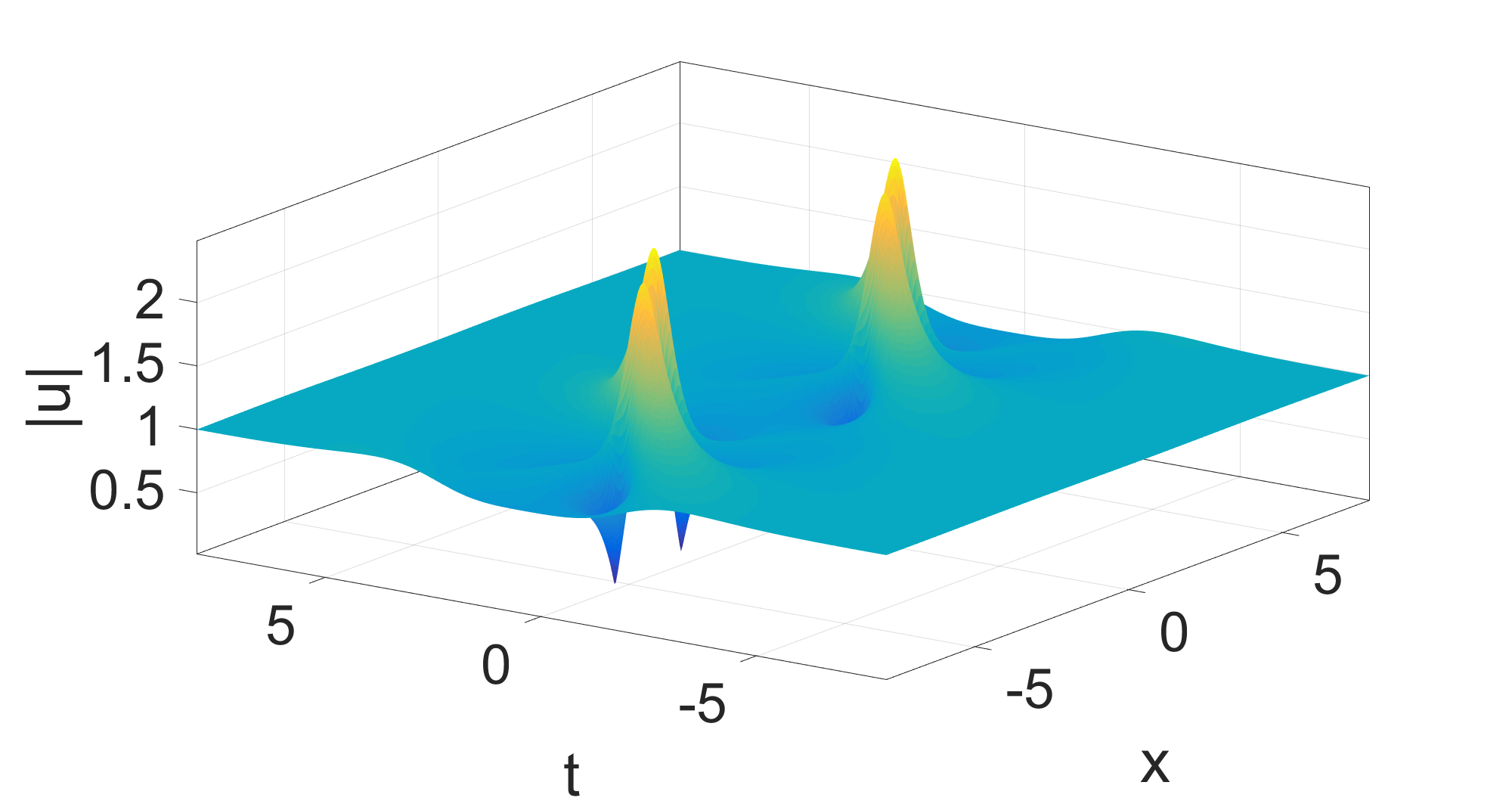}

    \small (a)
\end{minipage}
\hspace{0.0005\textwidth}
\begin{minipage}[c]{0.32\textwidth}
    \centering
    \includegraphics[
        width=\linewidth,
    ]{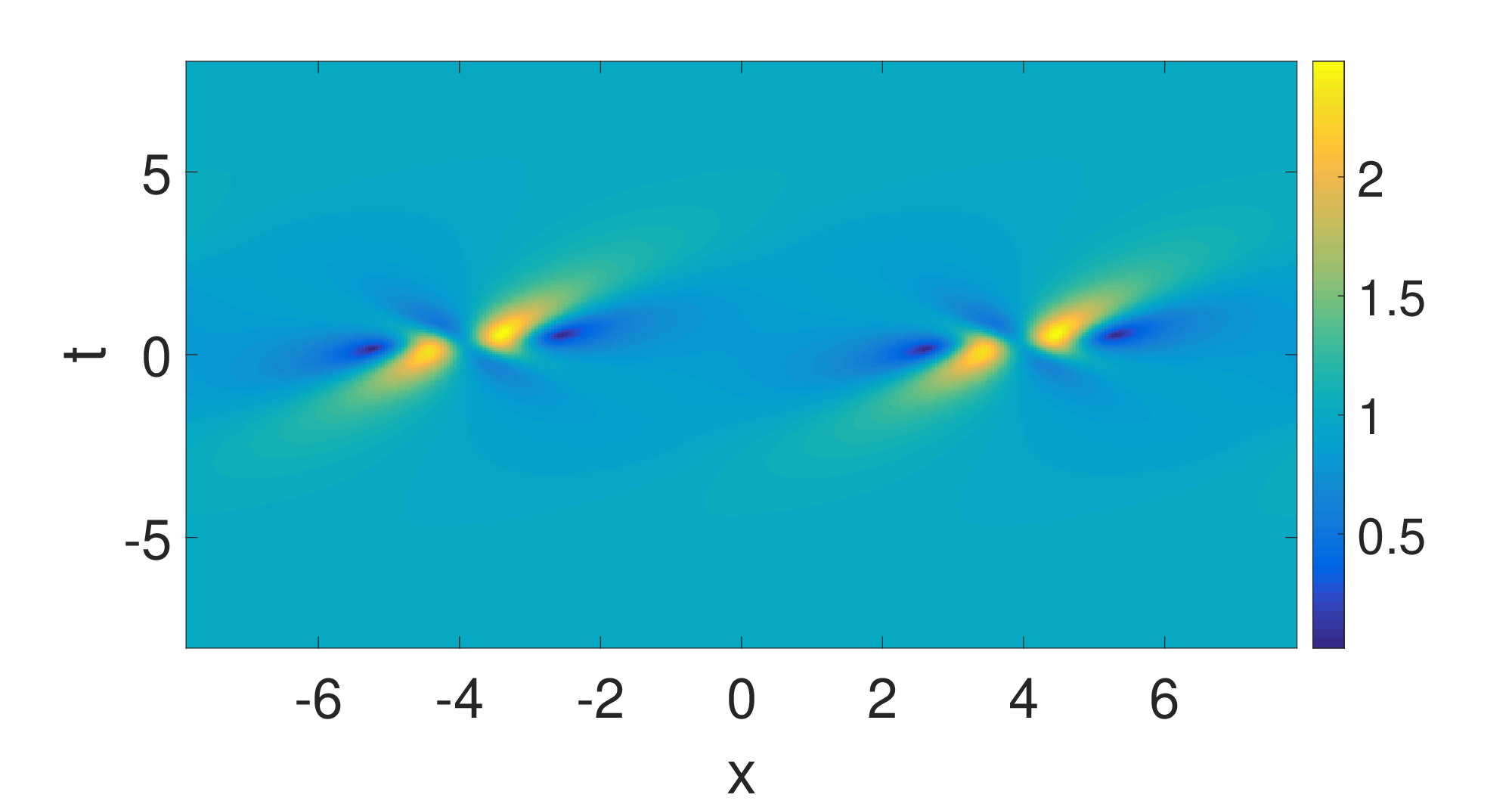}

    \small (b)
\end{minipage}
\hspace{0.0005\textwidth}
\begin{minipage}[c]{0.32\textwidth}
    \centering
    \includegraphics[
        width=\linewidth,
    ]{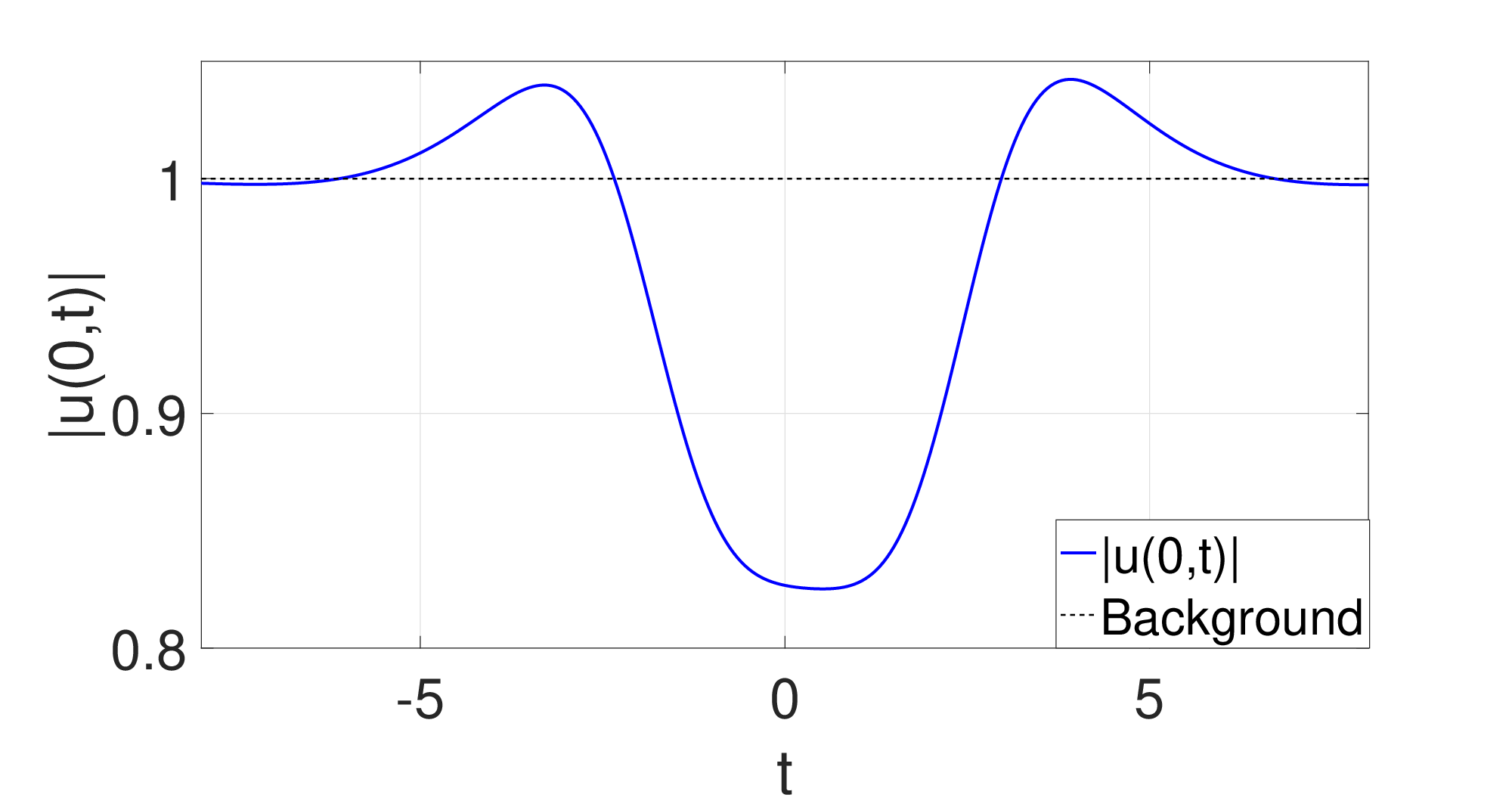}

    \small (c)
\end{minipage}

}

\caption{
Spatiotemporal evolution of an Akhmediev breather.
(a) Three-dimensional amplitude profile;
(b) spatiotemporal amplitude density;
(c) temporal evolution at $x=0$.
The parameters are $\sigma=1$, $a=1$, $c=1$,
and $\alpha=0.8$.
}
\label{fig:AB_profile}

\end{figure*}

The AB is also localized in time. Its amplitude gradually returns to the plane-wave background away from the excitation region, as shown in Figures~2(b) and 2(c).

\subsection{Exact spectra of Akhmediev breathers}

The normalized AB field $u_{AB}/u_0$ is spatially periodic. Hence,
\begin{equation}
u_{AB}(x,t)
=u_0(x,t)\sum_{n=-\infty}^{\infty}
A_n(t)e^{in\alpha x}.
\label{eq:4.14}
\end{equation}
The Fourier coefficients are defined as
\begin{equation}
A_n(t)=\frac{\alpha}{2\pi}
\int_0^{2\pi/\alpha}
\frac{u_{AB}(x,t)}{u_0(x,t)}
e^{-in\alpha x}\,dx.
\label{eq:4.15}
\end{equation}
Here, $n=0,\pm1,\pm2,\ldots$. The carrier-relative wavenumbers are $n\alpha$, and the spectral lines of the full field are at $a+n\alpha$. The coefficient $A_0$ represents the central mode, while $A_n$ ($n\neq0$) represents the higher-order sidebands.

To calculate these coefficients, we first rewrite the AB solution as
\begin{equation}
u_{AB}(x,t)=u_0(x,t)[1+u_{ab}(x,t)],
\label{eq:4.16}
\end{equation}
where
\begin{equation}
u_{ab}=\frac{B_4e^{4i\alpha x}+B_3e^{3i\alpha x}+B_2e^{2i\alpha x}+B_1e^{i\alpha x}+B_0}{C_2e^{4i\alpha x}+C_1e^{3i\alpha x}+C_0e^{2i\alpha x}+C_1e^{i\alpha x}+C_2
}.
\label{eq:4.17}
\end{equation}
The coefficients $B_j$ ($j=0,\ldots,4$) and $C_j$ ($j=0,1,2$) depend on time. They can be obtained by expanding the Darboux transformation in Sec.~III.

Introducing $Z=e^{i\alpha x}$, we rewrite Eq.~\eqref{eq:4.15} as
\begin{equation}
A_n(t)=\delta_{n0}+I_n(t),
\label{eq:4.18}
\end{equation}
where
\begin{equation}
I_n(t)=\frac{1}{2\pi i}
\oint_{|Z|=1}J(Z,t)\,dZ,
\label{eq:4.19}
\end{equation}
and
\begin{equation}
\begin{aligned}
J(Z,t)&=\frac{N(Z,t)}{Z^{n+1}D(Z,t)},\\
N(Z,t)&=B_4Z^4+B_3Z^3+B_2Z^2
+B_1Z+B_0,\\
D(Z,t)&=C_2Z^4+C_1Z^3+C_0Z^2
+C_1Z+C_2.
\end{aligned}
\label{eq:4.20}
\end{equation}
Here, $\delta_{n0}$ is the Kronecker delta
\[
\delta_{n0}=
\begin{cases}
1, & n=0,\\
0, & n\neq0.
\end{cases}
\]

We consider the generic case where $C_2(t)\neq0$ and $D(Z,t)$ has four distinct roots, none on the unit circle. Let
\begin{equation}
Y=Z+Z^{-1}.
\label{eq:4.21}
\end{equation}
Then $D(Z,t)=0$ reduces to
\begin{equation}
C_2Y^2+C_1Y+C_0-2C_2=0.
\label{eq:4.22}
\end{equation}
Solving this quadratic equation gives
\begin{equation}
Y_{\pm}=
\frac{-C_1\pm
\sqrt{C_1^2-4C_2(C_0-2C_2)}}{2C_2}.
\label{eq:4.23}
\end{equation}
The four roots of $D(Z,t)=0$ are denoted by $z_j$ ($j=1,2,3,4$). They satisfy the reciprocal relations
\[
z_1z_3=1,\qquad z_2z_4=1.
\]
Thus, two roots lie inside the unit circle. We denote them by $z_1$ and $z_2$.

The point $Z=0$ may also be a pole of the integrand. For $n=0$, the residue theorem gives
\begin{equation}
I_0=\sum_{|z_m|<1}\frac{N(z_m,t)}{z_mD'(z_m,t)}+R_0,
\label{eq:4.24}
\end{equation}
where
\begin{equation}
R_0=\frac{B_0}{C_2}.
\label{eq:4.25}
\end{equation}
For $n<0$, the origin is a regular point. For $n>0$, the integrand satisfies
\begin{equation}
J(Z,t)=O(Z^{-n-1}),\qquad |Z|\to\infty,
\label{eq:4.26}
\end{equation}
so its residue at infinity vanishes. The sum of the residues inside the unit circle is therefore the negative of the sum outside it:
\begin{equation}
I_n=-\sum_{|z_m|>1}\frac{N(z_m,t)}{z_m^{n+1}D'(z_m,t)},\qquad n>0.
\label{eq:4.27}
\end{equation}
This avoids evaluating high-order derivatives at the origin. The exact Fourier coefficients are
\begin{equation}
A_0(t)=1+\sum_{|z_m|<1}\frac{N(z_m,t)}{z_mD'(z_m,t)}+\frac{B_0}{C_2},
\label{eq:4.28}
\end{equation}
\begin{equation}
A_n(t)=\sum_{|z_m|<1}\frac{N(z_m,t)}{z_m^{n+1}D'(z_m,t)},\qquad n<0,
\label{eq:4.29}
\end{equation}
\begin{equation}
A_n(t)=-\sum_{|z_m|>1}\frac{N(z_m,t)}{z_m^{n+1}D'(z_m,t)},\qquad n>0.
\label{eq:4.30}
\end{equation}
Here, $D'$ denotes differentiation with respect to $Z$. Common factors may be canceled; reduced degrees and repeated poles require the corresponding modified residue sums.

The reciprocal root structure determines the high-order sidebands. Let
\begin{widetext}
\[
r_*(t)=\max_{|z_m|<1}|z_m|,\qquad
\chi_A(t)=-\ln r_*(t),\qquad h_A(t)=\frac{\chi_A(t)}{\alpha}.
\]
\end{widetext}
The residue expressions imply $|A_n(t)|=O(e^{-\chi_A(t)|n|})=O(e^{-h_A(t)|n\alpha|})$ at fixed $t$. Thus, a root closer to the unit circle gives a slower exponential envelope. Reciprocal roots give the same denominator-based decay scale for positive and negative sidebands. Actual decay may be faster if the nearest poles are canceled. Even when their decay scales agree, the residues can give different sideband amplitudes.

As the AB develops, the central mode weakens and spectral weight is transferred to higher-order sidebands. During its decay, the sidebands weaken and the spectrum returns to a state dominated by the central mode.

For the AB of the classical scalar NLS equation, the Fourier amplitudes satisfy
\begin{equation}
|A_n(t)|=|A_{-n}(t)|.
\label{eq:4.31}
\end{equation}
However, the reverse-space nonlocal NLS equation obeys the constraint $v(x,t)=u(-x,t)$. The Fourier spectrum of a single component does not generally have this symmetry. From the exact spectral expressions, we obtain
\begin{equation}
|A_n(t)|\neq|A_{-n}(t)|
\label{eq:4.32}
\end{equation}
in general. Thus, the AB can exhibit asymmetric sideband spectra.

This asymmetry does not imply that the combined spectrum is asymmetric. The two components are linked by the reverse-space constraint. After normalization by their respective plane-wave backgrounds, their Fourier coefficients satisfy
\begin{equation}
A_n^{(v)}(t)=A_{-n}^{(u)}(t).
\label{eq:4.33}
\end{equation}
We define the combined spectral amplitude as the root mean square of the two component amplitudes (an incoherent combination):
\begin{equation}
S_n(t)=
\sqrt{
\frac{
|A_n^{(u)}(t)|^2+
|A_n^{(v)}(t)|^2
}{2}
}.
\label{eq:4.34}
\end{equation}
Using Eq.~\eqref{eq:4.33}, we obtain
\begin{equation}
S_n(t)=S_{-n}(t).
\label{eq:4.35}
\end{equation}
Therefore, the combined spectrum is symmetric about zero carrier-relative wavenumber, even when the individual spectra are asymmetric. Symmetric combined spectra of vector ABs have also been reported for the Manakov system \cite{ChenLiuYaoZhaoAkhmediev-2021}. Here, the exact complex-coefficient reflection relation \eqref{eq:4.33} imposes this symmetry directly, and the same argument applies to the continuous spectra considered below.


\begin{figure*}[tbp]
\centering

\makebox[\textwidth][c]{

\begin{minipage}[c]{0.32\textwidth}
    \centering
    \includegraphics[
        width=\linewidth,
    ]{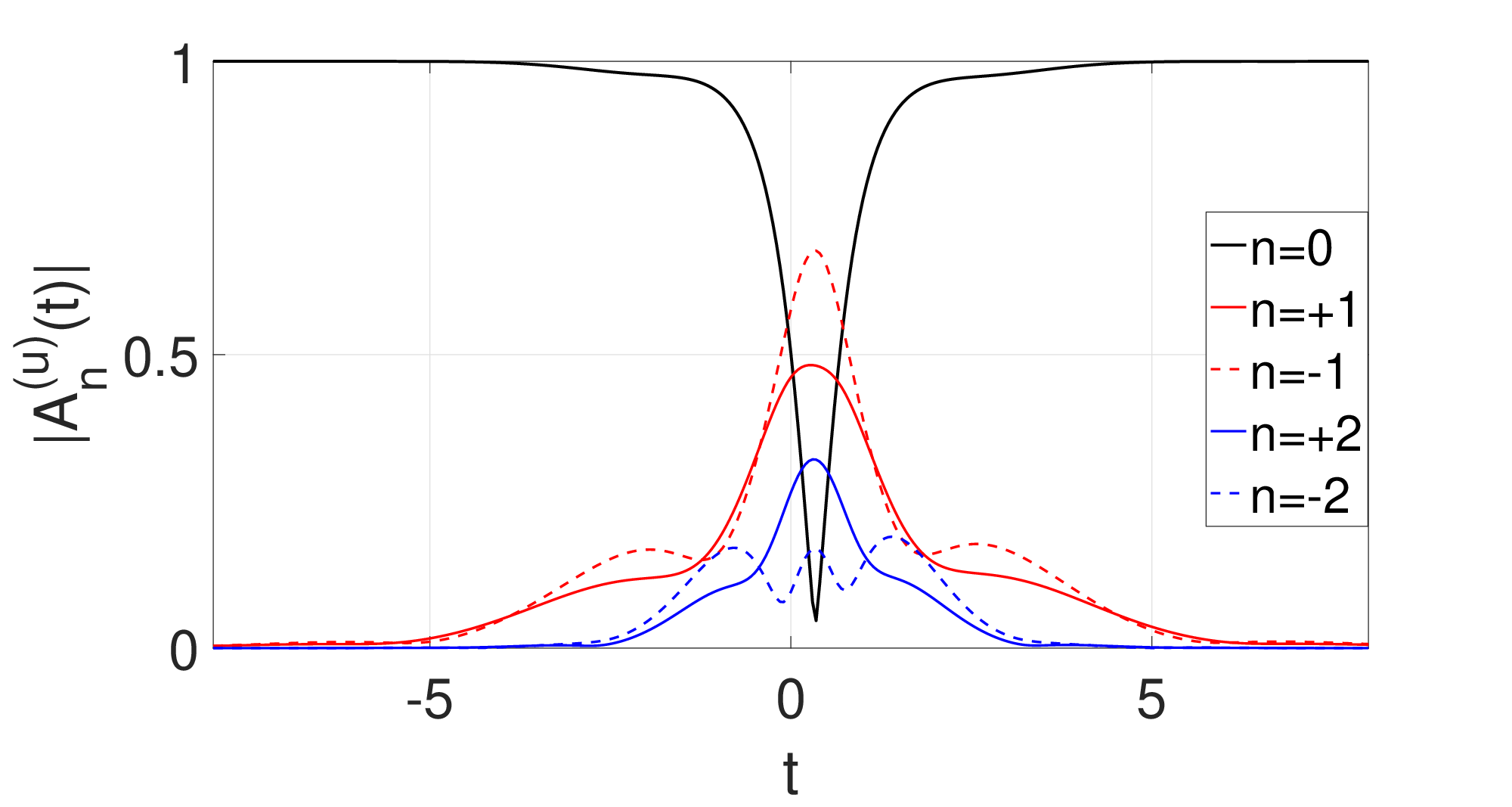}

    \small (a)
\end{minipage}
\hspace{0.005\textwidth}
\begin{minipage}[c]{0.32\textwidth}
    \centering
    \includegraphics[
        width=\linewidth,
    ]{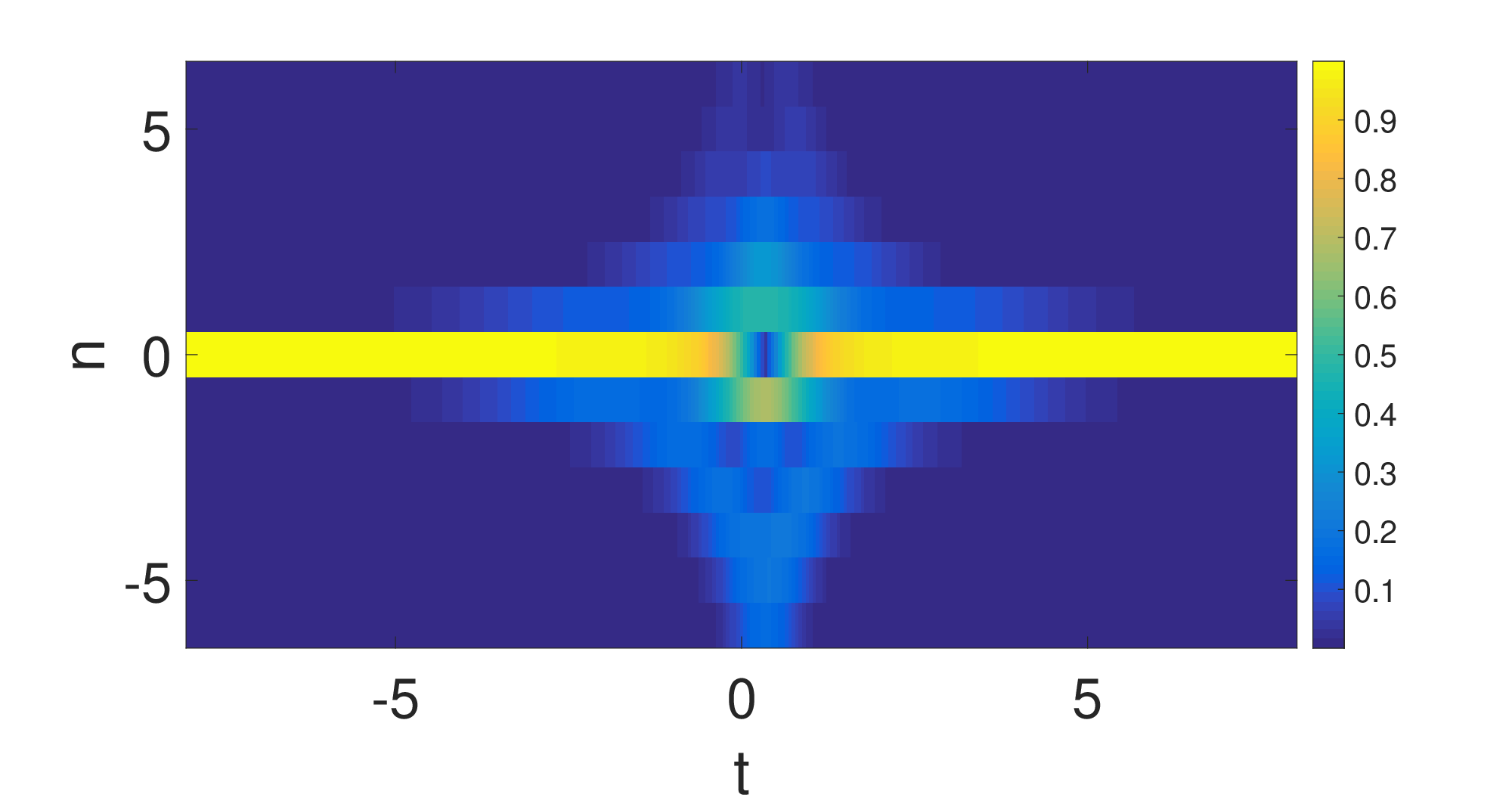}

    \small (b)
\end{minipage}
\hspace{0.005\textwidth}
\begin{minipage}[c]{0.32\textwidth}
    \centering
    \includegraphics[
        width=\linewidth,
    ]{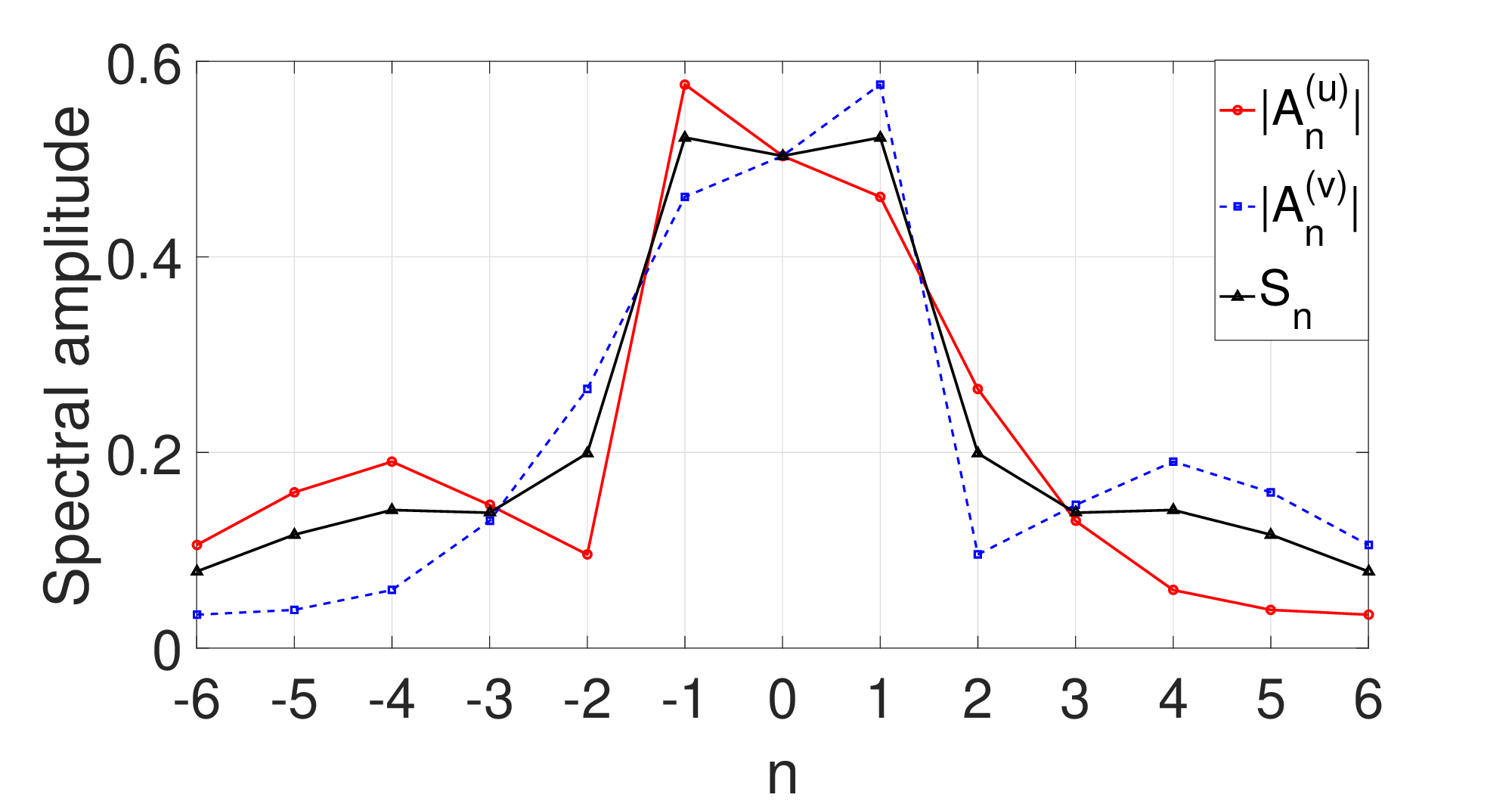}

    \small (c)
\end{minipage}

}

\caption{
Exact discrete physical spectra of the
Akhmediev breather.
(a) Temporal evolution of the central mode
($n=0$) and the first two positive and negative
sidebands;
(b) temporal evolution of the spectral
amplitudes of different Fourier modes;
(c) spectral amplitudes of the two components
and their combined spectrum at $t=0$.
The parameters are the same as those
in Figure~2.
}
\label{fig:AB_spectrum}

\end{figure*}

Figure~3 shows the evolution of the discrete physical spectra of the AB. The parameters are the same as those in Figure~2.

As shown in Figures~3(a) and 3(b), the central mode weakens as the AB develops. The positive and negative sidebands grow. They then decay, and the spectrum returns to a state dominated by the central mode. This shows a clear spectral recurrence.

Figure~3(c) further shows that the positive and negative sidebands of a single component generally have different amplitudes. In contrast, the combined spectrum of the two coupled components is symmetric about zero carrier-relative wavenumber. This agrees with Eqs.~\eqref{eq:4.32}--\eqref{eq:4.35}.

\section{Kuznetsov--Ma-type localized waves and their exact spectra}

\subsection{Spectral conditions for spatially localized oscillatory waves}

To study spatially localized oscillatory waves, we consider the case $\alpha=0$ and $\beta\neq0$ in Sec.~III. By interchanging the two root labels, we may take $\beta>0$. The two Lax spectral roots have the
same real part, and their difference is purely imaginary. The corresponding eigenmodes have a nontrivial exponential dependence on space. This condition can produce KM-like localized waves. However, it does not guarantee strict temporal periodicity.

From Eq.~\eqref{eq:3.9}, we have
\begin{equation}
\mu_2=\mu_1-i\beta.
\label{eq:5.1}
\end{equation}

Substituting $\mu_1$ and $\mu_2$ into Eq.~\eqref{eq:3.7} gives
\begin{equation}
3\mu_1^2-(3i\beta+2\lambda)\mu_1-\beta^2-a^2+i\beta\lambda-2\sigma c^2-\lambda^2=0.
\label{eq:5.2}
\end{equation}
Solving Eq.~\eqref{eq:5.2}, we obtain two candidate roots:
\begin{equation}
\mu_1^{(\pm)}
=
\frac{
2\lambda+3i\beta
\pm\sqrt{
16\lambda^2+12a^2+24\sigma c^2+3\beta^2
}
}{6}.
\label{eq:5.3}
\end{equation}
The corresponding second roots are
\begin{equation}
\mu_2^{(\pm)}=\mu_1^{(\pm)}-i\beta.
\label{eq:5.4}
\end{equation}
The signs $+$ and $-$ in Eqs.~\eqref{eq:5.3} and \eqref{eq:5.4} denote the two candidate branches.

However, these candidate roots do not necessarily satisfy the original cubic spectral Eq.~\eqref{eq:3.7}. We must therefore determine the allowed spectral parameters.

Substituting Eq.~\eqref{eq:5.3} into Eq.~\eqref{eq:3.7} and eliminating $\mu_1$, we obtain
\begin{equation}
C_2\lambda^4+C_1\lambda^2+C_0=0,
\label{eq:5.5}
\end{equation}
where
\begin{equation}
C_2=-16(\beta^2+4a^2),
\label{eq:5.6}
\end{equation}
\begin{equation}
C_1={}27B^2+18AB-13A^2-24A\beta^2-8\beta^4,
\label{eq:5.7}
\end{equation}
and
\begin{equation}
C_0=-(\beta^2+A)^2(\beta^2+4A).
\label{eq:5.8}
\end{equation}
Here,
\[
A=a^2+2\sigma c^2,
\qquad
B=a^2-2\sigma c^2.
\]

Since $\beta\neq0$ and $a$ is real, Eq.~\eqref{eq:5.6} gives
\[
C_2=-16(\beta^2+4a^2)<0.
\]
Thus, Eq.~\eqref{eq:5.5} is quadratic in $\lambda^2$. Its solutions are
\begin{equation}
\lambda_\pm^2
=
\frac{
-C_1\pm\sqrt{C_1^2-4C_2C_0}
}{2C_2}.
\label{eq:5.9}
\end{equation}

Eq.~\eqref{eq:5.9} gives two candidate values of $\lambda^2$. Each value has two square roots for $\lambda$. For each candidate, we calculate $\mu_1$ and $\mu_2$ from Eqs.~\eqref{eq:5.3} and \eqref{eq:5.4}. We then substitute both roots into the original cubic Eq.~\eqref{eq:3.7}. Only the spectral parameters that satisfy both equations are retained.

For $\sigma=1$, the discriminant of Eq.~\eqref{eq:5.5} as a quadratic in $\lambda^2$ is
\begin{widetext}
\[
\Delta_K=C_1^2-4C_2C_0
=256(4a^2-c^2+\beta^2)^2
\left[c^4-a^2(4c^2+\beta^2)\right].
\]
\end{widetext}
The requirement $\lambda^2\notin\mathbb R$ is equivalent to $\Delta_K<0$. For $c>0$ and $\beta>0$, this reduces to
\[
a^2(4c^2+\beta^2)>c^4,
\]
since the squared factor cannot vanish under this strict inequality. This identifies the parameter region for nonreal candidates of $\lambda^2$; the original cubic spectral equation and all remaining nondegenerate DT conditions in Sec.~III must still be satisfied.

We further define
\begin{equation}
\rho_K=
\beta\left(
\lambda-\mu_1+\frac{i\beta}{2}
\right).
\label{eq:5.10}
\end{equation}
The relative exponential factor of the two eigenmodes is
\begin{equation}
e^{\omega_2-\omega_1}
=e^{\beta x+\rho_Kt}.
\label{eq:5.11}
\end{equation}
In the notation of Sec.~III~B, $d=-i\beta$ and $\rho=-i\rho_K$. Hence, Eq.~\eqref{eq:3.24} provides the imaginary-wavenumber continuation governing this relative temporal exponent.

Since $\beta\neq0$, the eigenmodes have a nonzero relative spatial exponent. Eq.~\eqref{eq:5.11} can be written as
\[
e^{\beta x+\rho_Kt}
=
e^{\beta x+\operatorname{Re}(\rho_K)t}
e^{i\operatorname{Im}(\rho_K)t}.
\]
Thus, $\operatorname{Im}(\rho_K)\neq0$ produces an oscillatory phase. Meanwhile, $\operatorname{Re}(\rho_K)$ controls the temporal growth or decay of the relative exponential factor.

If the relative temporal exponent has no real growth rate, we obtain the candidate modal condition for a KM solution with a strictly periodic envelope
\begin{equation}
\operatorname{Re}(\rho_K)=0,
\qquad
G_K=|\operatorname{Im}(\rho_K)|>0.
\label{eq:5.12}
\end{equation}
The corresponding modal oscillation timescale is
\begin{equation}
T_{\mathrm{osc}}
=
\frac{2\pi}{|\operatorname{Im}(\rho_K)|}.
\label{eq:5.13}
\end{equation}
However, this is a modal timescale, not necessarily the period of the complete wave field at fixed $x$. Unlike the general Manakov KM constructions \cite{Che-2022}, the present construction requires the reflection-compatible spectral pairing of the two-step DT.

The modal condition in Eq.~\eqref{eq:5.12} is incompatible with the present nondegenerate DT. From $\operatorname{Re}(\rho_K)=0$,
we obtain
\[
\operatorname{Re}(\mu_1)
=
\operatorname{Re}(\lambda).
\]
Hence, we can write
\[
\mu_1=\lambda+iy,
\qquad y\in\mathbb{R}.
\]
Substituting this expression into the original cubic equation
$F(\mu;\lambda)=0$ gives
\begin{equation*}
F(\lambda+iy;\lambda)={}-2(a^2+y^2)\lambda-iy(a^2+2\sigma c^2+y^2)=0.
\end{equation*}

For $a^2+y^2>0$, we obtain
\begin{equation*}
\lambda
=
-\frac{
iy(a^2+2\sigma c^2+y^2)
}{
2(a^2+y^2)
}
\in i\mathbb{R}.
\end{equation*}

For the special case $a=y=0$, we use $\mu_2=\mu_1-i\beta$ with $\beta\neq0$ and the second spectral root equation. This also gives
$\operatorname{Re}(\lambda)=0$.
Therefore, the strict modal condition implies
\begin{equation*}
\operatorname{Re}(\lambda)=0,
\qquad
\lambda+\lambda^*=0.
\end{equation*}

However, $\lambda+\lambda^*=0$ makes the denominators in Eqs.~\eqref{eq:3.18} and \eqref{eq:3.19} vanish. Thus, the present nondegenerate two-step composed DT cannot directly establish the existence of KM solitons with strictly periodic envelopes. A degenerate limit, a generalized DT, or an independent exact construction is required.

In Sec.~V~B, we derive the continuous physical spectra of the nondegenerate KM-like solutions generated by the present DT. In Sec.~V~C, we independently study a symmetric special case with a strictly periodic KM envelope.

For the nondegenerate DT, $\operatorname{Re}(\rho_K)\neq0$. At each fixed $x$, one mode dominates as $t\to+\infty$ and the other as $t\to-\infty$. After carrier normalization, the corresponding single-mode limits of the DT are spatial constants, with nonzero denominators by Sec.~III. A spatially nonconstant amplitude profile therefore cannot be strictly periodic in time.

To illustrate the dynamics of nondegenerate KM-like solutions, Figure~4 shows a representative spatially localized oscillatory wave.


\begin{figure*}[tbp]
\centering

\makebox[\textwidth][c]{

\begin{minipage}[c]{0.32\textwidth}
    \centering
    \includegraphics[
        width=\linewidth,
    ]{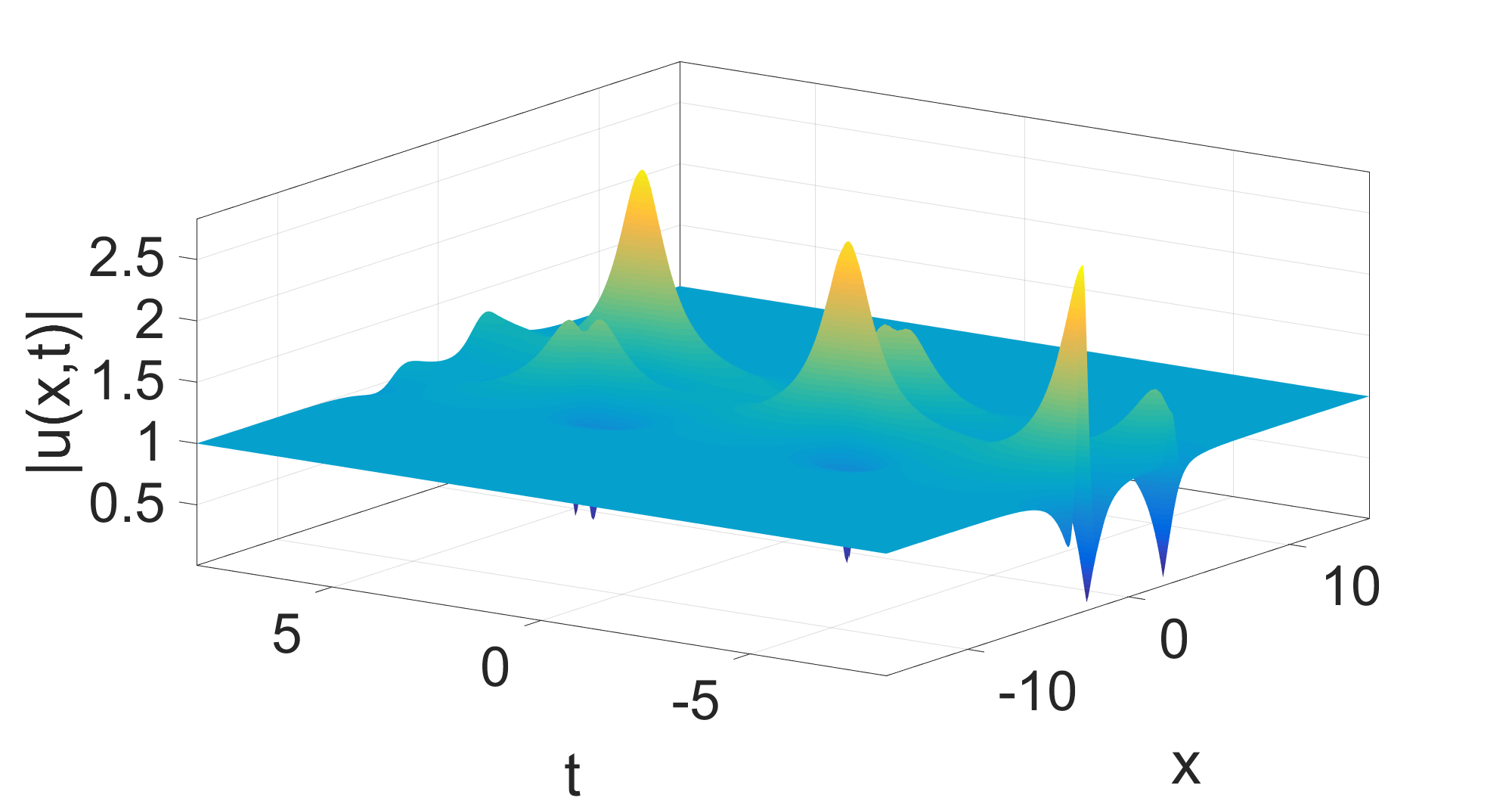}

    \small (a)
\end{minipage}
\hspace{0.005\textwidth}
\begin{minipage}[c]{0.32\textwidth}
    \centering
    \includegraphics[
        width=\linewidth,
    ]{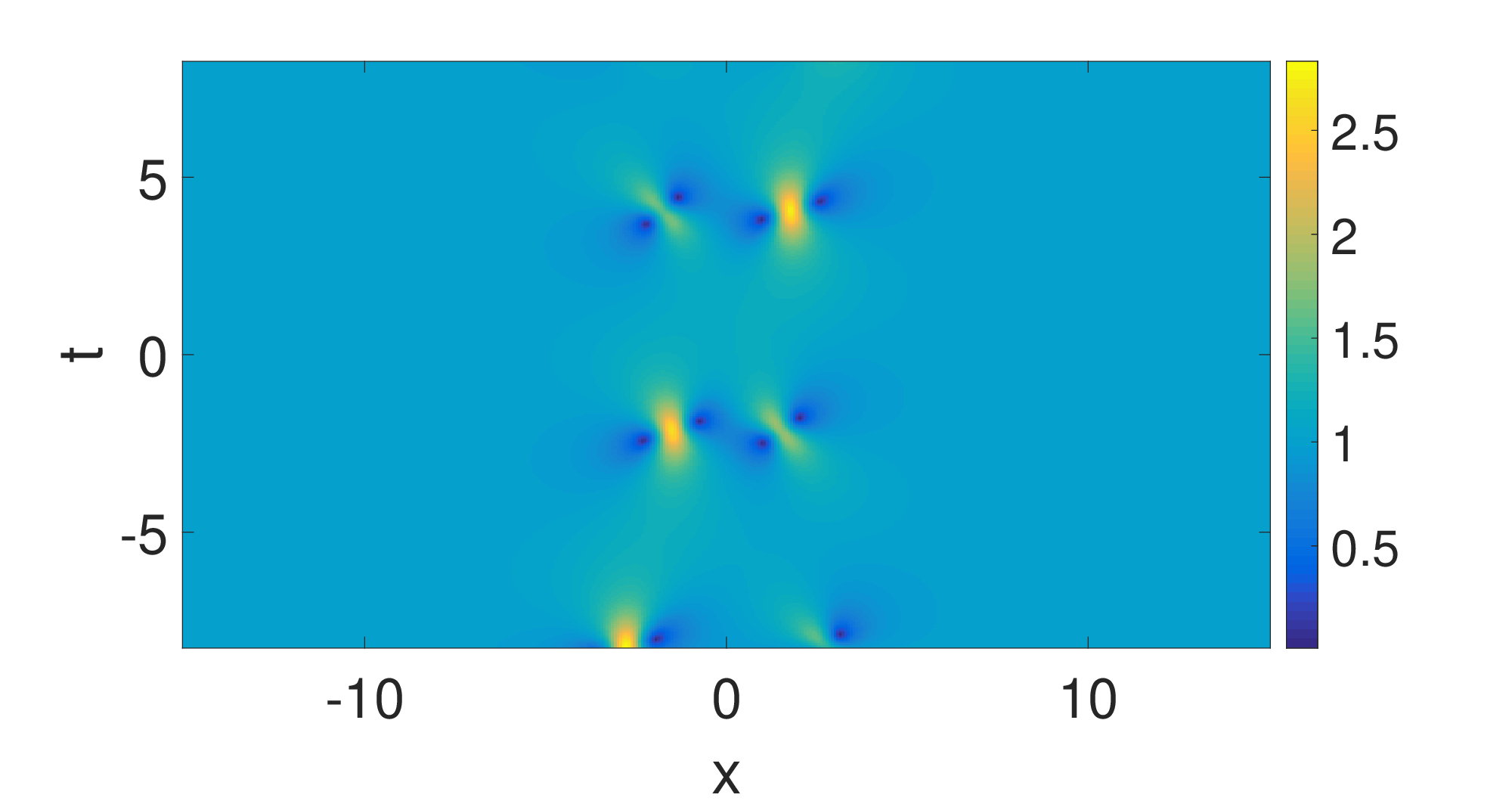}

    \small (b)
\end{minipage}
\hspace{0.005\textwidth}
\begin{minipage}[c]{0.32\textwidth}
    \centering
    \includegraphics[
        width=\linewidth,
    ]{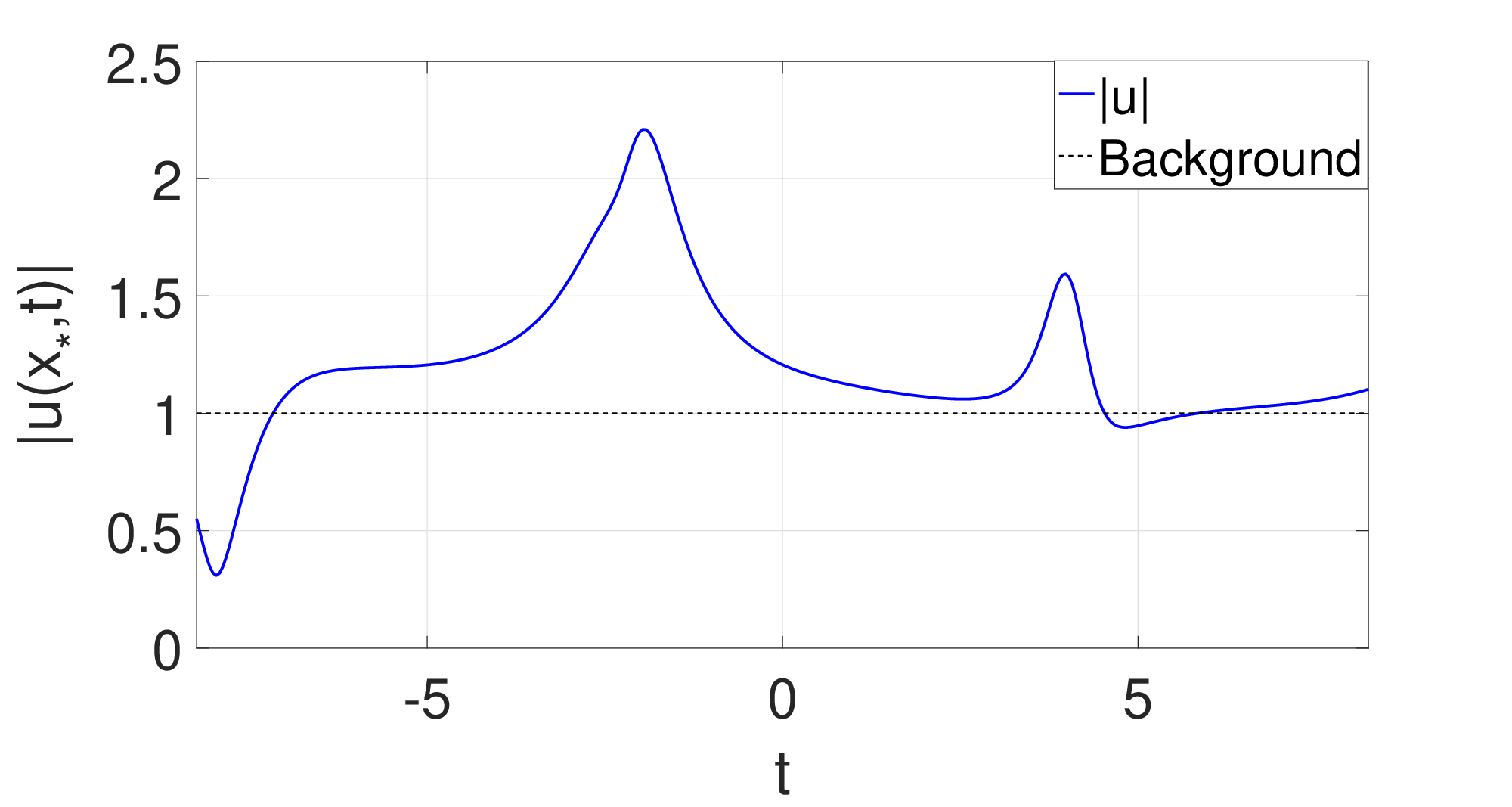}

    \small (c)
\end{minipage}

}

\caption{
Spatiotemporal evolution of a nondegenerate
KM-like localized oscillatory solution.
(a) Three-dimensional amplitude profile
$|u(x,t)|$;
(b) spatiotemporal amplitude density;
(c) temporal evolution at the fixed position
$x_*=-1.725$.
The parameters are $\sigma=1$, $a=0.5$,
$c=1$, and $\beta=1$.
The solution is spatially localized
and oscillatory, but it is not strictly
periodic in time.
}
\label{fig:KM_profile}

\end{figure*}

\subsection{Exact continuous spectra of nondegenerate KM-like solutions}

Unlike the spatially periodic Akhmediev breather, nondegenerate KM-like solutions are spatially localized or approach different far-field backgrounds. Their nontrivial physical spectra are therefore continuous.

We use the continuous Fourier transform to analyze the KM-like solution $u_K(x,t)$ obtained in Sec.~V~A. The normalized Fourier representation is defined as
\begin{equation}
\frac{u_K(x,t)}{u_0(x,t)}
=
\int_{-\infty}^{+\infty}
A^{(u)}(k,t)e^{ikx}\,dk,
\label{eq:5.14}
\end{equation}
where
\begin{equation}
A^{(u)}(k,t)
=
\frac{1}{2\pi}
\int_{-\infty}^{+\infty}
\frac{u_K(x,t)}{u_0(x,t)}
e^{-ikx}\,dx.
\label{eq:5.15}
\end{equation}
Here, $k$ denotes the carrier-relative wavenumber; the full $u$ and $v$ fields have wavenumbers $a+k$ and $-a+k$, respectively. Since the solution has a nonzero background, the full Fourier spectrum contains a Dirac delta term and a nontrivial continuous part. If the far-field backgrounds differ, a principal-value singularity may also appear. Thus, Eqs.~\eqref{eq:5.14} and \eqref{eq:5.15} are understood in the distributional sense. We first consider the continuous spectrum for $k\neq0$.

We rewrite the nondegenerate DT solution in Sec.~III under the conditions $\alpha=0$ and $\beta\neq0$. Since $\mu_2-\mu_1=-i\beta$, the relative spatial exponential factor is $e^{\beta x}$. By exchanging the root labels, we may take $\beta>0$ and define
\begin{equation}
Z=e^{\beta x}.
\label{eq:5.16}
\end{equation}
The KM-like solution can then be written as
\begin{equation}
u_K(x,t)
=
u_0(x,t)[1+u_k(x,t)],
\label{eq:5.17}
\end{equation}
where
\begin{equation}
u_k(x,t)
=
\frac{N_K(Z,t)}{D_K(Z,t)}.
\label{eq:5.18}
\end{equation}
Here,
\begin{equation}
N_K(Z,t)={}B_4Z^4+B_3Z^3+B_2Z^2+B_1Z+B_0,
\label{eq:5.19}
\end{equation}
and
\begin{equation}
D_K(Z,t)={}C_2Z^4+C_1Z^3+C_0Z^2+C_1Z+C_2.
\label{eq:5.20}
\end{equation}

The coefficients $B_j$ ($j=0,\ldots,4$) and $C_j$ ($j=0,1,2$) depend on time. They follow from the Darboux transformation in Sec.~III. Here, $C_2$, $C_1$, and $C_0$ denote the denominator coefficients in this subsection. They differ from the constant coefficients used in Eqs.~\eqref{eq:5.5}--\eqref{eq:5.8}.

To obtain these coefficients, we define
\begin{equation}
H(t)
=
\left|
\phi_1(x,t)\phi_1(-x,t)
\right|^2.
\label{eq:5.21}
\end{equation}
Then,
\begin{equation}
D_K(Z,t)
=
\frac{Z^2\Xi(x,t)}{H(t)},
\label{eq:5.22}
\end{equation}
and
\begin{equation}
N_K(Z,t)
=
-\frac{2i\sigma Z^2P(x,t)}
{u_0(x,t)H(t)}.
\label{eq:5.23}
\end{equation}
Here, $P$ and $\Xi$ are defined in Sec.~III. The DT satisfies the spatial reflection relation
\[
\Xi(-x,t)=\Xi(x,t),
\]
while $H(t)$ is independent of $x$. Therefore, the denominator satisfies
\[
D_K(Z,t)
=
Z^4D_K(Z^{-1},t).
\]
This relation gives the palindromic structure in Eq.~\eqref{eq:5.20}. The coefficients of $Z^4$ and $Z^0$ are equal, as are those of $Z^3$ and $Z$. It also ensures that the roots occur in reciprocal pairs. The explicit coefficients follow by expanding Eqs.~\eqref{eq:5.22} and \eqref{eq:5.23} and collecting like powers of $Z$.

Substituting the KM-like solution into Eq.~\eqref{eq:5.15} and using $Z=e^{\beta x}$, we obtain
\begin{equation}
A^{(u)}(k,t)
=
\delta(k)+I_K(k,t),
\label{eq:5.24}
\end{equation}
where the nontrivial part, understood distributionally, is
\begin{equation}
I_K(k,t)
=
\frac{1}{2\pi\beta}
\int_0^{+\infty}
\frac{N_K(Z,t)}{D_K(Z,t)}
Z^{-ik/\beta-1}\,dZ.
\label{eq:5.25}
\end{equation}

Unlike the unit-circle contour used for ABs, the transformation $Z=e^{\beta x}$ maps the real spatial axis onto the positive real axis in the complex $Z$-plane. We therefore examine the complex zeros of the denominator to evaluate the Fourier integral.

For the generic quartic case $C_2(t)\neq0$, consider the denominator polynomial
\begin{equation}
D_K(Z,t)={}C_2Z^4+C_1Z^3+C_0Z^2+C_1Z+C_2.
\label{eq:5.26}
\end{equation}
Let
\begin{equation}
Y=Z+Z^{-1}.
\label{eq:5.27}
\end{equation}
Then $D_K(Z,t)=0$ reduces to
\begin{equation}
C_2Y^2+C_1Y+C_0-2C_2=0.
\label{eq:5.28}
\end{equation}
Solving this quadratic equation gives
\begin{equation}
Y_{\pm}
=
\frac{
-C_1\pm
\sqrt{C_1^2-4C_2(C_0-2C_2)}
}{2C_2}.
\label{eq:5.29}
\end{equation}
The four zeros are then determined by
\begin{equation}
Z=
\frac{Y_{\pm}\pm\sqrt{Y_{\pm}^2-4}}{2}.
\label{eq:5.30}
\end{equation}
We denote these zeros by $z_j$ ($j=1,2,3,4$). They satisfy
\begin{equation}
z_1z_3=1,
\qquad
z_2z_4=1.
\label{eq:5.31}
\end{equation}

For a nonsingular KM-like solution, the denominator must be nonzero on the real spatial axis:
\begin{equation}
D_K(e^{\beta x},t)\neq0,
\qquad x\in\mathbb{R}.
\label{eq:5.32}
\end{equation}
Thus, none of the zeros can lie on the positive real $Z$-axis.

We now consider the nondegenerate case with four distinct zeros. The rational function can be decomposed into partial fractions:
\begin{equation}
\frac{N_K(Z,t)}{D_K(Z,t)}
=
\frac{B_4}{C_2}
+
\sum_{j=1}^{4}
\frac{R_j(t)}{Z-z_j},
\label{eq:5.33}
\end{equation}
where
\begin{equation}
R_j(t)
=
\frac{N_K(z_j,t)}{D_K'(z_j,t)}.
\label{eq:5.34}
\end{equation}
Here, the prime denotes differentiation with respect to $Z$.

For $k\neq0$, the constant term contributes only to the Dirac delta component at $k=0$. With the integrals interpreted by the regularization below, the nontrivial continuous spectrum is determined by
\begin{equation}
A_c^{(u)}(k,t)
={}
\frac{1}{2\pi\beta}
\sum_{j=1}^{4}R_j(t)
\times
\int_0^{+\infty}
\frac{Z^{-ik/\beta-1}}{Z-z_j}\,dZ.
\label{eq:5.35}
\end{equation}

To evaluate this integral, let
\begin{equation}
s=-\frac{ik}{\beta}.
\label{eq:5.36}
\end{equation}
For $z_j$ outside the positive real axis, the Euler beta integral gives
\begin{equation}
\int_0^{+\infty}
\frac{Z^{s-1}}{Z-z_j}\,dZ
=
\frac{\pi(-z_j)^{s-1}}
{\sin(\pi s)}.
\label{eq:5.37}
\end{equation}
This identity initially holds for $0<\operatorname{Re}(s)<1$. Taking $s=\varepsilon-ik/\beta$ with $0<\varepsilon<1$ amounts to multiplying each partial-fraction term by $e^{\varepsilon\beta x}$. As $\varepsilon\to0^+$, these regularized terms converge to the original terms in the sense of tempered distributions, since they are bounded at $-\infty$ and decay exponentially at $+\infty$. For $k\neq0$, Eq.~\eqref{eq:5.37} has a finite limit, which yields the Fourier spectrum away from zero.

Using
\begin{equation}
\sin\left(-\frac{i\pi k}{\beta}\right)
=
-i\sinh\left(\frac{\pi k}{\beta}\right),
\label{eq:5.38}
\end{equation}
we obtain the exact continuous physical spectrum of the nondegenerate KM-like solution:
\begin{widetext}
\begin{equation}
A_c^{(u)}(k,t)
={}\frac{i}
{2\beta\sinh(\pi k/\beta)}
\sum_{j=1}^{4}
\frac{N_K(z_j,t)}{D_K'(z_j,t)}\times(-z_j)^{-1-ik/\beta},
\qquad k\neq0.
\label{eq:5.39}
\end{equation}
\end{widetext}
The complex powers are defined using the principal branch of the logarithm. Eq.~\eqref{eq:5.39} describes the continuous spectrum away from $k=0$. It cannot be directly evaluated at $k=0$ as an ordinary function. If common factors occur, they can be canceled; for a reduced degree or repeated roots, the partial-fraction expansion must be adjusted accordingly.

We next examine the exponential decay of Eq.~\eqref{eq:5.39}. For $\theta_j=\operatorname{Arg}(-z_j)$, the complex-power factor satisfies
\[
|(-z_j)^{-1-ik/\beta}|=|z_j|^{-1}e^{k\theta_j/\beta}.
\]
Since $|\sinh(\pi k/\beta)|\sim e^{\pi|k|/\beta}/2$ as $|k|\to\infty$, the denominator-based decay scales are
\[
h_K^+(t)=\min_j\frac{\pi-\theta_j}{\beta},\qquad
h_K^-(t)=\min_j\frac{\pi+\theta_j}{\beta}.
\]
For $k\to\pm\infty$, respectively, the spectrum is $O(e^{-h_K^\pm(t)|k|})$. The complex spatial poles occur at
\[
x_{j,\ell}=\frac{\ln|z_j|+i(\arg z_j+2\pi\ell)}{\beta},\qquad \ell\in\mathbb Z.
\]
The two scales are the distances of the nearest denominator poles in the lower and upper half-planes from the real axis. The real palindromic denominator gives $h_K^+=h_K^-$; the effective distances agree if the nearest poles survive in both half-planes. This equality does not require equal spectral amplitudes, because the residues and their interference can differ. As for ABs, a smaller distance gives a broader exponential envelope.

We must also distinguish the continuous spectrum from the zero-wavenumber background. From Eqs.~\eqref{eq:5.17}--\eqref{eq:5.20}, the normalized solution has the following far-field limits:
\begin{equation}
\lim_{x\rightarrow-\infty}
\frac{u_K(x,t)}{u_0(x,t)}
=
\gamma_-(t)
=
1+\frac{B_0}{C_2},
\label{eq:5.40}
\end{equation}
and
\begin{equation}
\lim_{x\rightarrow+\infty}
\frac{u_K(x,t)}{u_0(x,t)}
=
\gamma_+(t)
=
1+\frac{B_4}{C_2}.
\label{eq:5.41}
\end{equation}
By the coefficient formulas in Appendix A.3, $B_0$, $B_4$ and $C_2$ have a common factor $|h|^2$, so these limits are independent of time. The normalized field approaches them exponentially. Subtracting the step function with these two limits leaves an integrable remainder; the Fourier transform of the step gives the mean-background delta term and the principal-value contribution. Thus, the full normalized physical spectrum can be written in the distributional sense as
\begin{equation}
A^{(u)}(k,t)=\frac{\gamma_-(t)+\gamma_+(t)}{2}
\delta(k)
+\operatorname{PV}A_c^{(u)}(k,t).
\label{eq:5.42}
\end{equation}
Here, $\operatorname{PV}$ denotes the principal-value interpretation.

If $\gamma_+(t)\neq\gamma_-(t)$, the two spatial far fields differ. This difference produces a singular contribution near zero wavenumber:
\[
A_c^{(u)}(k,t)
=
\frac{\gamma_+(t)-\gamma_-(t)}
{2\pi ik}
+O(1),
\qquad k\rightarrow0.
\]
Therefore, the continuous spectrum should not be evaluated directly at $k=0$. The singular neighborhood must be excluded from numerical plots. It should not be assigned a zero value. In the following discussion, the spectral amplitudes refer to $k\neq0$.

For an even solution of the classical scalar NLS equation, the continuous spectrum can be symmetric about zero wavenumber. However, a general KM-like solution under the reverse-space constraint does not necessarily satisfy
\begin{equation}
\left|A_c^{(u)}(k,t)\right|
=
\left|A_c^{(u)}(-k,t)\right|.
\label{eq:5.43}
\end{equation}
Thus, the spectral amplitudes at positive and negative wavenumbers may differ. Whether this asymmetry occurs depends on the spectral parameters and the spatial structure of the solution. It is not an automatic consequence of nonlocality.

The asymmetry of a single-component spectrum does not imply asymmetry of the combined spectrum. The two components satisfy the reverse-space constraint
\begin{equation}
v(x,t)=u(-x,t).
\label{eq:5.44}
\end{equation}
After normalization by their respective plane-wave backgrounds, their continuous spectra satisfy
\begin{equation}
A_c^{(v)}(k,t)
=
A_c^{(u)}(-k,t).
\label{eq:5.45}
\end{equation}

We define the combined continuous spectral amplitude as the root mean square of the two component amplitudes (an incoherent combination):
\begin{equation}
S_c(k,t)
=
\sqrt{
\frac{
|A_c^{(u)}(k,t)|^2+
|A_c^{(v)}(k,t)|^2
}{2}
}.
\label{eq:5.46}
\end{equation}
Using the reflection relation, we immediately obtain
\begin{equation}
S_c(k,t)=S_c(-k,t),
\qquad k\neq0.
\label{eq:5.47}
\end{equation}

Eqs.~\eqref{eq:5.45}--\eqref{eq:5.47} show that a nondegenerate KM-like solution may have an asymmetric single-component spectrum. However, the combined spectrum of the two coupled components remains symmetric about zero carrier-relative wavenumber. This property follows directly from the reverse-space constraint. It is consistent with the spectral symmetry of ABs discussed in Sec.~IV~B.

In summary, the exact continuous spectrum of a nondegenerate KM-like solution is given by the complex zeros and residues in Eq.~\eqref{eq:5.39}. Its evolution depends on both the real and imaginary parts of the relative temporal exponent. Therefore, $\operatorname{Im}(\rho_K)\neq0$ does not imply strict temporal periodicity. Figure~5 shows the spectral evolution, temporal sections, and symmetry of the individual and combined spectra. In the next subsection, we study an even-symmetric KM solution with a strictly periodic envelope.


\begin{figure*}[tbp]
\centering

\makebox[\textwidth][c]{

\begin{minipage}[c]{0.32\textwidth}
    \centering
    \includegraphics[
        width=\linewidth,
    ]{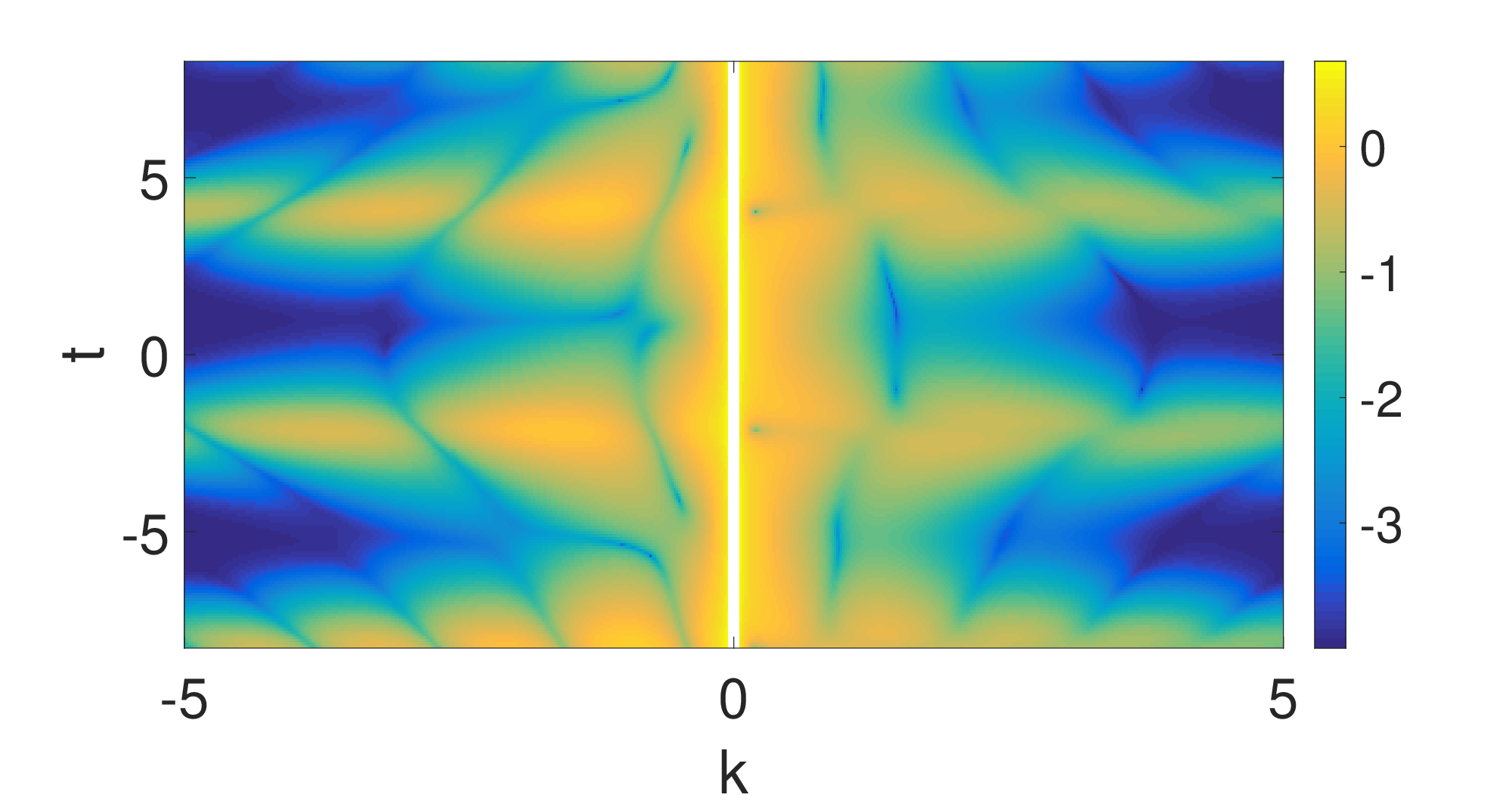}

    \small (a)
\end{minipage}
\hspace{0.005\textwidth}
\begin{minipage}[c]{0.32\textwidth}
    \centering
    \includegraphics[
        width=\linewidth,
    ]{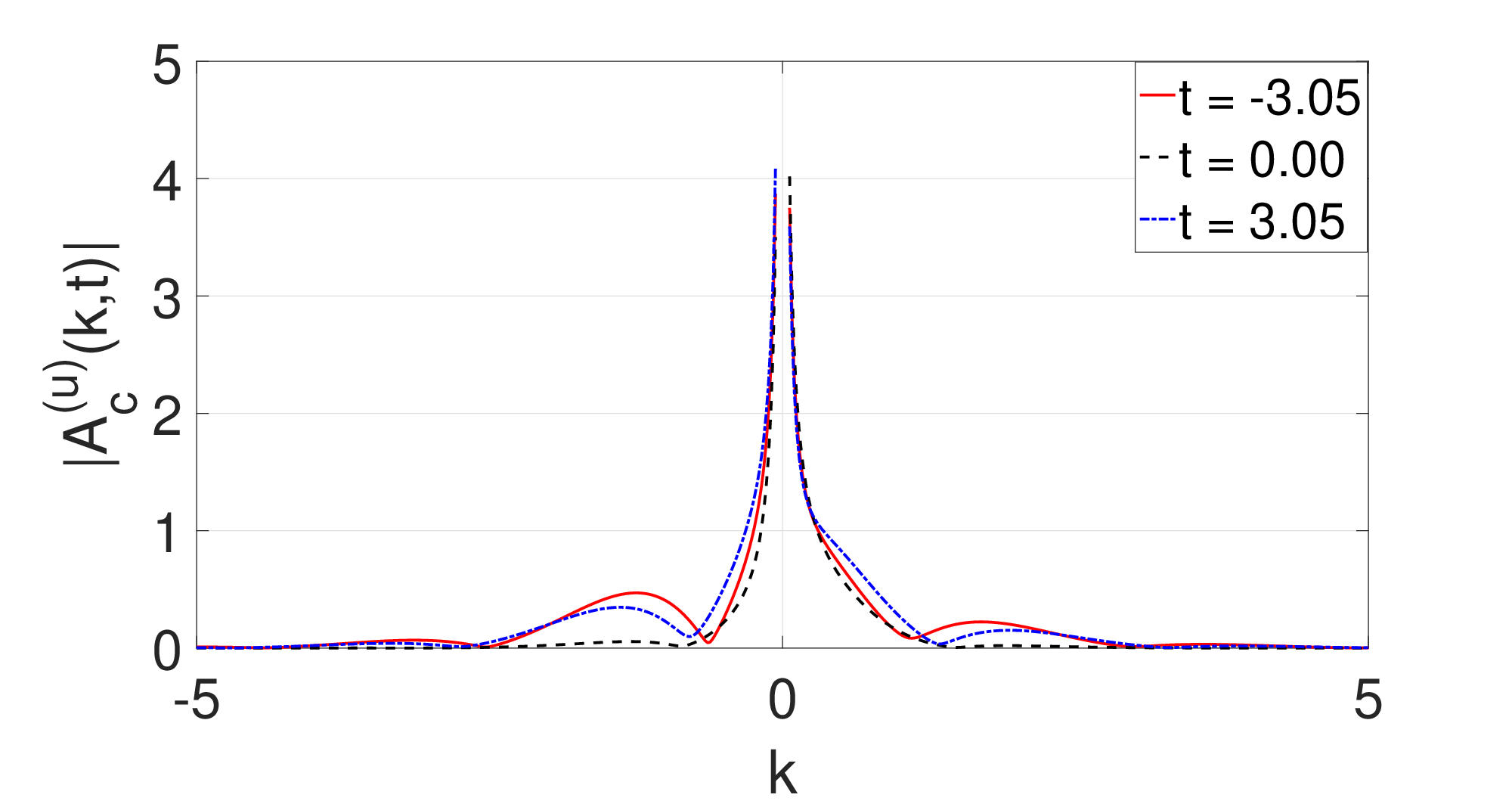}

    \small (b)
\end{minipage}
\hspace{0.005\textwidth}
\begin{minipage}[c]{0.32\textwidth}
    \centering
    \includegraphics[
        width=\linewidth,
    ]{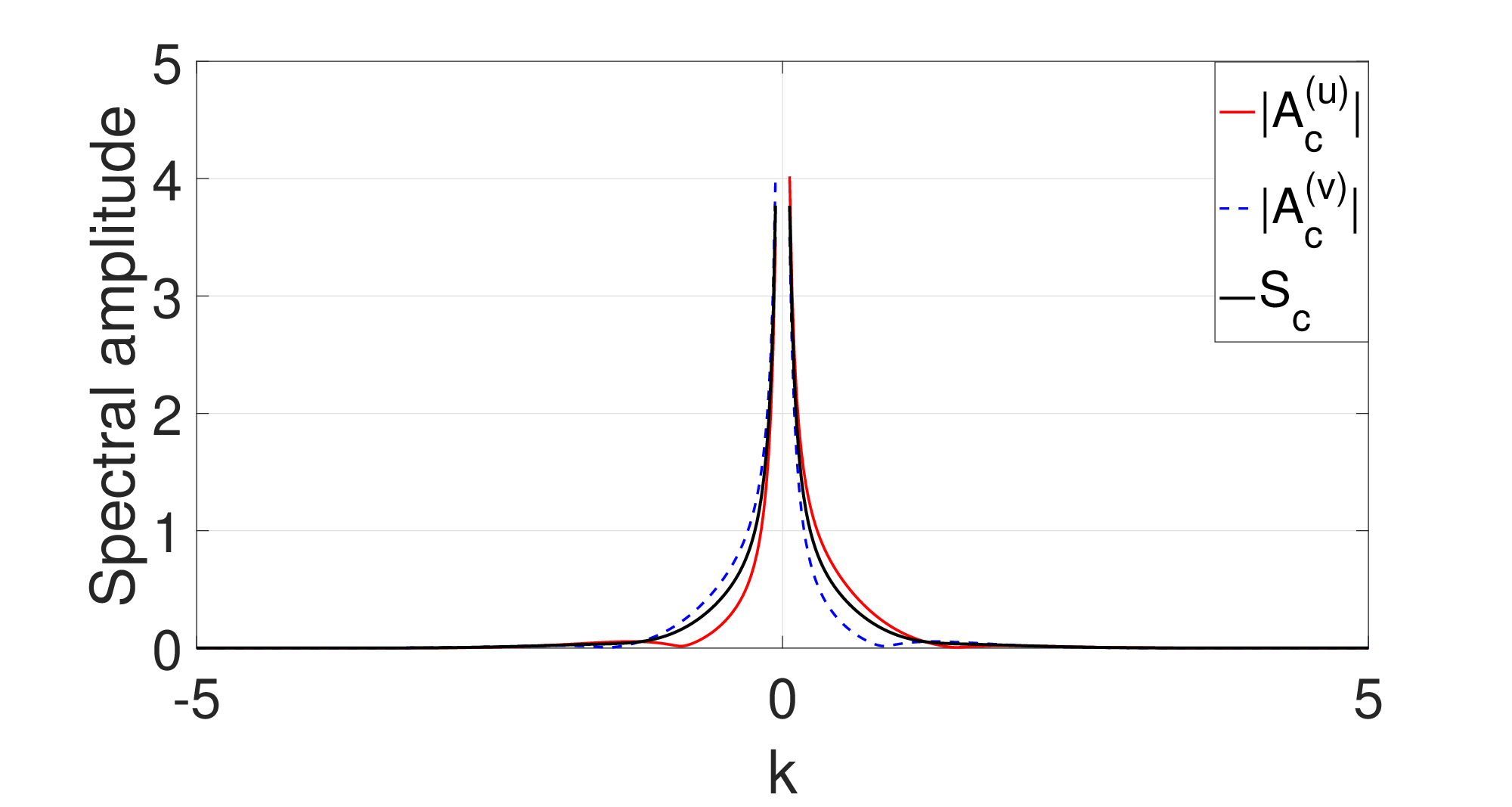}

    \small (c)
\end{minipage}

}

\caption{
Exact continuous physical spectra of a nondegenerate KM-like localized oscillatory solution.
(a) Temporal evolution of the logarithmic single-component spectral amplitude;
(b) continuous spectral profiles at $t=-3.05$, $0$, and $3.05$;
(c) comparison of the two component spectra and the combined spectrum at $t=0$.
The parameters are the same as those in Figure~4.
The neighborhood of $k=0$ is excluded because the different far-field backgrounds produce singular spectral behavior.
}
\label{fig:KM_spectrum}

\end{figure*}

\subsection{Kuznetsov--Ma solitons with strictly periodic envelopes: a symmetric reduction}

To demonstrate the existence of KM solutions with strictly periodic envelopes in the reverse-space nonlocal NLS equation, we consider a symmetric reduction. This also avoids treating the modal condition of the nondegenerate DT as an existence proof. We take the focusing case $\sigma=1$, the zero background wavenumber $a=0$, and the spatial symmetry $u(-x,t)=u(x,t)$. Under this constraint, the two coupled components coincide. The original equation reduces to the scalar focusing NLS equation
\begin{equation}
iu_t+\frac{1}{2}u_{xx}+2|u|^2u=0.
\label{eq:5.48}
\end{equation}

For $c>0$ and $\eta>1/2$, we define
\begin{equation}
\begin{aligned}
\tau&=2c^2t,\qquad A=\sqrt{2\eta},\\
\omega&=\sqrt{8\eta(2\eta-1)},\\
\kappa&=2\sqrt{2}c\sqrt{2\eta-1}.
\end{aligned}
\label{eq:5.49}
\end{equation}
The symmetric branch admits the classical scalar KM solution (see Ref.~\cite{Karjanto-2023}) in the present scaling:
\begin{equation}
\begin{aligned}
u_K(x,t)=ce^{i\tau}\Bigg[
1+
\frac{
2(1-2\eta)\cos(\omega\tau)
-i\omega\sin(\omega\tau)
}{
A\cosh(\kappa x)-\cos(\omega\tau)
}
].
\end{aligned}
\label{eq:5.50}
\end{equation}
This solution can be verified by direct substitution into Eq.~\eqref{eq:5.48}.

Since $A=\sqrt{2\eta}>1$, the denominator in Eq.~\eqref{eq:5.50} never vanishes for real $x$ and $t$. Thus, the solution has no singularities on the real axis. Its nontrivial envelope vanishes as $|x|\rightarrow\infty$. The normalized field $u_K/u_0$ and the amplitude $|u_K|$ are strictly periodic in time, with period
\begin{equation}
T_K=\frac{\pi}{c^2\omega}.
\label{eq:5.51}
\end{equation}

The periodicity of the envelope must be distinguished from that of the full complex field. Since $\tau=2c^2t$, Eq.~\eqref{eq:5.50} gives
\[
u_K(x,t+T_K)=e^{2\pi i/\omega}u_K(x,t).
\]
Thus, $T_K$ is a period of the normalized field and its modulus, but is not generally a period of the full field. The latter is periodic in time only when $1/\omega$ is rational, in which case an integer multiple of $T_K$ gives a period.

We now derive the exact continuous physical spectrum of this solution. The normalized wave field consists of a constant background and a spatially localized term with a hyperbolic cosine denominator. We define
\begin{equation}
\begin{aligned}
M(t)&=2(1-2\eta)\cos(\omega\tau)
-i\omega\sin(\omega\tau),\\
\theta(t)&=\arccos\left(
\frac{\cos(\omega\tau)}{A}
\right).
\end{aligned}
\label{eq:5.52}
\end{equation}

Let $A_{K,c}(k,t)$ denote the nontrivial continuous spectrum of the normalized field after removing the background. We use the Fourier convention in Eq.~\eqref{eq:5.15}, with the plane-wave background $u_0=ce^{i\tau}$. Applying the Fourier integral identity in Lemma~2 of Ref.~\cite{Karjanto-2023} to Eq.~\eqref{eq:5.50}, with the denominator parameters $b=A$, constant term $-\cos(\omega\tau)$, and spatial scale $\kappa$, we use $\sqrt{A^2-\cos^2(\omega\tau)}=A\sin\theta(t)$. The identity also holds by continuity when $\cos(\omega\tau)=0$. With the Fourier normalization in Eq.~\eqref{eq:5.15}, we obtain:
\begin{widetext}
\begin{equation}
A_{K,c}(k,t)
=\frac{M(t)}{A\kappa\sin\theta(t)}\times\frac{\sinh\left[
(\pi-\theta(t))|k|/\kappa
\right]
}{
\sinh\left(\pi|k|/\kappa\right)
},
\qquad k\neq0.
\label{eq:5.53}
\end{equation}
\end{widetext}

In this case, the normalized far-field backgrounds are identical. The localized perturbation is also integrable. Therefore, the apparent singularity at $k=0$ in Eq.~\eqref{eq:5.53} is removable. Its continuous limit is
\begin{equation}
A_{K,c}(0,t)
=
\frac{M(t)}{A\kappa\sin\theta(t)}
\frac{\pi-\theta(t)}{\pi}.
\label{eq:5.54}
\end{equation}

The full normalized physical spectrum consists of the background Dirac delta term and the continuous spectrum:
\begin{equation}
A_K(k,t)=\delta(k)+A_{K,c}(k,t).
\label{eq:5.55}
\end{equation}

The solution in Eq.~\eqref{eq:5.50} is even in the spatial variable. Its continuous spectrum therefore satisfies
\begin{equation}
A_{K,c}(k,t)=A_{K,c}(-k,t).
\label{eq:5.56}
\end{equation}

This result is consistent with Sec.~V~B. General nondegenerate KM-like solutions may have asymmetric single-component spectra. In contrast, the even-symmetric KM solution considered here has a symmetric single-component spectrum. Figure~6 shows its spatiotemporal evolution and exact continuous spectrum. At $t=T_K/4$, independent numerical integration of the background-subtracted normalized field, using evenness on $0\leq x\leq45$, gives $A_{K,c}(0,T_K/4)\simeq-0.35355339i$ and $A_{K,c}(1,T_K/4)\simeq-0.27877894i$, in agreement with Eqs.~\eqref{eq:5.53} and \eqref{eq:5.54}. This nonzero-time test checks the contribution of the sine term that vanishes at $t=0$. The scalar reduction confirms the existence of a KM branch with a strictly periodic normalized field, but does not classify general asymmetric KM solutions with periodic envelopes.


\begin{figure*}[tbp]
\centering


\begin{minipage}[c]{0.32\textwidth}
    \centering
    \includegraphics[
        width=\linewidth,
    ]{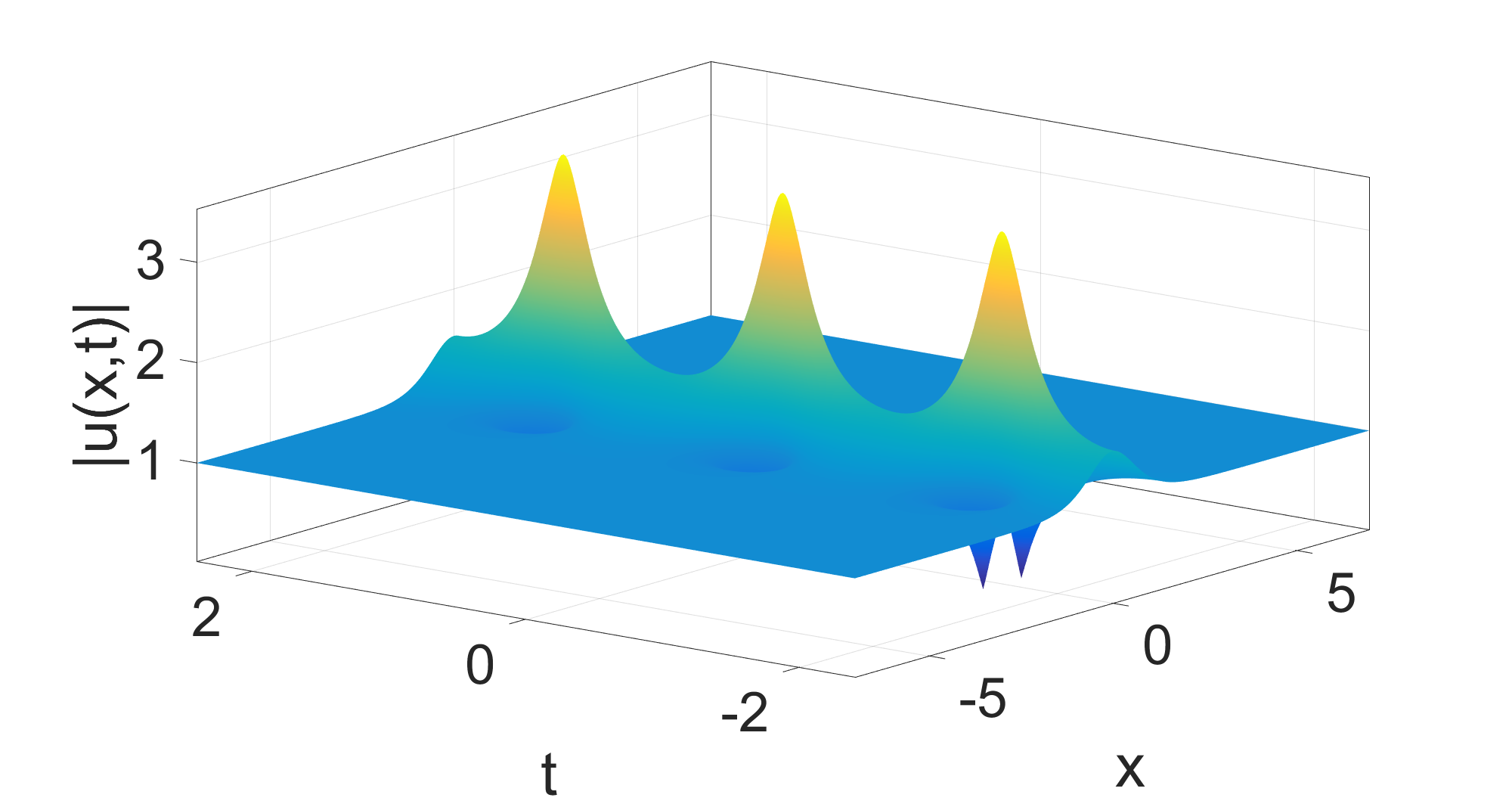}

    \small (a)
\end{minipage}
\hfill
\begin{minipage}[c]{0.32\textwidth}
    \centering
    \includegraphics[
        width=\linewidth,
    ]{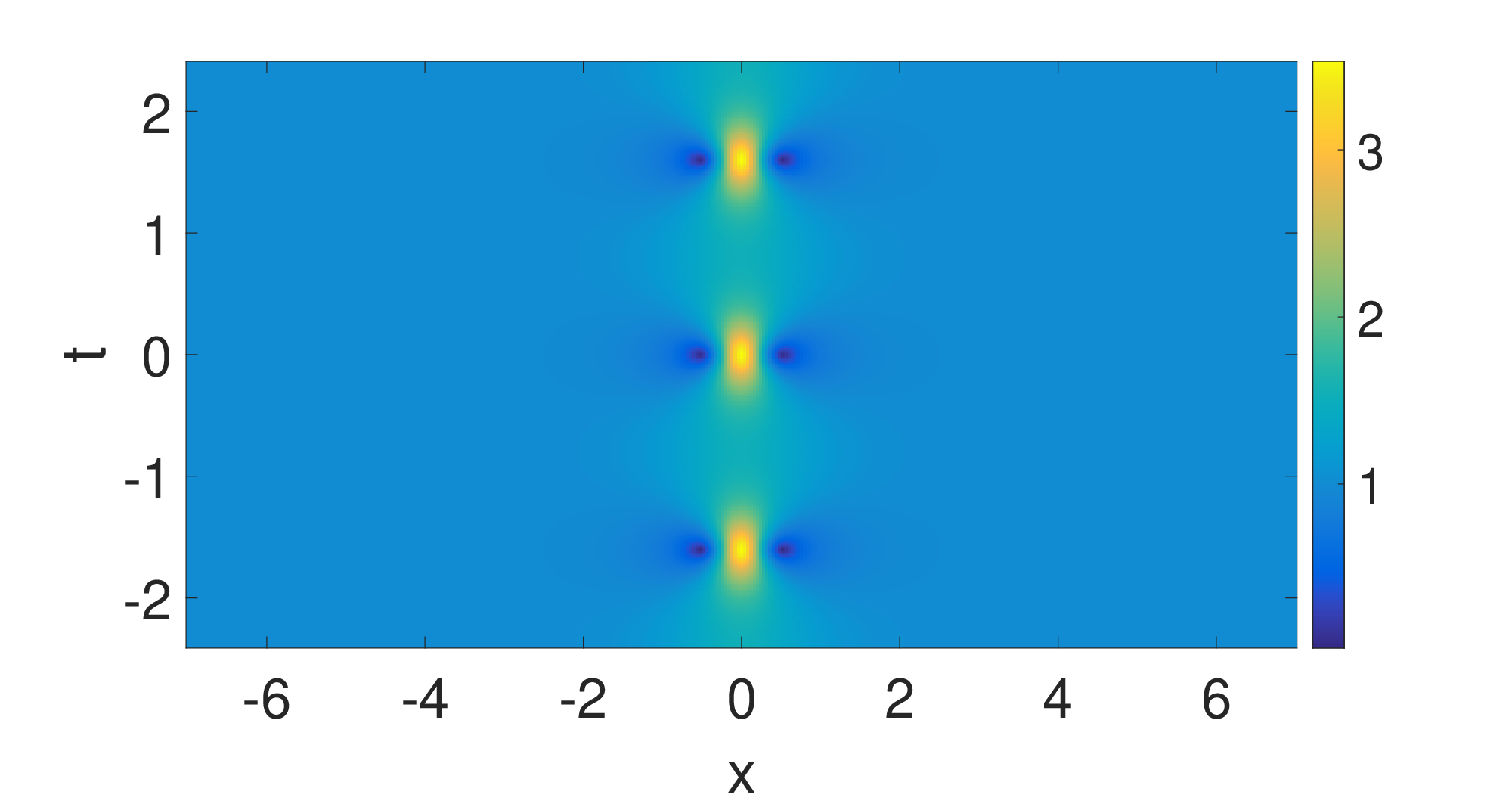}

    \small (b)
\end{minipage}
\hfill
\begin{minipage}[c]{0.32\textwidth}
    \centering
    \includegraphics[
        width=\linewidth,
    ]{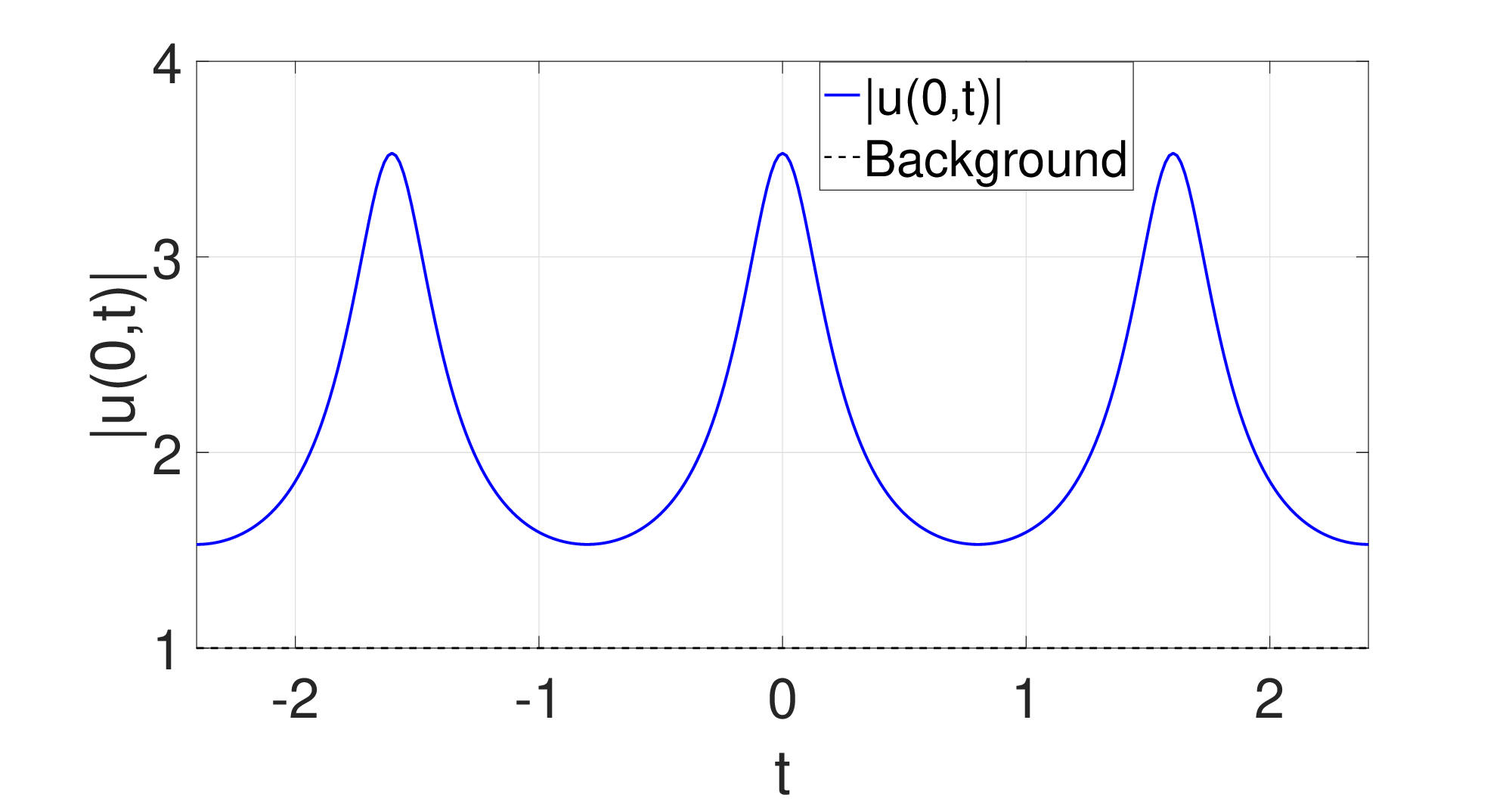}

    \small (c)
\end{minipage}

\par\vspace{8pt}


\begin{minipage}[c]{0.32\textwidth}
    \centering
    \includegraphics[
        width=\linewidth,
    ]{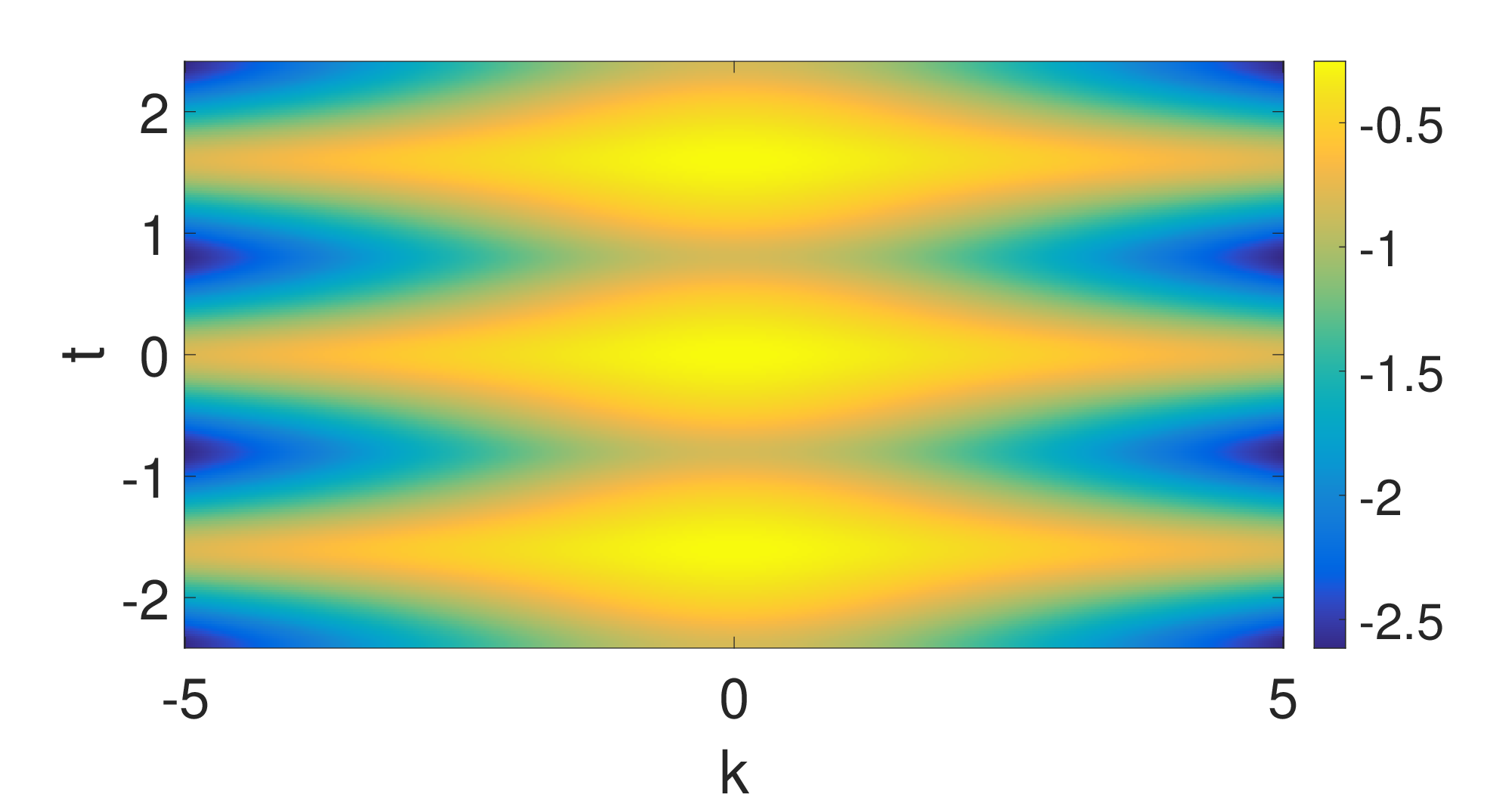}

    \small (d)
\end{minipage}
\hfill
\begin{minipage}[c]{0.32\textwidth}
    \centering
    \includegraphics[
        width=\linewidth,
    ]{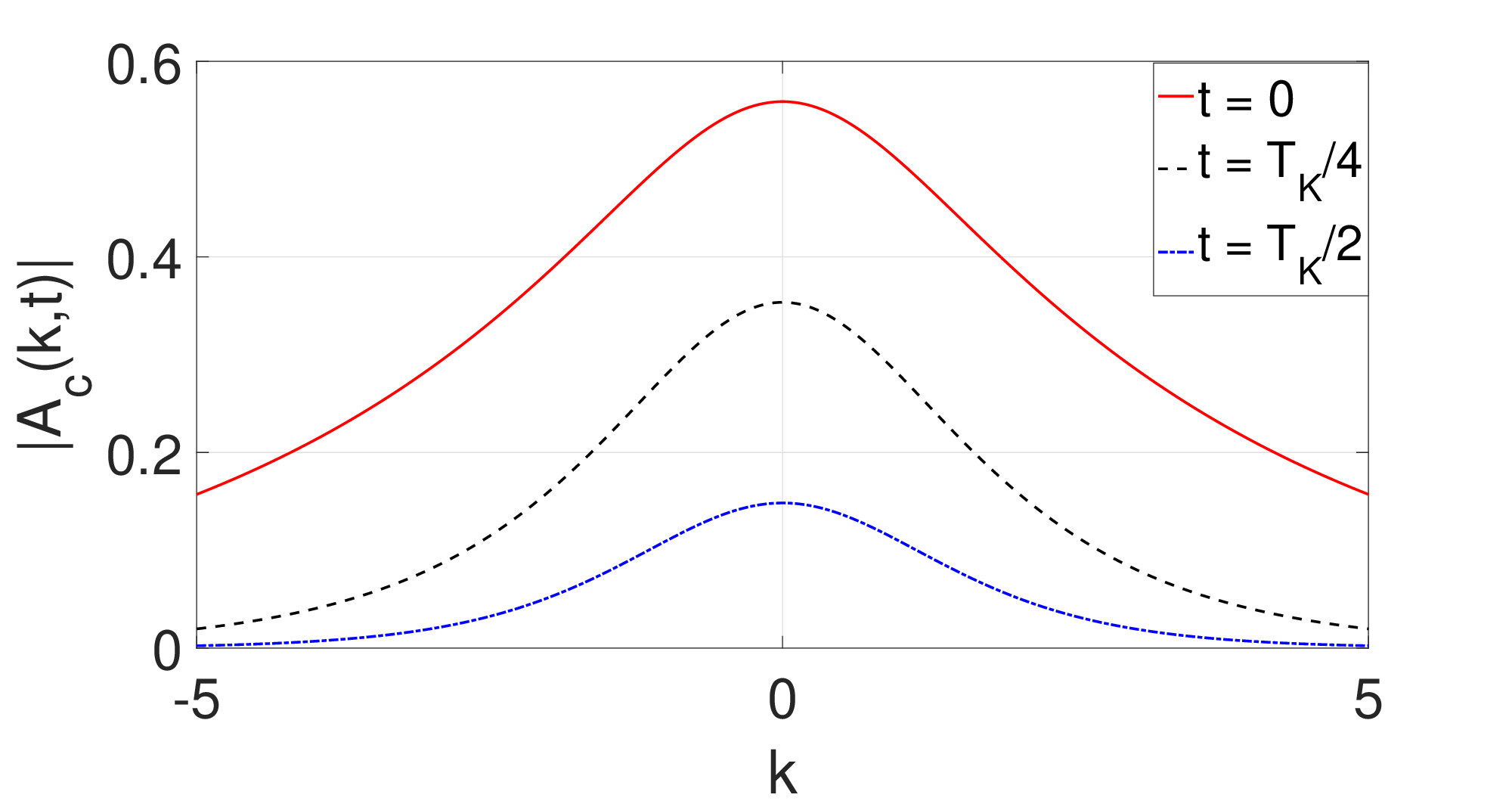}

    \small (e)
\end{minipage}
\hfill
\begin{minipage}[c]{0.32\textwidth}
    \centering
    \resizebox{\linewidth}{!}{%
    \begin{tikzpicture}[x=0.49cm,y=6.4cm, font=\scriptsize]
        \draw[gray!35,very thin] (-5,0.1)--(5,0.1) (-5,0.2)--(5,0.2)
            (-5,0.3)--(5,0.3);
        \draw[black,thin] (-5,0) rectangle (5,0.4);
        \foreach \x in {-5,0,5} {
            \draw (\x,0)--(\x,-0.008) node[below,inner sep=1pt] {$\x$};
        }
        \foreach \y/\lab in {0/0,0.1/0.1,0.2/0.2,0.3/0.3,0.4/0.4} {
            \draw (-5,\y)--(-5.12,\y) node[left,inner sep=1pt] {$\lab$};
        }
        \node at (0,-0.06) {$k$};
        \node[rotate=90] at (-6.45,0.20) {$|A_{K,c}(k,T_K/4)|$};
        \begin{scope}
            \clip (-5,0) rectangle (5,0.4);
            \draw[red,thick] plot coordinates {(-5.00,0.01960092) (-4.90,0.02105535) (-4.80,0.02261729) (-4.70,0.02429459) (-4.60,0.02609563) (-4.50,0.02802942) (-4.40,0.03010552) (-4.30,0.03233420) (-4.20,0.03472636) (-4.10,0.03729365) (-4.00,0.04004844) (-3.90,0.04300388) (-3.80,0.04617391) (-3.70,0.04957326) (-3.60,0.05321748) (-3.50,0.05712294) (-3.40,0.06130676) (-3.30,0.06578683) (-3.20,0.07058170) (-3.10,0.07571051) (-3.00,0.08119284) (-2.90,0.08704850) (-2.80,0.09329736) (-2.70,0.09995896) (-2.60,0.10705214) (-2.50,0.11459457) (-2.40,0.12260208) (-2.30,0.13108796) (-2.20,0.14006204) (-2.10,0.14952963) (-2.00,0.15949030) (-1.90,0.16993640) (-1.80,0.18085156) (-1.70,0.19220883) (-1.60,0.20396891) (-1.50,0.21607820) (-1.40,0.22846698) (-1.30,0.24104777) (-1.20,0.25371406) (-1.10,0.26633967) (-1.00,0.27877894) (-0.90,0.29086797) (-0.80,0.30242721) (-0.70,0.31326555) (-0.60,0.32318580) (-0.50,0.33199175) (-0.40,0.33949622) (-0.30,0.34552977) (-0.20,0.34994945) (-0.10,0.35264663) (0.00,0.35355339) (0.10,0.35264663) (0.20,0.34994945) (0.30,0.34552977) (0.40,0.33949622) (0.50,0.33199175) (0.60,0.32318580) (0.70,0.31326555) (0.80,0.30242721) (0.90,0.29086797) (1.00,0.27877894) (1.10,0.26633967) (1.20,0.25371406) (1.30,0.24104777) (1.40,0.22846698) (1.50,0.21607820) (1.60,0.20396891) (1.70,0.19220883) (1.80,0.18085156) (1.90,0.16993640) (2.00,0.15949030) (2.10,0.14952963) (2.20,0.14006204) (2.30,0.13108796) (2.40,0.12260208) (2.50,0.11459457) (2.60,0.10705214) (2.70,0.09995896) (2.80,0.09329736) (2.90,0.08704850) (3.00,0.08119284) (3.10,0.07571051) (3.20,0.07058170) (3.30,0.06578683) (3.40,0.06130676) (3.50,0.05712294) (3.60,0.05321748) (3.70,0.04957326) (3.80,0.04617391) (3.90,0.04300388) (4.00,0.04004844) (4.10,0.03729365) (4.20,0.03472636) (4.30,0.03233420) (4.40,0.03010552) (4.50,0.02802942) (4.60,0.02609563) (4.70,0.02429459) (4.80,0.02261729) (4.90,0.02105535) (5.00,0.01960092)};
            \draw[blue,fill=white,line width=0.45pt] (-5.00,0.01960092) circle[radius=1.35pt];
            \draw[blue,fill=white,line width=0.45pt] (-4.50,0.02802942) circle[radius=1.35pt];
            \draw[blue,fill=white,line width=0.45pt] (-4.00,0.04004844) circle[radius=1.35pt];
            \draw[blue,fill=white,line width=0.45pt] (-3.50,0.05712294) circle[radius=1.35pt];
            \draw[blue,fill=white,line width=0.45pt] (-3.00,0.08119284) circle[radius=1.35pt];
            \draw[blue,fill=white,line width=0.45pt] (-2.50,0.11459457) circle[radius=1.35pt];
            \draw[blue,fill=white,line width=0.45pt] (-2.00,0.15949030) circle[radius=1.35pt];
            \draw[blue,fill=white,line width=0.45pt] (-1.50,0.21607820) circle[radius=1.35pt];
            \draw[blue,fill=white,line width=0.45pt] (-1.00,0.27877894) circle[radius=1.35pt];
            \draw[blue,fill=white,line width=0.45pt] (-0.50,0.33199175) circle[radius=1.35pt];
            \draw[blue,fill=white,line width=0.45pt] (0.00,0.35355339) circle[radius=1.35pt];
            \draw[blue,fill=white,line width=0.45pt] (0.50,0.33199175) circle[radius=1.35pt];
            \draw[blue,fill=white,line width=0.45pt] (1.00,0.27877894) circle[radius=1.35pt];
            \draw[blue,fill=white,line width=0.45pt] (1.50,0.21607820) circle[radius=1.35pt];
            \draw[blue,fill=white,line width=0.45pt] (2.00,0.15949030) circle[radius=1.35pt];
            \draw[blue,fill=white,line width=0.45pt] (2.50,0.11459457) circle[radius=1.35pt];
            \draw[blue,fill=white,line width=0.45pt] (3.00,0.08119284) circle[radius=1.35pt];
            \draw[blue,fill=white,line width=0.45pt] (3.50,0.05712294) circle[radius=1.35pt];
            \draw[blue,fill=white,line width=0.45pt] (4.00,0.04004844) circle[radius=1.35pt];
            \draw[blue,fill=white,line width=0.45pt] (4.50,0.02802942) circle[radius=1.35pt];
            \draw[blue,fill=white,line width=0.45pt] (5.00,0.01960092) circle[radius=1.35pt];
        \end{scope}
        \draw[red,thick] (1.3,0.382)--(2.1,0.382);
        \node[anchor=west,inner sep=1pt,font=\tiny] at (2.12,0.382) {Analytical};
        \draw[blue,fill=white,line width=0.45pt] (1.7,0.355) circle[radius=1.35pt];
        \node[anchor=west,inner sep=1pt,font=\tiny] at (2.12,0.355) {Numerical};
    \end{tikzpicture}}

    \small (f)
\end{minipage}

\caption{
Spatiotemporal evolution and exact continuous physical spectra of a Kuznetsov--Ma soliton with a strictly periodic envelope under the even-symmetric reduction.
(a) Three-dimensional amplitude profile;
(b) spatiotemporal amplitude density;
(c) temporal evolution at $x=0$;
(d) evolution of the continuous spectrum;
(e) spectral profiles at different times;
(f) comparison between the analytical spectrum (solid line) and independent numerical Fourier integration (open circles) at $t=T_K/4$.
The parameters are $\sigma=1$, $a=0$, $c=1$, and $\eta=0.8$.
}
\label{fig:strict_KM}

\end{figure*}

Unlike the nondegenerate KM-like solutions, the even-symmetric KM solution is spatially localized and has a strictly periodic normalized field. Its continuous spectrum is also even in wavenumber. These two classes of solutions must be treated separately. In particular, the quartic palindromic residue formula derived for the nondegenerate DT in Sec.~V~B should not be directly applied to this degenerate special branch.

\section{Rogue waves and their exact physical spectra}

\subsection{Spectral degeneracy conditions for rogue waves and their relation to modulational instability}

Rogue waves are special solutions localized in both space and time. They can be obtained through the coalescence of Lax spectral roots associated with breathers. Wang and He \cite{WangHe-2024} constructed rogue-wave solutions of the present equation using a generalized DT. Here, we do not repeat their construction. Instead, we focus on the relation between the spectral degeneracy conditions and the MI discussed in Sec.~II. We consider the focusing case $\sigma=1$ and take $c>0$.

The cubic Lax spectral equation in Sec.~III is
\begin{equation}
\begin{aligned}
&F(\mu;\lambda)={}\mu^3-\lambda\mu^2-\left(a^2+2c^2+\lambda^2\right)\mu\\
&-\lambda\left(a^2-2c^2-\lambda^2\right)=0.
\end{aligned}
\label{eq:6.1}
\end{equation}

When $\mu_2\rightarrow\mu_1$, the two spectral roots coalesce. The repeated root $(\mu_0,\lambda_0)$ satisfies
\begin{equation}
F(\mu_0;\lambda_0)=0,\qquad
\partial_\mu F(\mu_0;\lambda_0)=0.
\label{eq:6.2}
\end{equation}

Eliminating $\mu_0$ gives the following equation
\begin{widetext}
\begin{equation}
48a^2\lambda_0^4-\left(24a^4-120a^2c^2-12c^4\right)\lambda_0^2+3\left(a^2+2c^2\right)^3=0.
\label{eq:6.3}
\end{equation}
\end{widetext}

For $a\neq0$, dividing the quadratic discriminant of Eq.~\eqref{eq:6.3} in $\lambda_0^2$ by $144$ gives the normalized discriminant
\begin{equation}
\Delta_{RW}=-c^2(2a-c)^3(2a+c)^3=c^2(c^2-4a^2)^3.
\label{eq:6.4}
\end{equation}
At $a=0$, Eq.~\eqref{eq:6.3} is linear in $\lambda_0^2$, and Eq.~\eqref{eq:6.4} is understood by continuity in $a$.

When $|a|>c/2$, we have $\Delta_{RW}<0$. In this case, complex spectral parameters satisfying the requirements of the generalized DT can be selected to construct nontrivial rogue waves. This condition is sufficient for the present construction. However, it is not a general necessary condition for rogue-wave existence.

On the other hand, the focusing dispersion relation derived in Sec.~II is
\begin{equation}
\Omega_\pm^2=Q^2\left[a^2-c^2+\frac{Q^2}{4}\pm\sqrt{c^4-4a^2c^2+a^2Q^2}\right].
\label{eq:6.5}
\end{equation}

We define the discriminant function inside the square root as
\begin{equation}
\begin{aligned}
D_{MI}(Q)&=c^4-4a^2c^2+a^2Q^2,\\
D_{MI}(0)&=c^2(c^2-4a^2).
\end{aligned}
\label{eq:6.6}
\end{equation}

Thus, the two discriminants satisfy the exact relation
\begin{equation}
\Delta_{RW}
=\frac{[D_{MI}(0)]^3}{c^4},
\qquad c>0.
\label{eq:6.7}
\end{equation}

Eq.~\eqref{eq:6.7} shows that the two discriminants have the same critical value $|a|=c/2$. This relation complements Eq.~\eqref{eq:3.25}, which links the coalescing-root limit directly to the long-wavelength dispersion branches. When $|a|>c/2$, the two branches $\Omega_\pm^2$ form a pair of nonreal complex conjugates for sufficiently small nonzero $Q$. The sufficient condition for rogue-wave construction is also satisfied in this parameter region.

It should be emphasized that $|a|=c/2$ is not the onset threshold of focusing MI. The background can still exhibit MI when $|a|<c/2$. Therefore, Eq.~\eqref{eq:6.7} establishes a connection between the transition of long-wavelength dispersion branches and the parameter region for rogue-wave spectral degeneracy. It does not imply a complete equivalence between MI and rogue-wave existence.

\subsection{Exact physical spectra of rogue waves}

Unlike spatially periodic Akhmediev breathers, rogue waves are localized in space. Their nontrivial physical spectra are therefore continuous. We consider two types of first-order double-peak rogue-wave solutions obtained by Wang and He \cite{WangHe-2024} (Eqs.~(121)--(126) therein):
\begin{equation}
\begin{aligned}
&u_R^{(j)}(x,t)
=
u_0^{(j)}(x,t)
\left[
1+\frac{F_j(x,t)+iG_j(x,t)}{D_j(x,t)}
\right],\\
&\quad j=1,2.
\end{aligned}
\label{eq:6.8}
\end{equation}
Here, $F_j$, $G_j$, and $D_j$ are real-coefficient polynomials given in Ref.\cite{WangHe-2024}.

In this work, we restrict our attention to the $\gamma_0=0$ members of the first-order rogue-wave family constructed in Ref.~\cite{WangHe-2024}. The two solutions considered below are therefore representative special cases. The spectral formulas derived in this section do not cover the full family with arbitrary $\gamma_0$.

The corresponding plane-wave backgrounds are
\begin{equation}
u_0^{(1)}=e^{i(x+3t/2)},
\qquad
u_0^{(2)}=e^{i(\sqrt{2}x/2+7t/4)}.
\label{eq:6.9}
\end{equation}


\begin{figure*}[tbp]
\centering


\begin{minipage}[c]{0.48\textwidth}
    \centering
    \includegraphics[
        width=\linewidth,
    ]{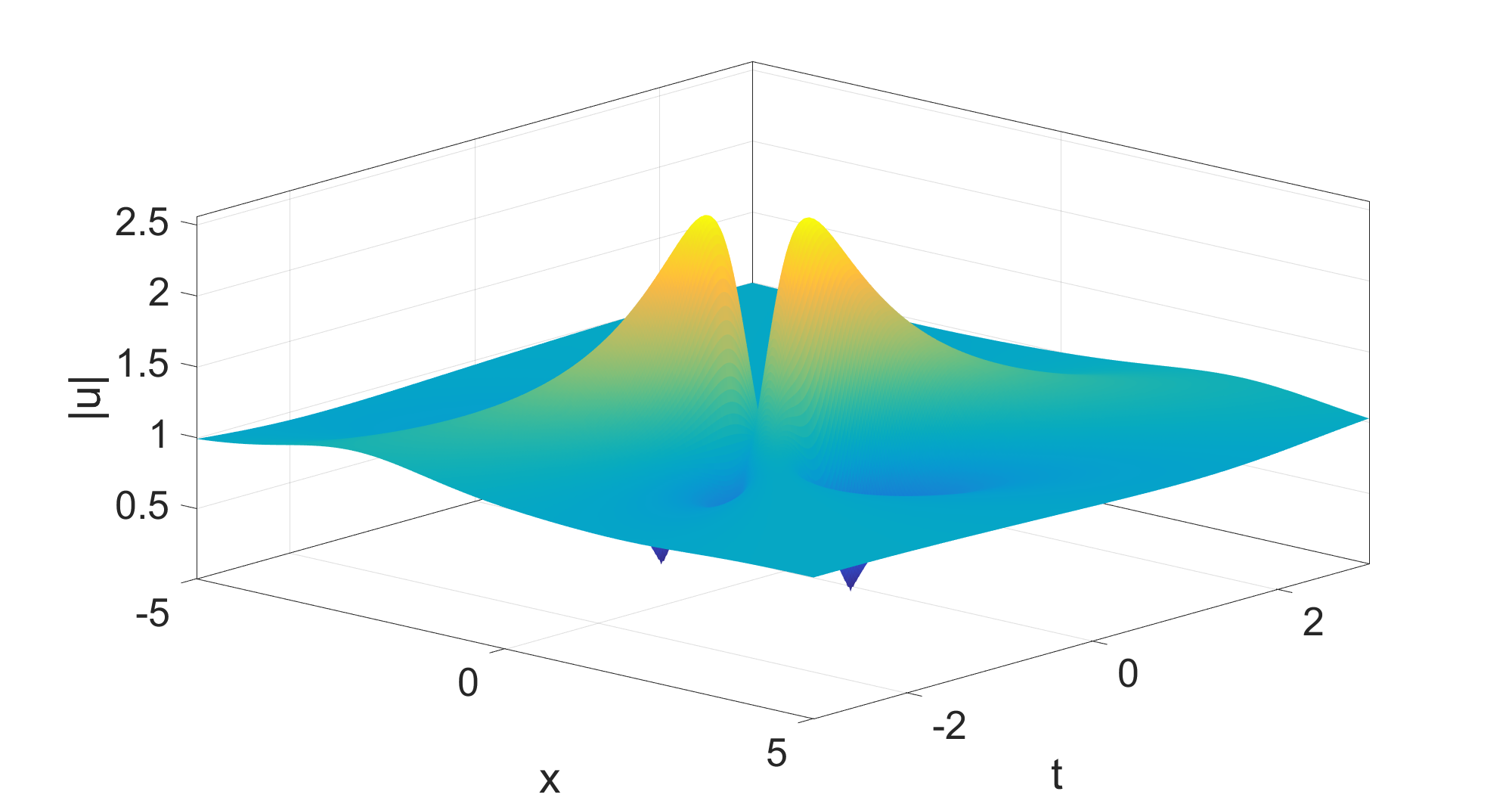}

    \small (a)
\end{minipage}
\hfill
\begin{minipage}[c]{0.48\textwidth}
    \centering
    \includegraphics[
        width=\linewidth,
    ]{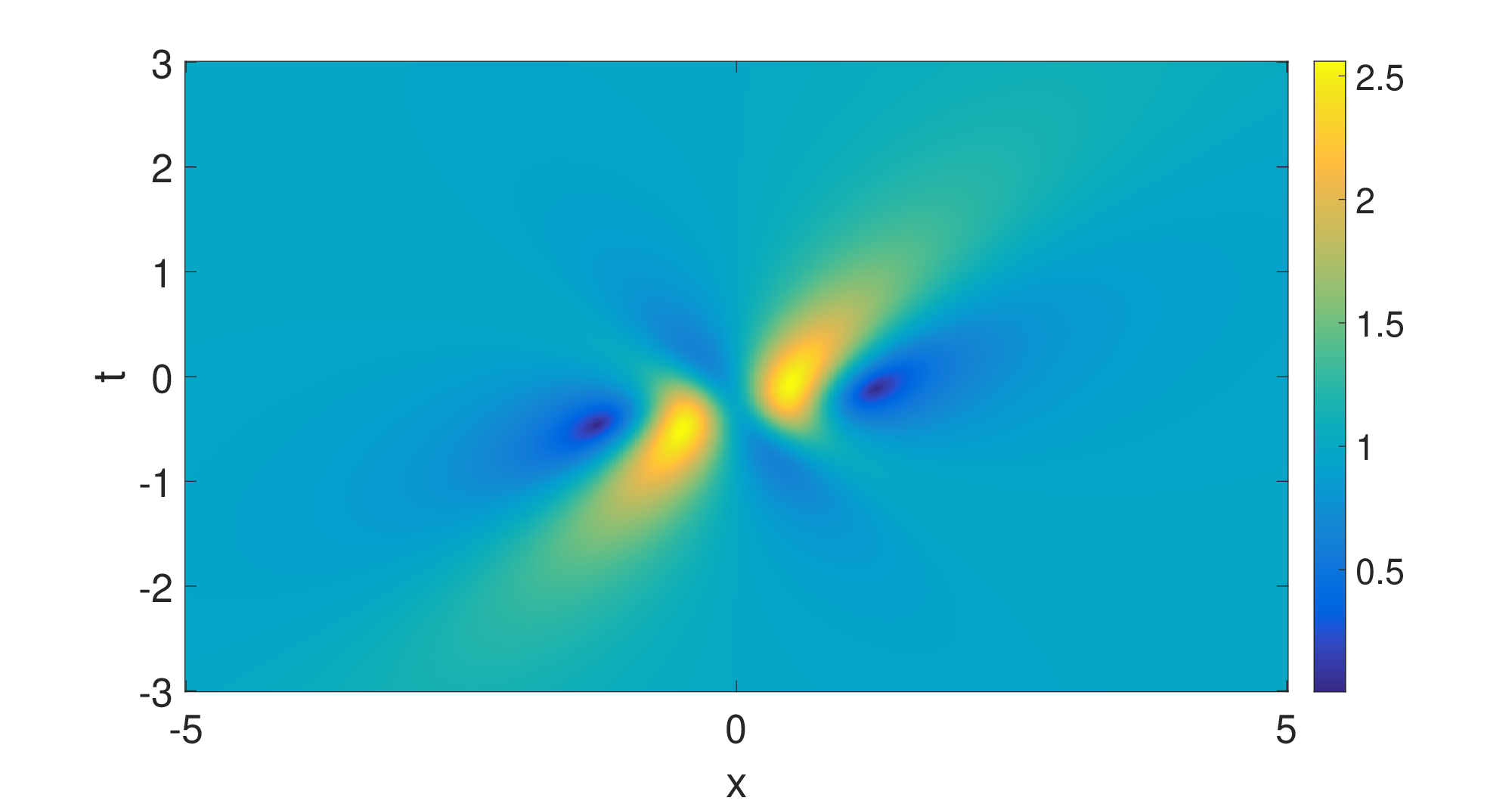}

    \small (b)
\end{minipage}

\par\vspace{8pt}


\begin{minipage}[c]{0.48\textwidth}
    \centering
    \includegraphics[
        width=\linewidth,
    ]{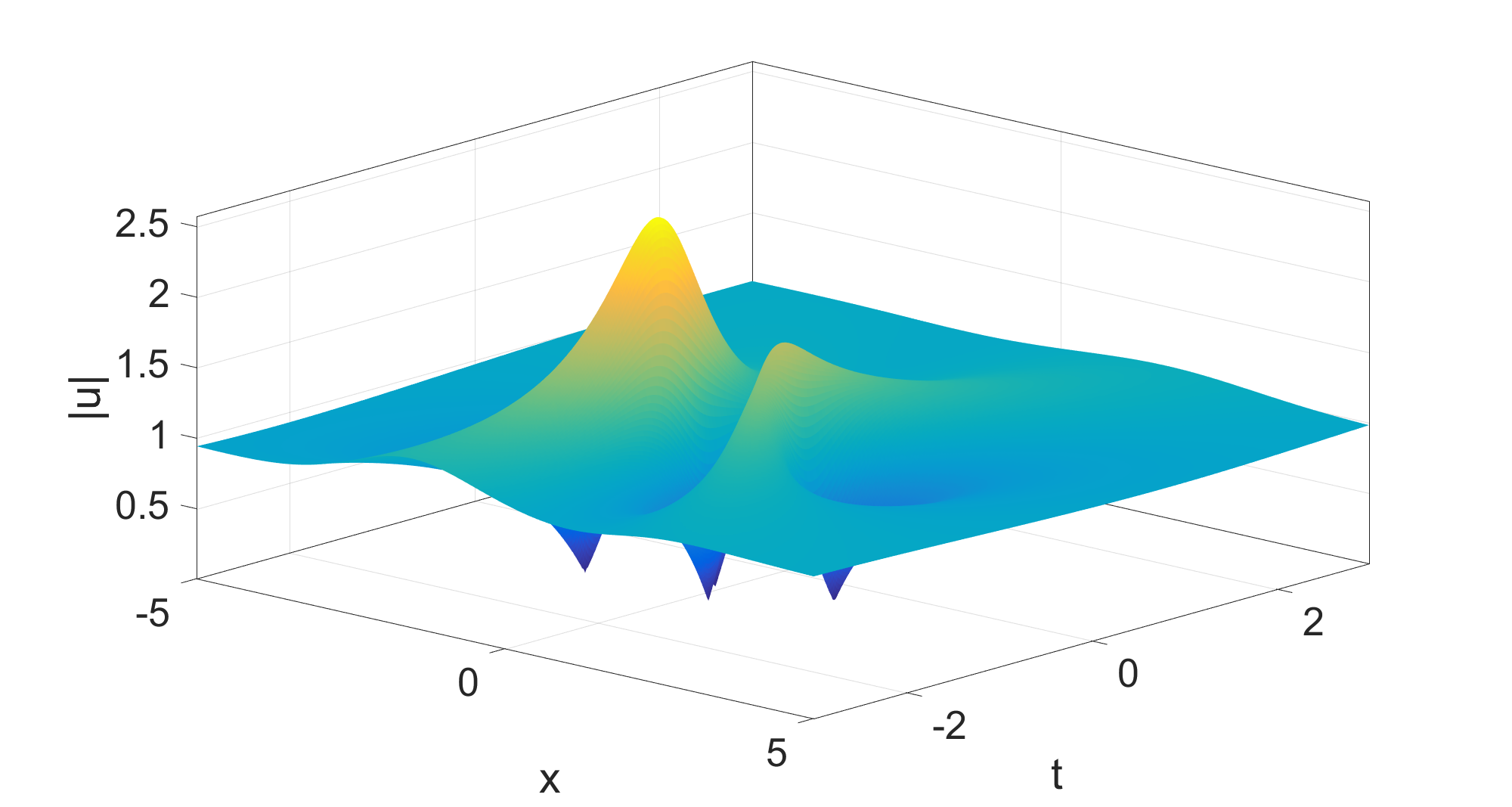}

    \small (c)
\end{minipage}
\hfill
\begin{minipage}[c]{0.48\textwidth}
    \centering
    \includegraphics[
        width=\linewidth,
    ]{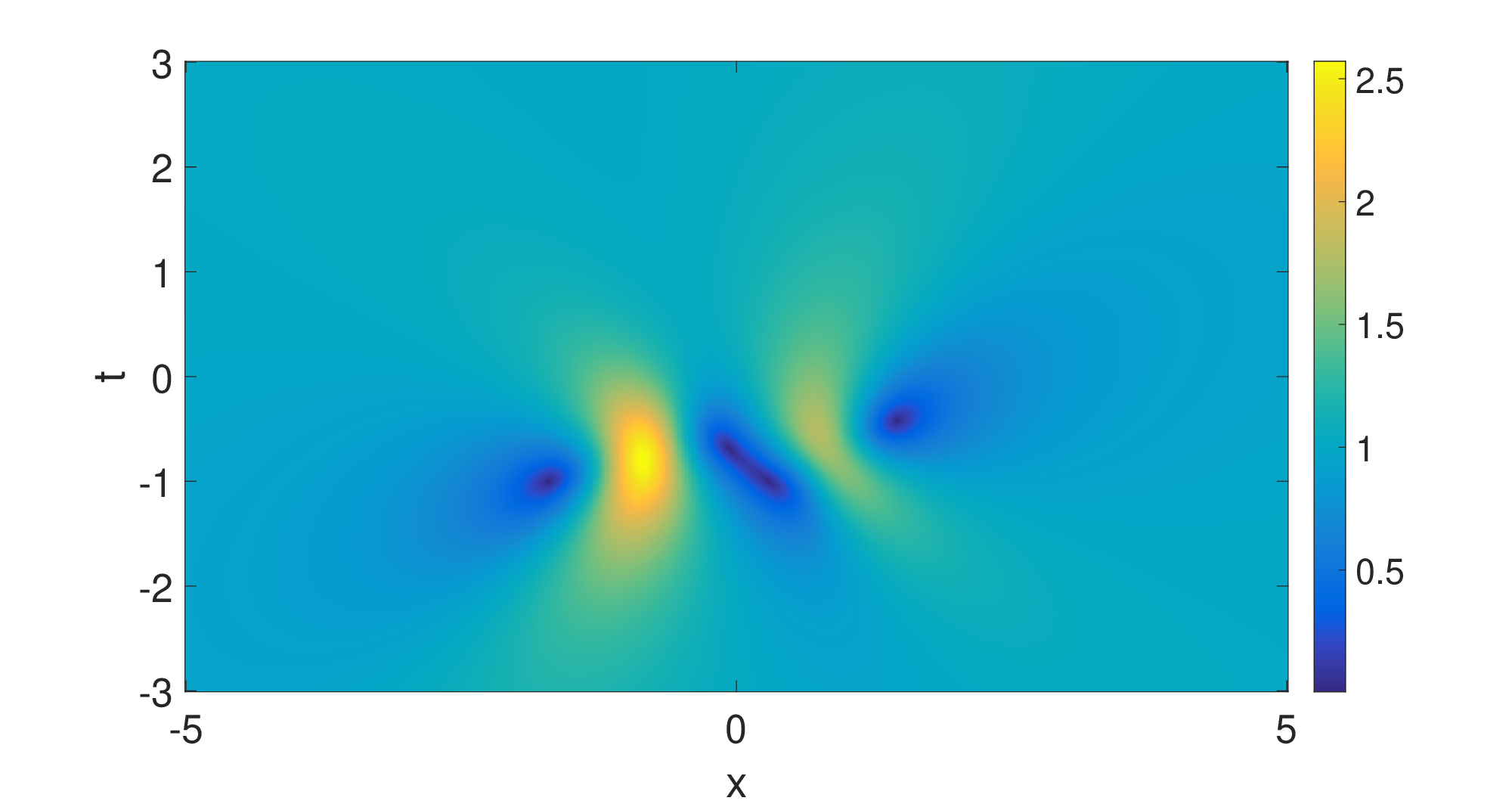}

    \small (d)
\end{minipage}

\caption{
Spatiotemporal evolution of two types of first-order rogue waves.
(a), (b) Three-dimensional amplitude profile and spatiotemporal amplitude density of the first type;
(c), (d) corresponding profiles of the second type.
The parameters are $\sigma=1$ and $c=1$, with $a=1$ for the first type and $a=\sqrt{2}/2$ for the second type.
}
\label{fig:RW_profile}

\end{figure*}

Figure~7 shows the spatiotemporal evolution of the two types of first-order double-peak rogue waves. Both solutions are localized in space and time. However, their peak distributions and wave profiles differ. We now derive their exact continuous physical spectra.

We define the normalized Fourier spectrum in the sense of tempered distributions as
\begin{equation}
A_j(k,t)
=
\frac{1}{2\pi}
\int_{-\infty}^{+\infty}
\frac{u_R^{(j)}(x,t)}{u_0^{(j)}(x,t)}
e^{-ikx}\,dx.
\label{eq:6.10}
\end{equation}
Here, $k$ is the carrier-relative wavenumber; the full-field wavenumber is $a_j+k$, with $a_1=1$ and $a_2=\sqrt{2}/2$.

Let $q_j=u_R^{(j)}/u_0^{(j)}$. Its far-field background is
\begin{equation}
q_{1,\infty}
=
\frac{-1+i\sqrt{3}}{2},
\qquad
q_{2,\infty}=i.
\label{eq:6.11}
\end{equation}
The Fourier spectrum can then be decomposed into
\begin{equation}
A_j(k,t)
=
q_{j,\infty}\delta(k)+A_{j,c}(k,t),
\label{eq:6.12}
\end{equation}
where
\begin{equation}
A_{j,c}(k,t)
=
\frac{1}{2\pi}
\int_{-\infty}^{+\infty}
\left[q_j(x,t)-q_{j,\infty}\right]
e^{-ikx}\,dx.
\label{eq:6.13}
\end{equation}

The denominators of both rogue-wave solutions are quartic polynomials. For the first type, we have
\begin{equation}
D_1(x,t)
=
6x^4+2(3t^2+\sqrt{3}t+1)^2.
\label{eq:6.14}
\end{equation}
Let
\[
r(t)
=
\frac{\sqrt{3t^2+\sqrt{3}t+1}}{3^{1/4}}.
\]
The four zeros of $D_1(x,t)$ are
\begin{equation}
z_{1,m}
=
r(t)e^{i(2m-1)\pi/4},
\qquad m=1,2,3,4.
\label{eq:6.15}
\end{equation}

For the second type, the denominator is
\begin{equation}
\begin{aligned}
&D_2(x,t)
={}(2x^2+t^2+2t)^2\\
&+4\left[(t^2+t+1)^2+(t+1)^2\right].
\end{aligned}
\label{eq:6.16}
\end{equation}
Its zeros satisfy
\begin{equation}
z_{2,m}^{\,2}=-\frac{t^2+2t}{2}
\pm i\sqrt{(t^2+t+1)^2+(t+1)^2}.
\label{eq:6.17}
\end{equation}
Each value on the right-hand side gives two square roots. Thus, both denominators have four distinct complex zeros. None of these zeros lies on the real axis.

We now apply the residue theorem to calculate the continuous spectra. For $k>0$, we close the integration contour in the lower half-plane. For $k<0$, we close it in the upper half-plane. The exact continuous spectra at nonzero wavenumbers are
\begin{widetext}
\begin{equation}
A_{j,c}(k,t)=
\begin{cases}
\displaystyle
-i\sum_{\operatorname{Im}z_{j,m}<0}
\frac{F_j(z_{j,m},t)+iG_j(z_{j,m},t)}
{D_j'(z_{j,m},t)}
e^{-ikz_{j,m}},
& k>0,\\[12pt]
\displaystyle
i\sum_{\operatorname{Im}z_{j,m}>0}
\frac{F_j(z_{j,m},t)+iG_j(z_{j,m},t)}
{D_j'(z_{j,m},t)}
e^{-ikz_{j,m}},
& k<0.
\end{cases}
\label{eq:6.18}
\end{equation}
\end{widetext}
Here, the derivatives of the denominator polynomials are
\begin{equation}
\begin{aligned}
D_1'(z,t)&=24z^3,\\
D_2'(z,t)&=8z(2z^2+t^2+2t).
\end{aligned}
\label{eq:6.19}
\end{equation}

From the leading coefficients in Appendix A.4, the background-subtracted fields satisfy
\begin{widetext}
\begin{equation*}
q_j-q_{j,\infty}=\frac{b_j}{x}+O(x^{-2}),
\qquad b_1=-\frac{\sqrt{3}+i}{2},\quad b_2=-\sqrt{2}.
\end{equation*}
\end{widetext}
Thus, Eq.~\eqref{eq:6.18} applies for $k\neq0$, with the Fourier integrals understood as oscillatory integrals. Taking the one-sided limits in Eq.~\eqref{eq:6.18}, the sum of all finite residues equals $b_j$, giving
\begin{widetext}
\begin{equation*}
A_{j,c}(0^+,t)-A_{j,c}(0^-,t)=-ib_j,\qquad -ib_1=\frac{-1+i\sqrt{3}}{2},\qquad -ib_2=i\sqrt{2}.
\end{equation*}
\end{widetext}
Hence, the non-Dirac part has a finite jump at $k=0$, rather than the principal-value singularity associated with unequal far-field backgrounds in Sec.~V~B. Spectral asymmetry and zero-frequency jumps have previously been investigated for Manakov rogue waves \cite{ChenLiu-2024}. Here, the complex spectral jump is explicitly determined by the coefficient of the $1/x$ spatial tail. Eq.~\eqref{eq:6.18} expresses the rational profiles as contributions from complex poles and provides an analytical basis for studying their spectral evolution.

The same residues determine the high-wavenumber spectral envelope. For $k>0$ the factor $e^{-ikz_{j,m}}$ has magnitude $e^{k\operatorname{Im}z_{j,m}}$; the upper-half-plane poles contribute for $k<0$. Define the denominator-based distance $h_j(t)=\min_m|\operatorname{Im}z_{j,m}(t)|$. The real even denominators imply
\[
|A_{j,c}(k,t)|=O(e^{-h_j(t)|k|}),\qquad |k|\to\infty.
\]
The bound may not be sharp if the nearest poles are canceled. For the first rogue wave, Eq.~\eqref{eq:6.15} gives
\[
h_1(t)=\frac{r(t)}{\sqrt{2}}=\frac{\sqrt{3t^2+\sqrt{3}t+1}}{\sqrt{2}\,3^{1/4}}.
\]
For the second, let $p(t)=(t^2+2t)/2$ and $b_*(t)=\sqrt{(t^2+t+1)^2+(t+1)^2}$. Taking the square roots in Eq.~\eqref{eq:6.17} gives
\[
h_2(t)=\sqrt{\frac{\sqrt{p^2(t)+b_*^2(t)}+p(t)}{2}}.
\]
The different functions $h_1$ and $h_2$ describe the different exponential decay scales of the two spectra. A small $h_j$ corresponds to a broader exponential envelope; $1/h_j$ is a characteristic tail scale rather than a root-mean-square spectral width. Interference among poles at equal distances can cause oscillations and zeros within the envelope.

For brevity, we denote the continuous spectrum in Eq.~\eqref{eq:6.18} by $A_{j,c}^{(u)}(k,t)$ for the $u$-component. By the reverse-space reflection relation, the corresponding $v$-component spectrum satisfies
\[
A_{j,c}^{(v)}(k,t)=A_{j,c}^{(u)}(-k,t),\qquad j=1,2.
\]
We further define the combined continuous spectral amplitude as
\begin{widetext}
\begin{equation}
S_{j,c}(k,t)
=
\sqrt{
\frac{
|A_{j,c}^{(u)}(k,t)|^2+|A_{j,c}^{(v)}(k,t)|^2
}{2}
},
\qquad j=1,2.
\label{eq:6.20}
\end{equation}
\end{widetext}
It follows immediately that
\[
S_{j,c}(k,t)=S_{j,c}(-k,t),\qquad k\neq0.
\]

Figure~8 shows the exact continuous spectra of the two types of first-order rogue waves. Both spectra exhibit broadening during the rogue-wave excitation, but their spectral distributions and temporal evolution differ. The individual-component spectral amplitudes are asymmetric in wavenumber, whereas the combined spectra remain symmetric due to the reverse-space constraint. Unlike the principal-value singularity of KM-like waves with unequal far-field backgrounds, the rogue-wave spectra have finite one-sided limits at zero wavenumber.

\begin{figure*}[tbp]
\centering


\begin{minipage}[c]{0.32\textwidth}
    \centering
    \includegraphics[
        width=\linewidth,
    ]{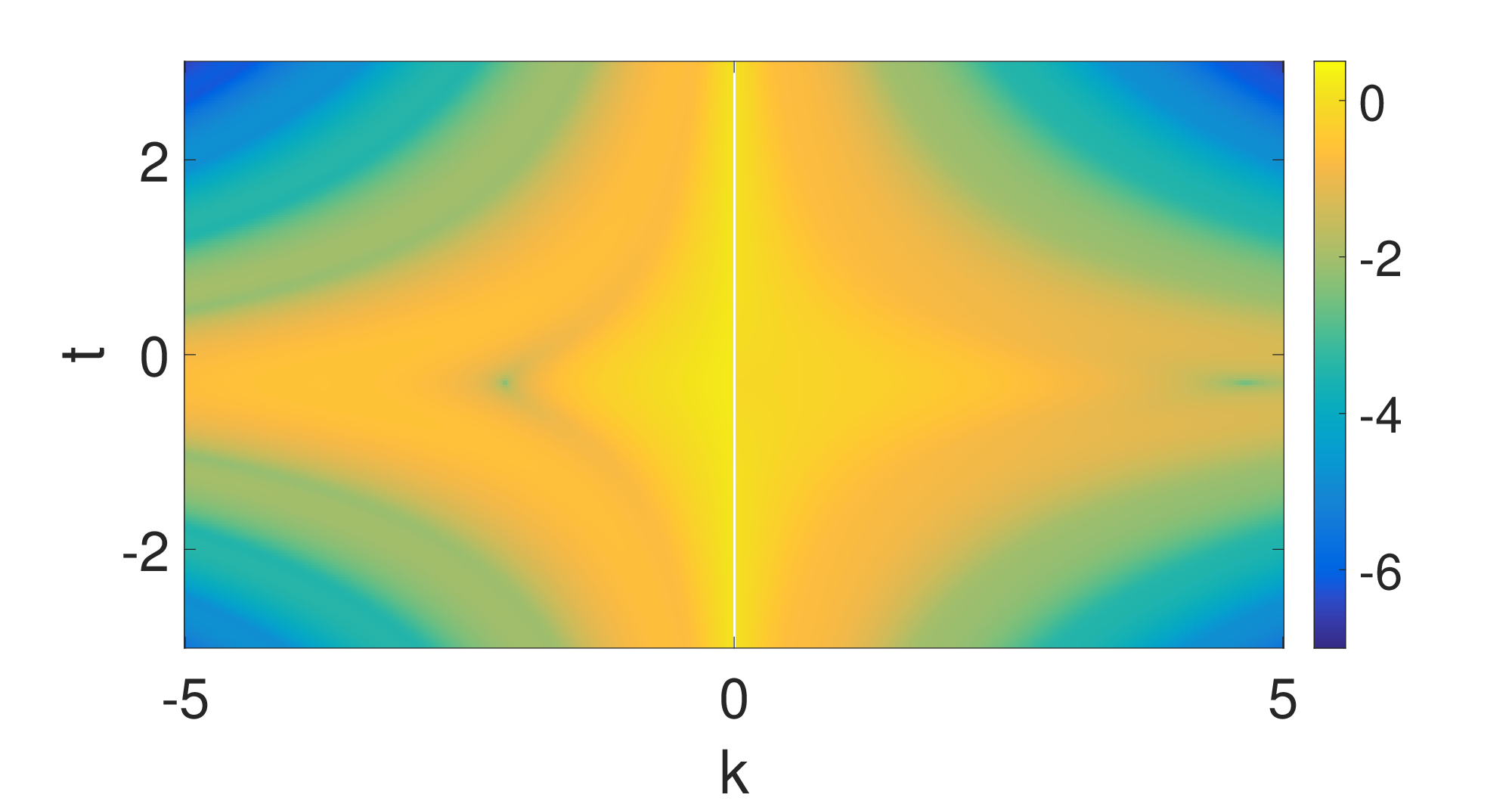}

    \small (a)
\end{minipage}
\hfill
\begin{minipage}[c]{0.32\textwidth}
    \centering
    \includegraphics[
        width=\linewidth,
    ]{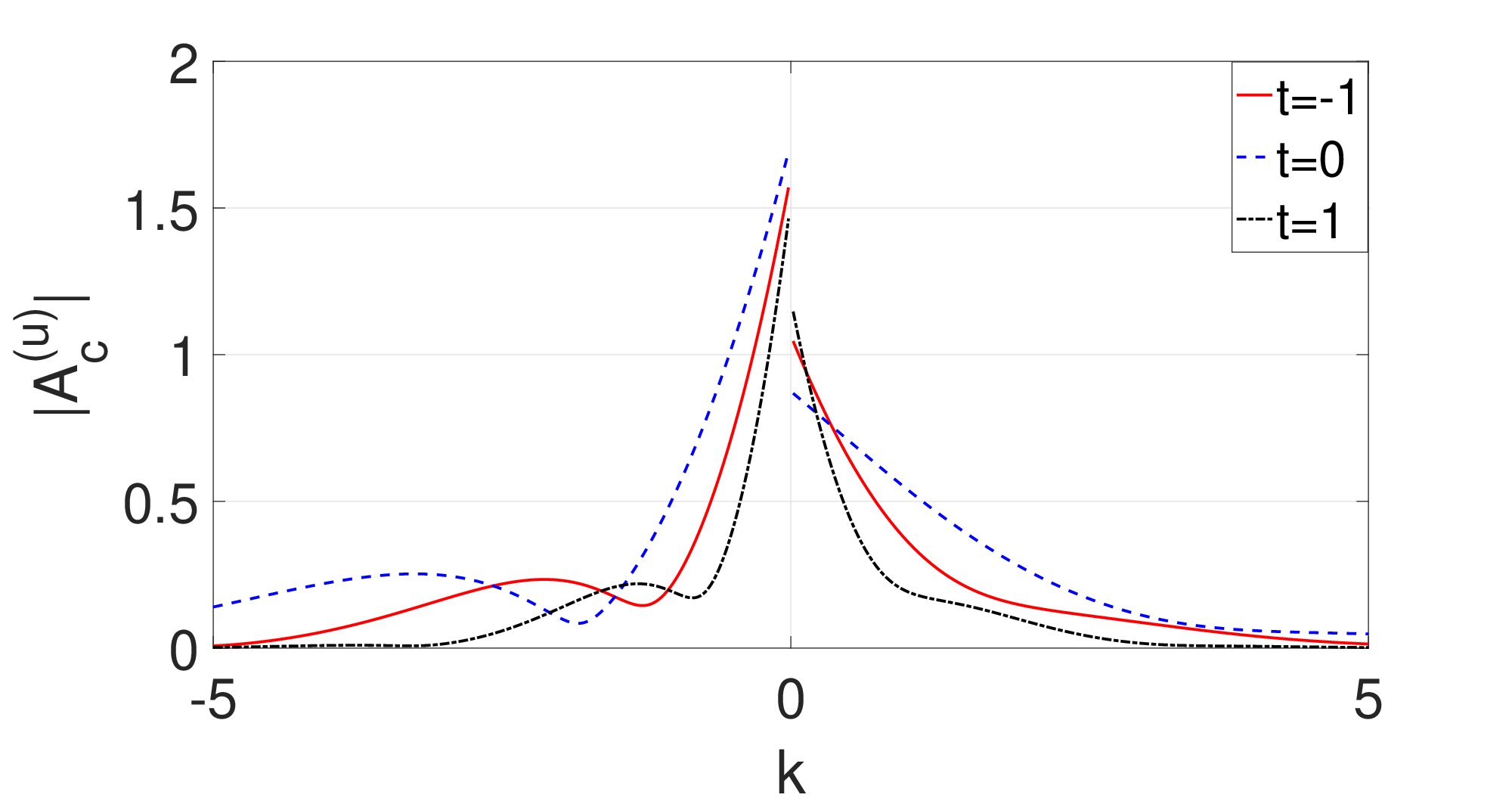}

    \small (b)
\end{minipage}
\hfill
\begin{minipage}[c]{0.32\textwidth}
    \centering
    \includegraphics[
        width=\linewidth,
    ]{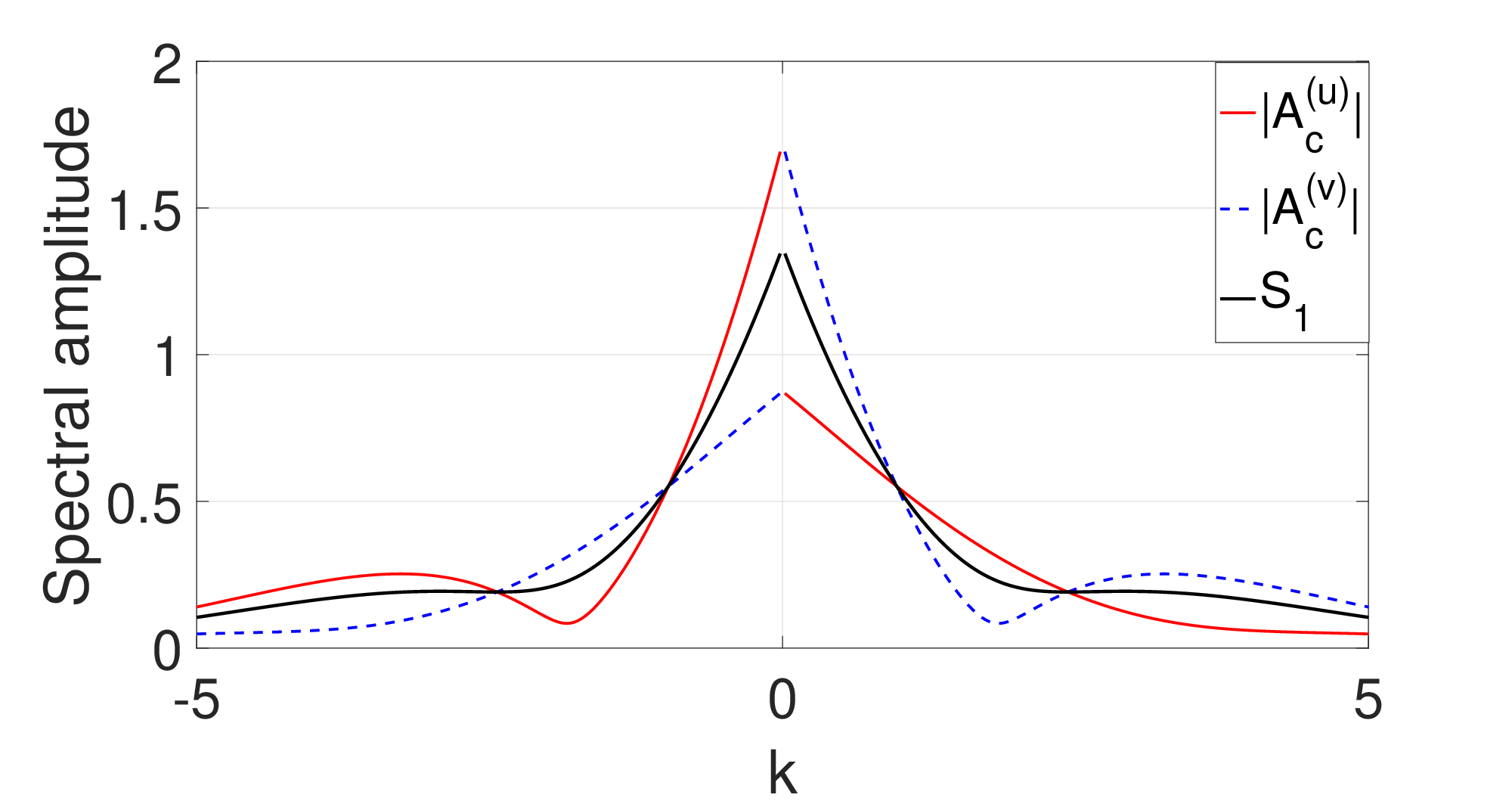}

    \small (c)
\end{minipage}

\par\vspace{8pt}


\begin{minipage}[c]{0.32\textwidth}
    \centering
    \includegraphics[
        width=\linewidth,
    ]{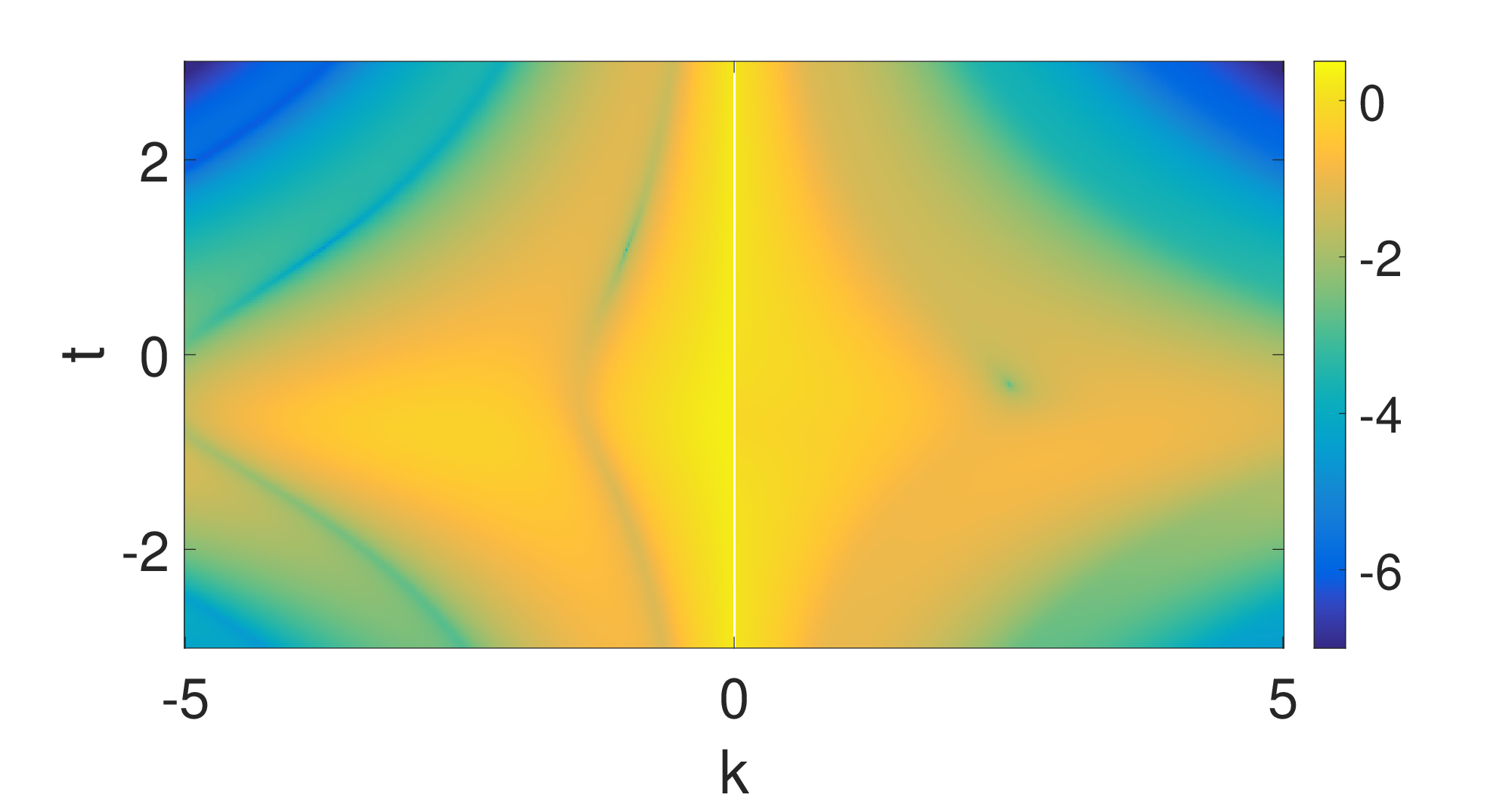}

    \small (d)
\end{minipage}
\hfill
\begin{minipage}[c]{0.32\textwidth}
    \centering
    \includegraphics[
        width=\linewidth,
    ]{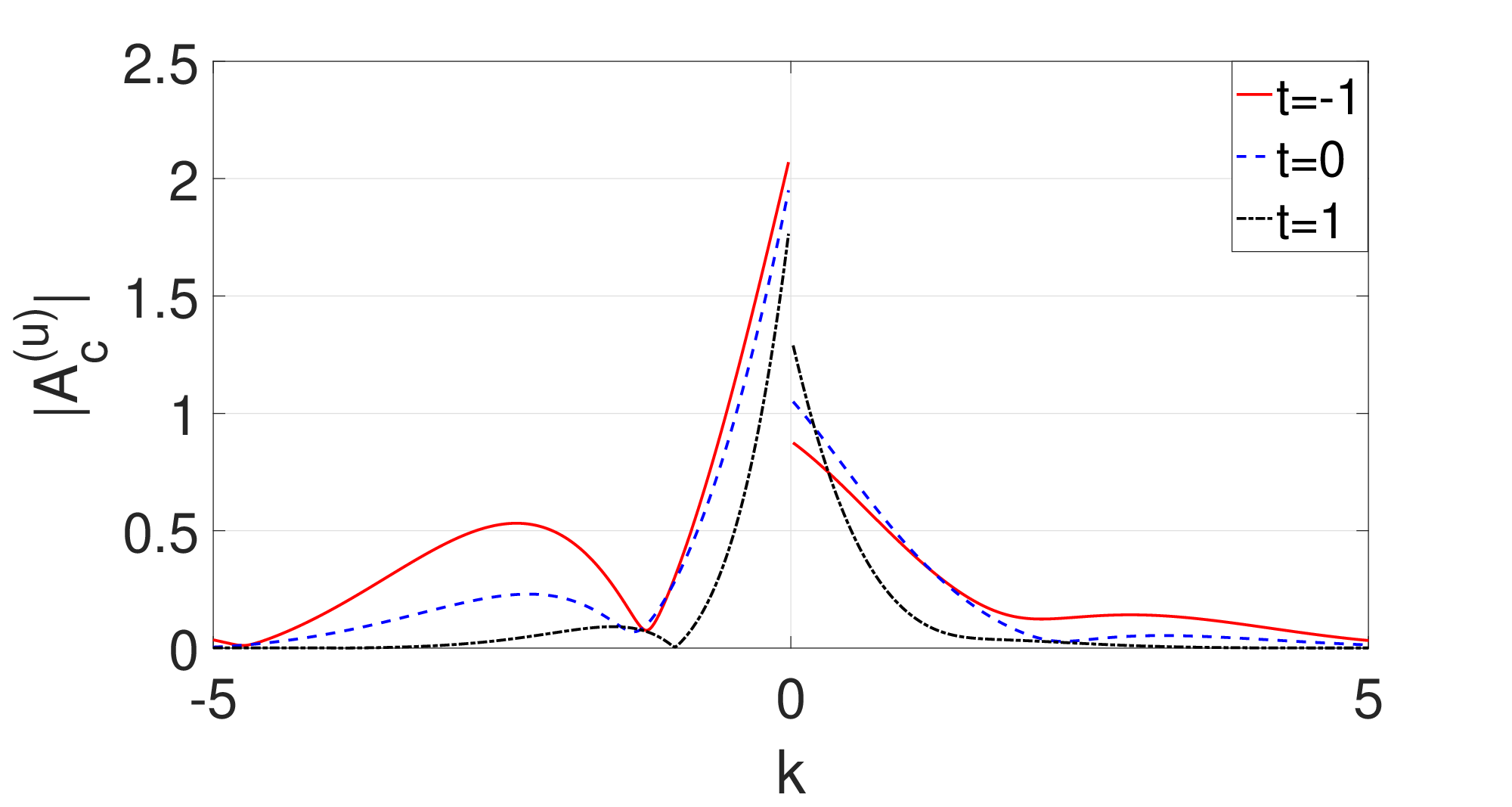}

    \small (e)
\end{minipage}
\hfill
\begin{minipage}[c]{0.32\textwidth}
    \centering
    \includegraphics[
        width=\linewidth,
    ]{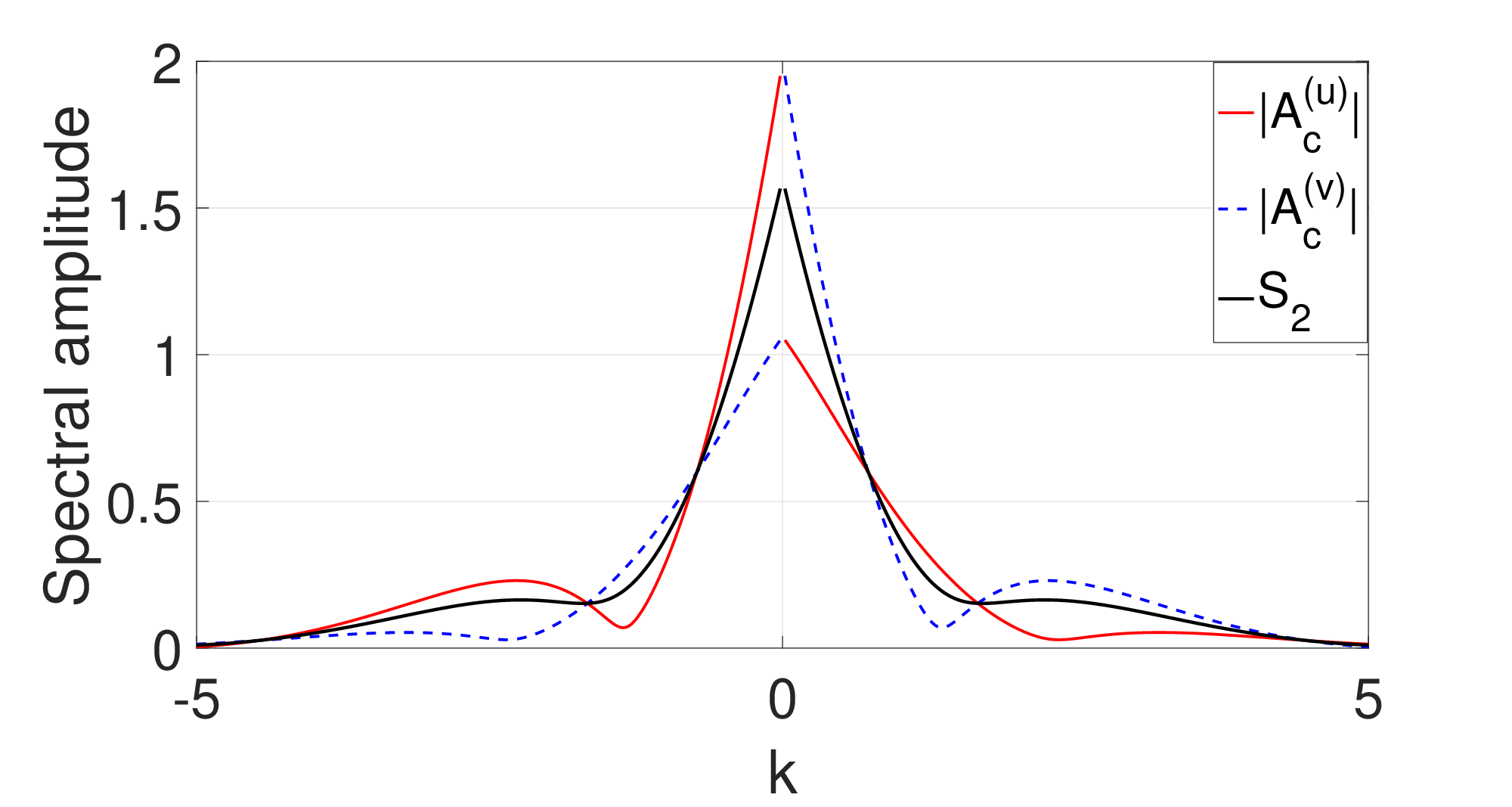}

    \small (f)
\end{minipage}

\caption{
Exact continuous physical spectra of two types of first-order rogue waves.
(a), (d) Temporal evolution of the logarithmic single-component spectral amplitudes;
(b), (e) spectral profiles at different times;
(c), (f) comparison of the two component spectra and the combined spectra at $t=0$.
The first and second rows correspond to the first and second types of rogue waves, respectively.
The parameters are the same as those in Figure~7.
The background Dirac delta terms are omitted, and the spectra are plotted for nonzero wavenumbers.
}
\label{fig:RW_spectra}

\end{figure*}

\paragraph{Spectral asymmetry and low-wavenumber behavior.}
The asymmetry in the preceding examples can be understood through the even and odd parts of the normalized field $q=u/u_0$:
\begin{widetext}
\[
q_e(x,t)=\frac{q(x,t)+q(-x,t)}{2},\qquad
q_o(x,t)=\frac{q(x,t)-q(-x,t)}{2}.
\]
\end{widetext}
Let $E$ and $O$ denote their Fourier coefficients for ABs, or their spectra away from $k=0$ for continuous spectra. With $A(k)=E(k)+O(k)$ and $A(-k)=E(k)-O(k)$ (or the corresponding discrete indices), we have
\begin{equation}
|A(k)|^2-|A(-k)|^2=4\operatorname{Re}[E(k)O^*(k)],
\label{eq:6.21}
\end{equation}
where the time dependence is suppressed. Meanwhile, the RMS combined spectral amplitude satisfies
\begin{equation}
S^2(k)=\frac{|A(k)|^2+|A(-k)|^2}{2}=|E(k)|^2+|O(k)|^2.
\label{eq:6.22}
\end{equation}
The cross term can produce single-component power asymmetry, whereas it cancels exactly in the combined power. A nonzero odd component alone does not guarantee asymmetry. Where the denominator is nonzero, the normalized power asymmetry is
\begin{equation}
\mathcal A(k,t)=\frac{|A(k)|^2-|A(-k)|^2}{|A(k)|^2+|A(-k)|^2}
=\frac{2\operatorname{Re}(EO^*)}{|E|^2+|O|^2},
\label{eq:6.23}
\end{equation}
with $|\mathcal A|\leq1$. The same identity holds for discrete sidebands. These are Fourier consequences of the reflection constraint, not identities restricted to particular DT solutions.

The zero-wavenumber behavior has a different origin. For KM-like waves with unequal spatial limits, the background step produces a principal-value $1/k$ term. For the even-symmetric KM soliton, the integrable background-subtracted field gives a continuous spectrum at zero. For the two rogue waves, the common far field and $1/x$ tail produce a finite jump in the complex non-Dirac spectrum. Thus, the low-wavenumber structure is governed by the far fields and their approach, while the exponential high-wavenumber envelope is governed by the complex poles.

Figure~9 illustrates the pole distances and the exponential envelopes for the representative solutions. The plotted bounds are obtained from the sums of the absolute residue contributions at $t=0$, using the denominator-based pole distances. The spectra lie below these bounds; the oscillations and differences between positive and negative wavenumbers arise from the complex residue sums. The curves in the upper panels give the time dependence of the pole distances rather than a second measure of the spectral amplitude.

\begin{figure*}[tbp]
\centering


\begin{minipage}[c]{0.32\textwidth}
    \centering
    \includegraphics[
        width=\linewidth,
    ]{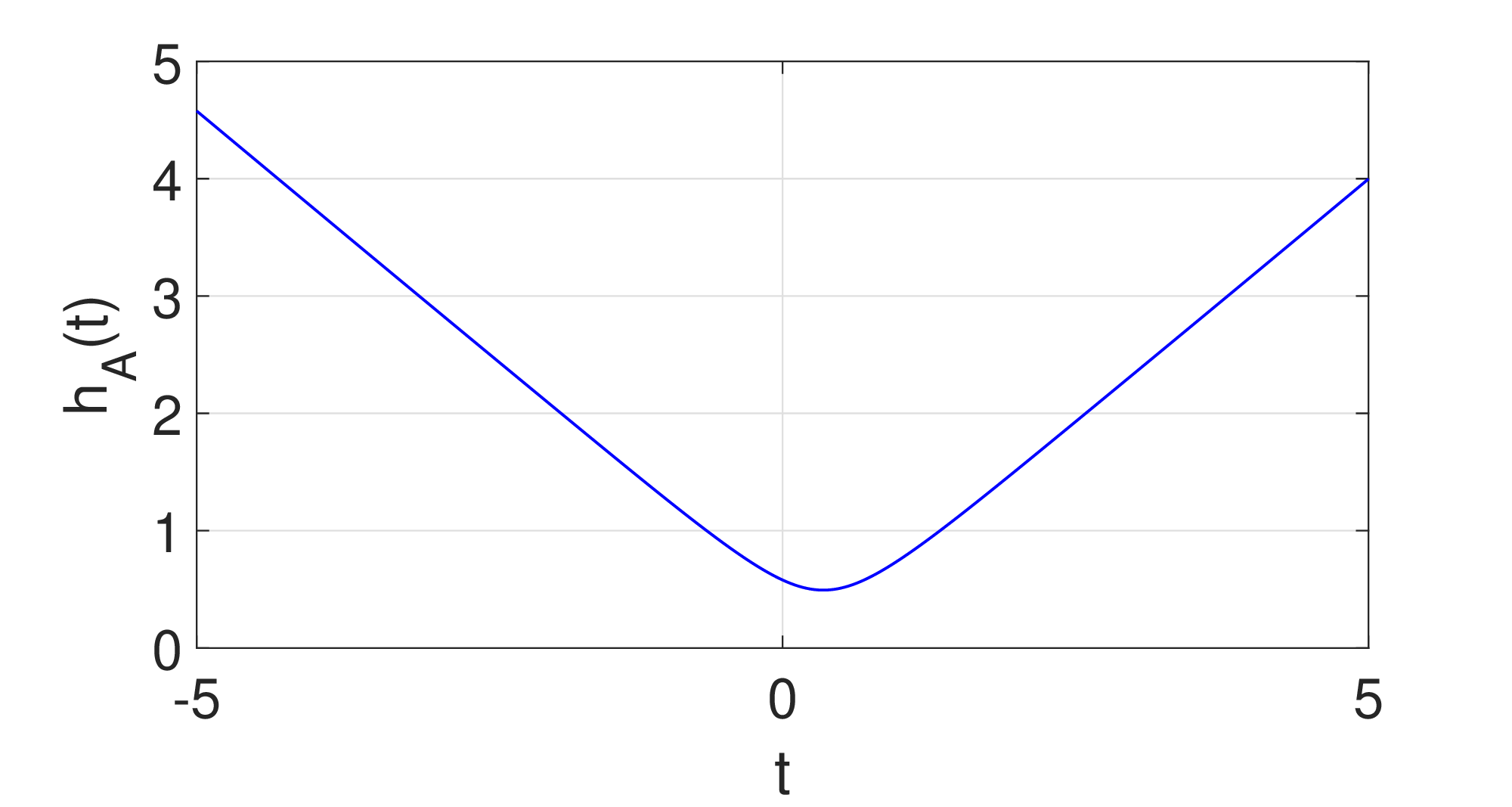}

    \small (a)
\end{minipage}
\hfill
\begin{minipage}[c]{0.32\textwidth}
    \centering
    \includegraphics[
        width=\linewidth,
    ]{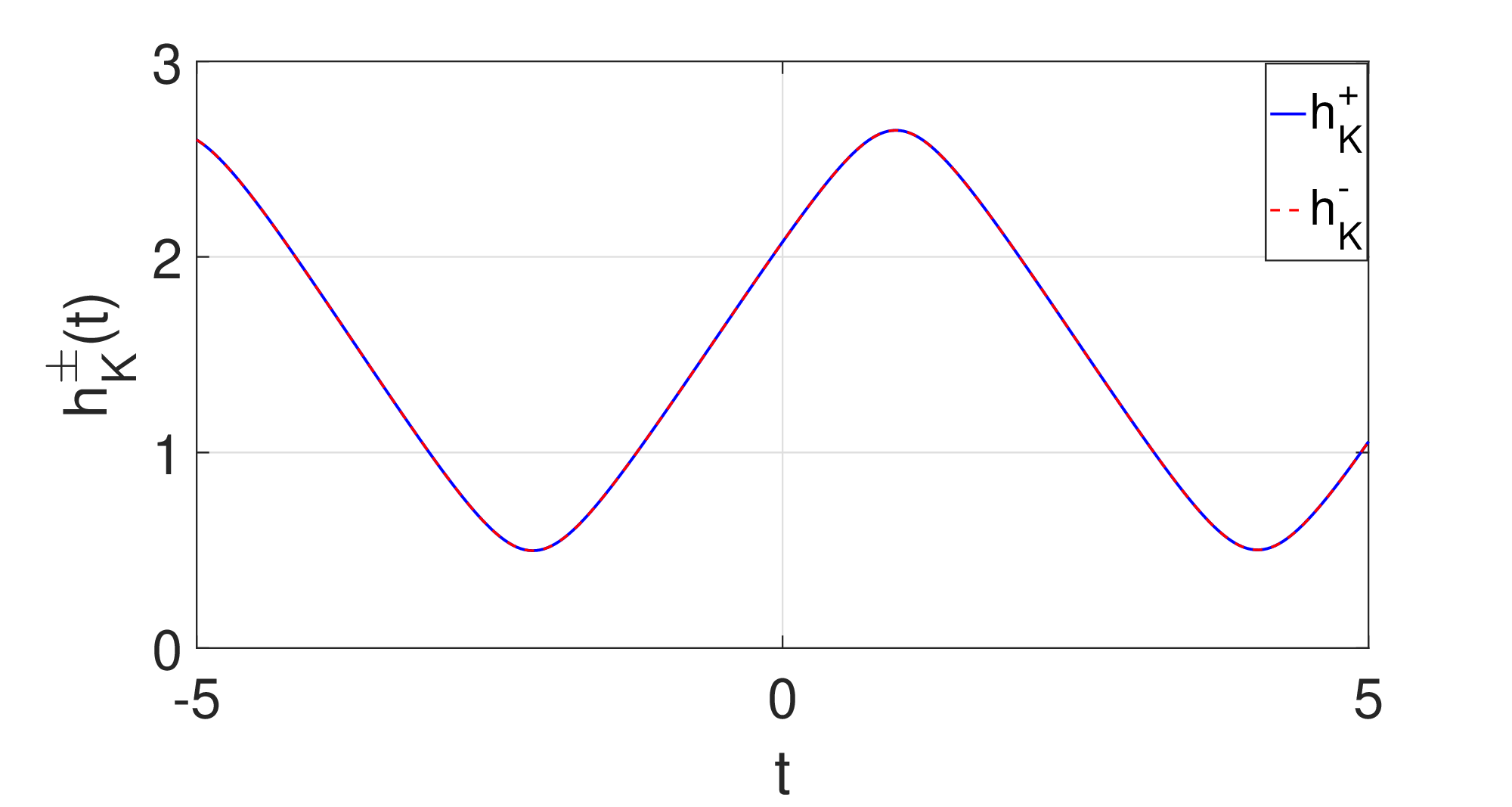}

    \small (b)
\end{minipage}
\hfill
\begin{minipage}[c]{0.32\textwidth}
    \centering
    \includegraphics[
        width=\linewidth,
    ]{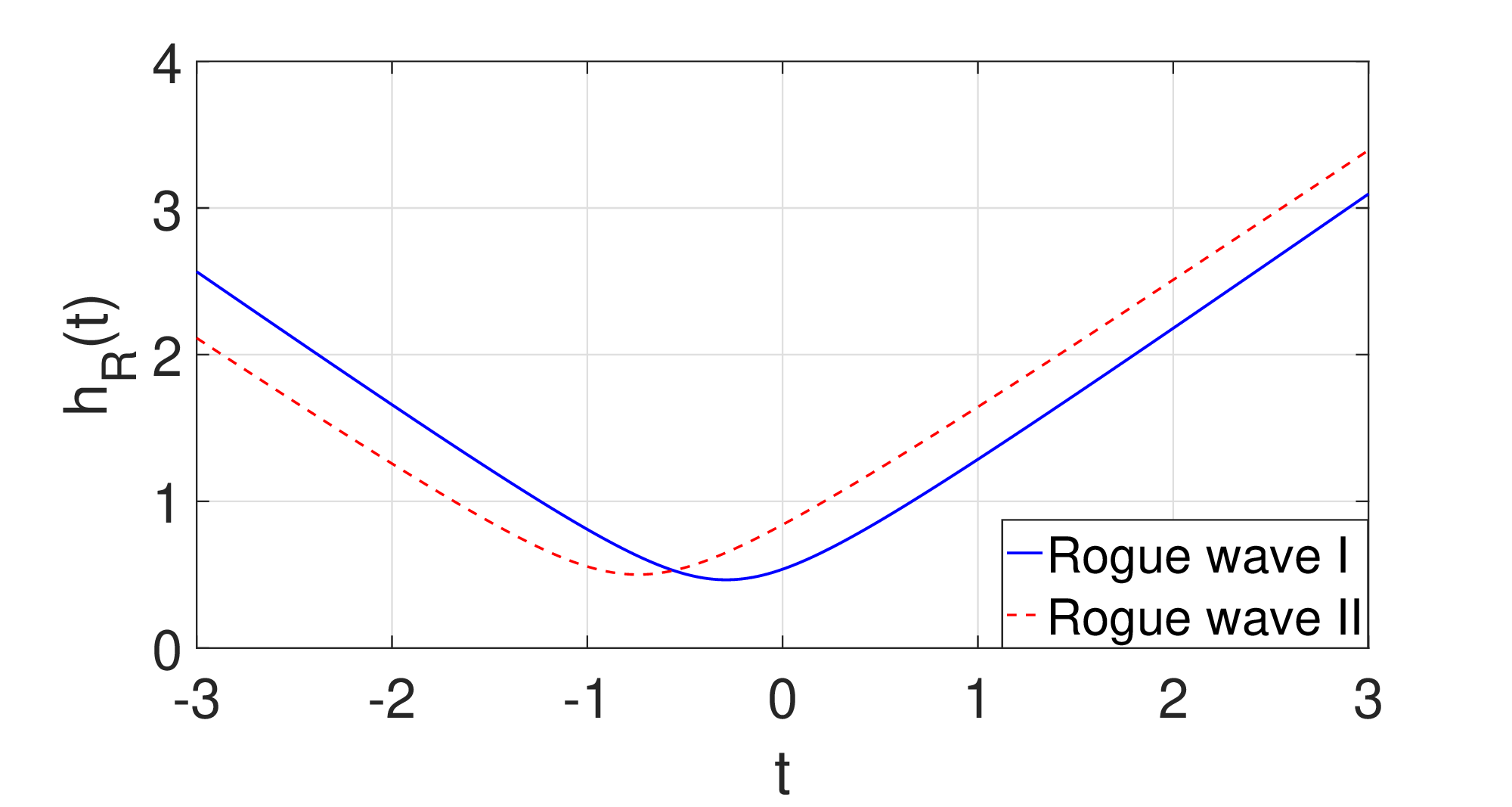}

    \small (c)
\end{minipage}

\par\vspace{8pt}


\begin{minipage}[c]{0.32\textwidth}
    \centering
    \includegraphics[
        width=\linewidth,
    ]{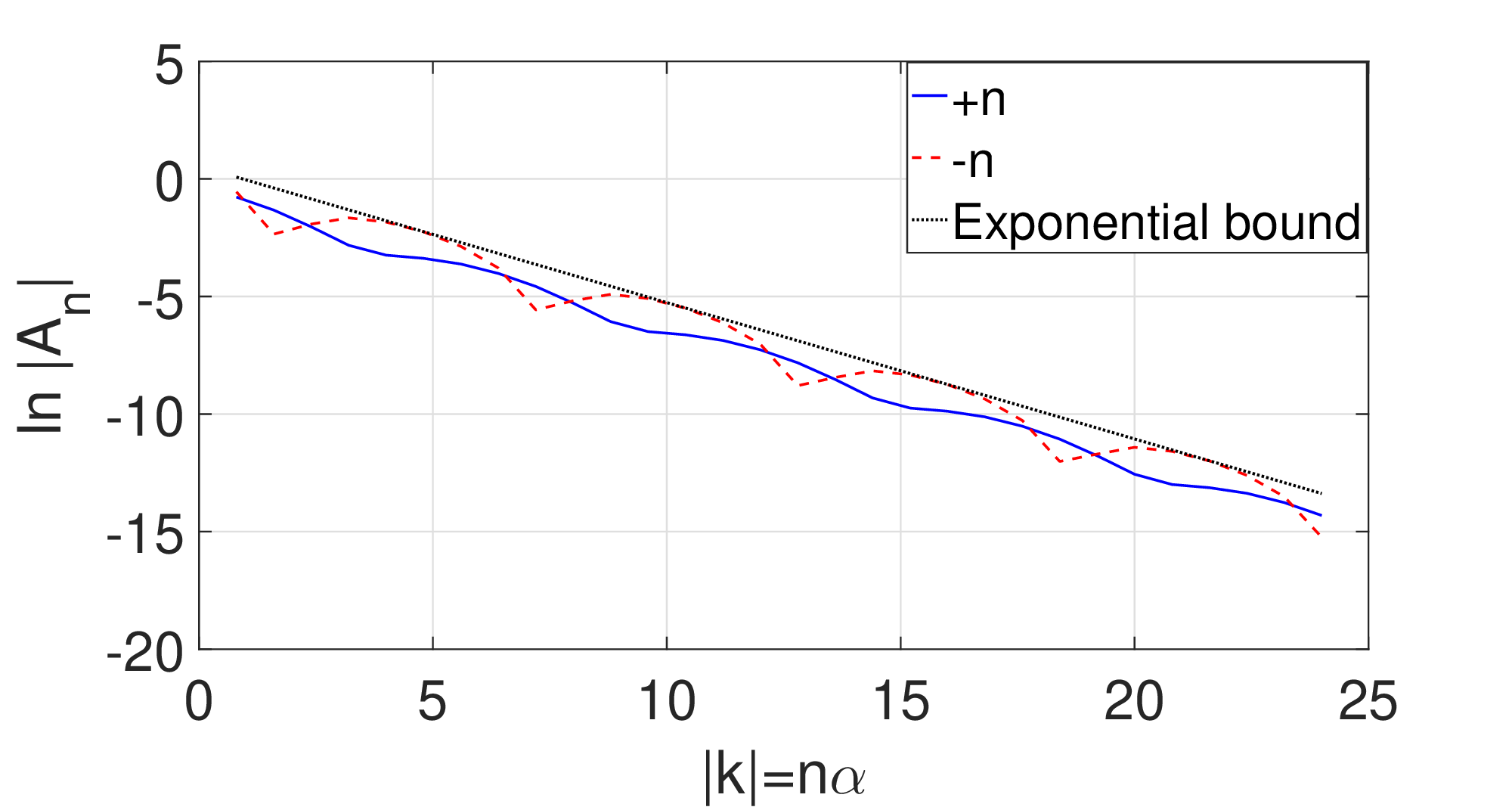}

    \small (d)
\end{minipage}
\hfill
\begin{minipage}[c]{0.32\textwidth}
    \centering
    \includegraphics[
        width=\linewidth,
    ]{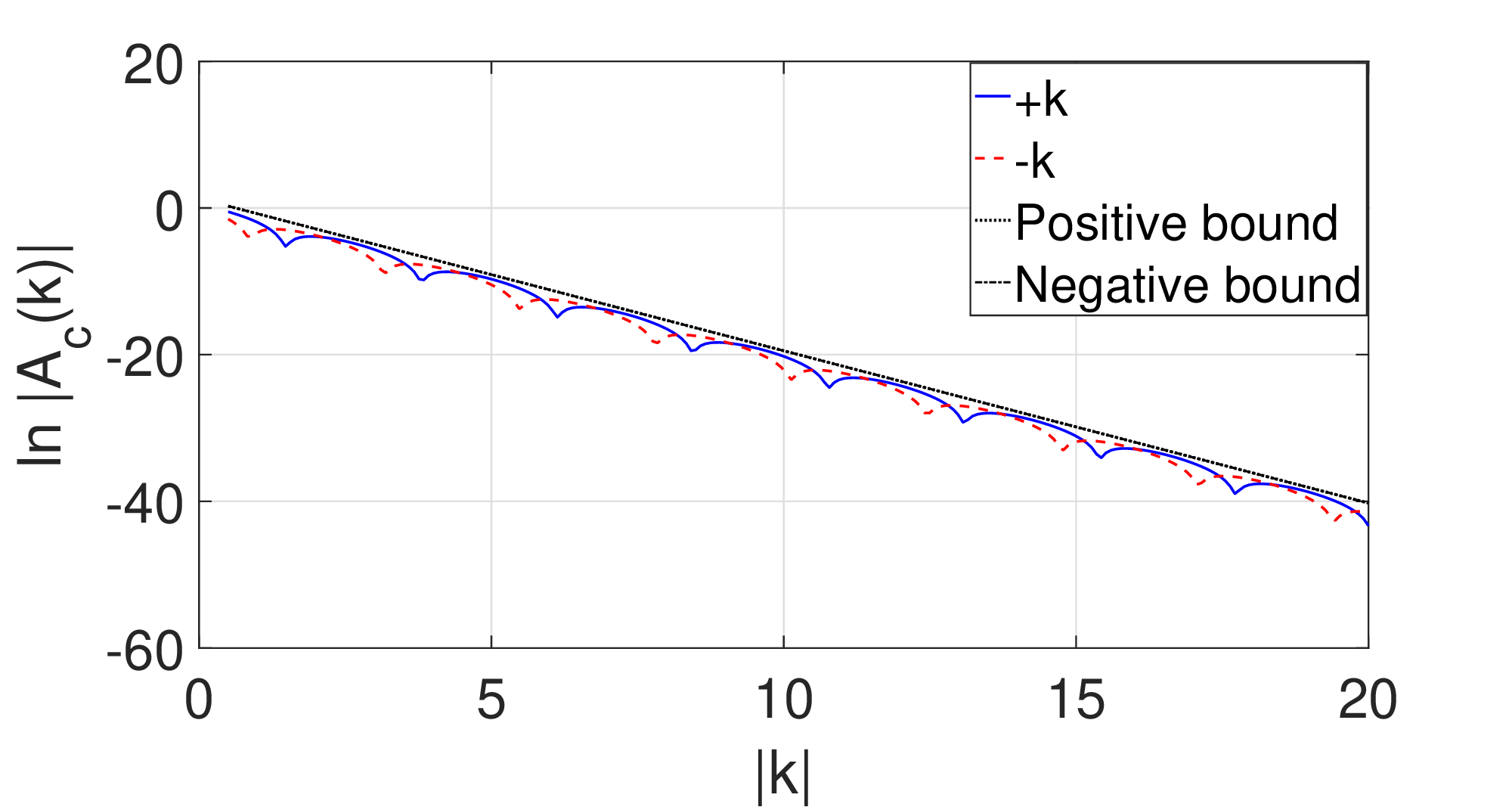}

    \small (e)
\end{minipage}
\hfill
\begin{minipage}[c]{0.32\textwidth}
    \centering
    \includegraphics[
        width=\linewidth,
    ]{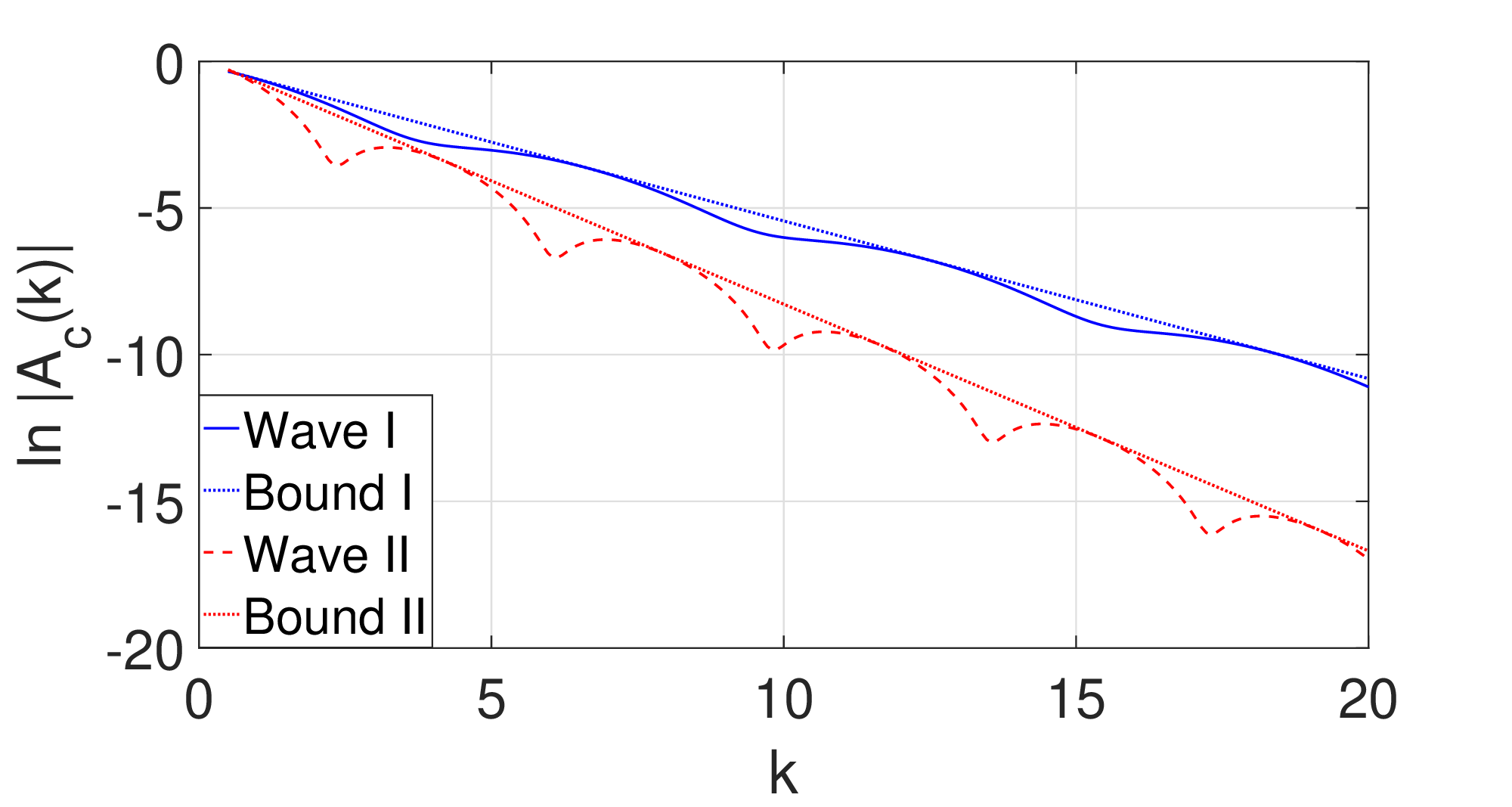}

    \small (f)
\end{minipage}

\caption{
Complex-pole decay scales and exponential spectral envelopes. (a)--(c) Pole distances for the AB, KM-like wave, and the two rogue waves; (d)--(f) natural logarithms of the spectral amplitudes and exponential bounds at $t=0$. The AB sideband wavenumbers are $k=n\alpha$. The bottom-right panel shows the positive-wavenumber spectra of both rogue waves. The background parameters are as in Figures~2, 4, and 7; the DT spectral branch is specified in Sec.~VI~C.}
\label{fig:decay}
\end{figure*}

\subsection{Numerical verification of the exact physical spectra}
\label{sec:verification}

We verify the analytical spectra by numerical Fourier integration of the exact fields, without using pole locations or residues in the numerical integrals. For the AB, we calculate
\begin{equation}
A_n^{\mathrm{num}}(t)=\frac{1}{T}\int_0^Tq(x,t)e^{-in\alpha x}\,dx,
\qquad T=2\pi/\alpha.
\label{eq:6.24}
\end{equation}
The normalized field is evaluated directly from Eqs.~\eqref{eq:3.11}--\eqref{eq:3.20}. Periodic trapezoidal quadrature is used for $n=-20,\ldots,20$. For the AB, Parseval's identity gives $\sum_{n\in\mathbb{Z}}|A_n|^2=T^{-1}\int_0^T |q|^2\,\mathrm{d}x=1$, where the last equality follows from mass conservation and the unit-modulus temporal background.

KM-like waves can have unequal spatial limits, while rogue waves may have $1/x$ tails. Their spatial derivatives are integrable. Using Eq.~\eqref{eq:5.15} and the distributional differentiation rule, we obtain for $k\neq0$
\begin{equation}
A_c^{\mathrm{num}}(k,t)=\frac{1}{2\pi i k}\int_{-\infty}^{\infty}q_x(x,t)e^{-ikx}\,dx.
\label{eq:6.25}
\end{equation}
This avoids truncating a nonzero far-field background. We use a fourth-order centered difference for the direct DT field of the KM-like wave and Simpson quadrature on $[-L,L]$. For the two rogue waves, we differentiate their rational profiles analytically and apply Simpson quadrature on a
finite spatial interval. Four integration-by-parts correction terms are included to account for the algebraically decaying tails. For the continuous spectra, 80 equally spaced nonzero samples are taken on the two intervals $[-8,-0.2]$ and $[0.2,8]$ (40 on each).

The DT examples use $(\sigma,a,c,\alpha)=(1,1,1,0.8)$ and $(\sigma,a,c,\beta)=(1,0.5,1,1)$, respectively. To make the branch selection reproducible, we take the roots with $\operatorname{Re}\lambda>0$ and $\operatorname{Im}\lambda>0$ satisfying the specified root difference. The AB has $\lambda\simeq0.268015+1.006490i$, $\mu_1\simeq-1.055169+0.174463i$, and $\mu_2\simeq-0.255169+0.174463i$. The KM-like wave has $\lambda\simeq0.046396+1.347090i$, $\mu_1\simeq-0.196538+0.818005i$, and $\mu_2\simeq-0.196538-0.181995i$. The computations use unrounded roots. The two rogue waves are the solutions of Sec.~VI~B.

The numerical resolutions are varied from 2048 to 4096 AB quadrature points; from $(L,\Delta x,h)=(40,0.02,0.002)$ to $(60,0.01,0.001)$ for the KM-like wave, where $h$ is the differentiation step; and from $(L,\Delta x)=(300,0.01)$ to $(500,0.01)$ for the rogue waves. We compare the complex coefficients, not only their magnitudes. On the stated spectral samples, let
\begin{widetext}
\begin{equation}
E_{\mathrm{rel}}=\frac{\|A^{\mathrm{exact}}-A^{\mathrm{num}}\|_2}{\|A^{\mathrm{exact}}\|_2},\qquad
E_{\max}=\max_j|A_j^{\mathrm{exact}}-A_j^{\mathrm{num}}|.
\label{eq:6.26}
\end{equation}
\end{widetext}
We also calculate $E_{\mathrm{ref}}=\|A^{\mathrm{num,fine}}-A^{\mathrm{num,coarse}}\|_2/\|A^{\mathrm{num,fine}}\|_2$ to monitor numerical refinement.

\begin{table*}[tbp]
\centering
\caption{Numerical errors at $t=0$ for each representative
solution. $E_{\mathrm{rel}}$ and $E_{\max}$ compare the
analytical and fine-resolution numerical spectra;
$E_{\mathrm{ref}}$ compares the two numerical resolutions.}
\label{tab:verification}
\small
\begin{tabular}{lcccc}
\hline
Solution & Time & $E_{\mathrm{rel}}$ & $E_{\max}$ & $E_{\mathrm{ref}}$ \\
\hline
AB & $0$ & $8.67\times10^{-15}$ & $6.78\times10^{-15}$ & $3.58\times10^{-15}$ \\
KM-like & $0$ & $1.30\times10^{-12}$ & $1.25\times10^{-12}$ & $1.38\times10^{-12}$ \\
Rogue wave I & $0$ & $9.78\times10^{-12}$ & $2.23\times10^{-11}$ & $7.05\times10^{-11}$ \\
Rogue wave II & $0$ & $1.50\times10^{-11}$ & $3.11\times10^{-11}$ & $1.09\times10^{-10}$ \\
\hline
\end{tabular}
\end{table*}

Figure 10 shows good agreement between the analytical and numerical spectral amplitudes. Table I presents the numerical errors at $t=0$ for each representative solution. The relative errors are below $1.51\times10^{-11}$, and the numerical refinement differences are below $1.10\times10^{-10}$. These results verify the analytical spectral formulas for the selected spectral branches and parameters.

\begin{figure*}[tbp]
\centering


\begin{minipage}[c]{0.48\textwidth}
    \centering
    \includegraphics[
        width=\linewidth,
    ]{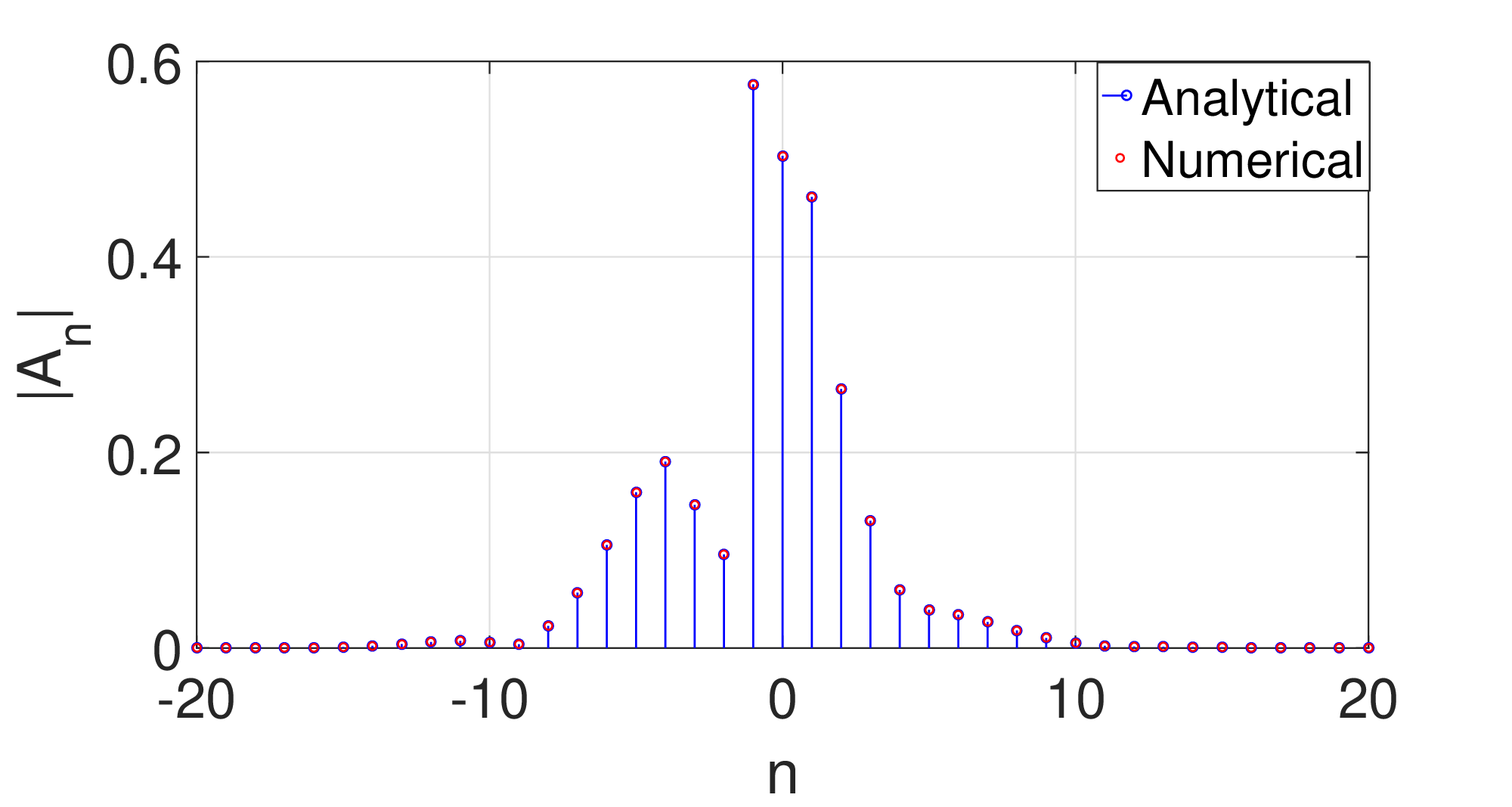}

    \small (a)
\end{minipage}
\hfill
\begin{minipage}[c]{0.48\textwidth}
    \centering
    \includegraphics[
        width=\linewidth,
    ]{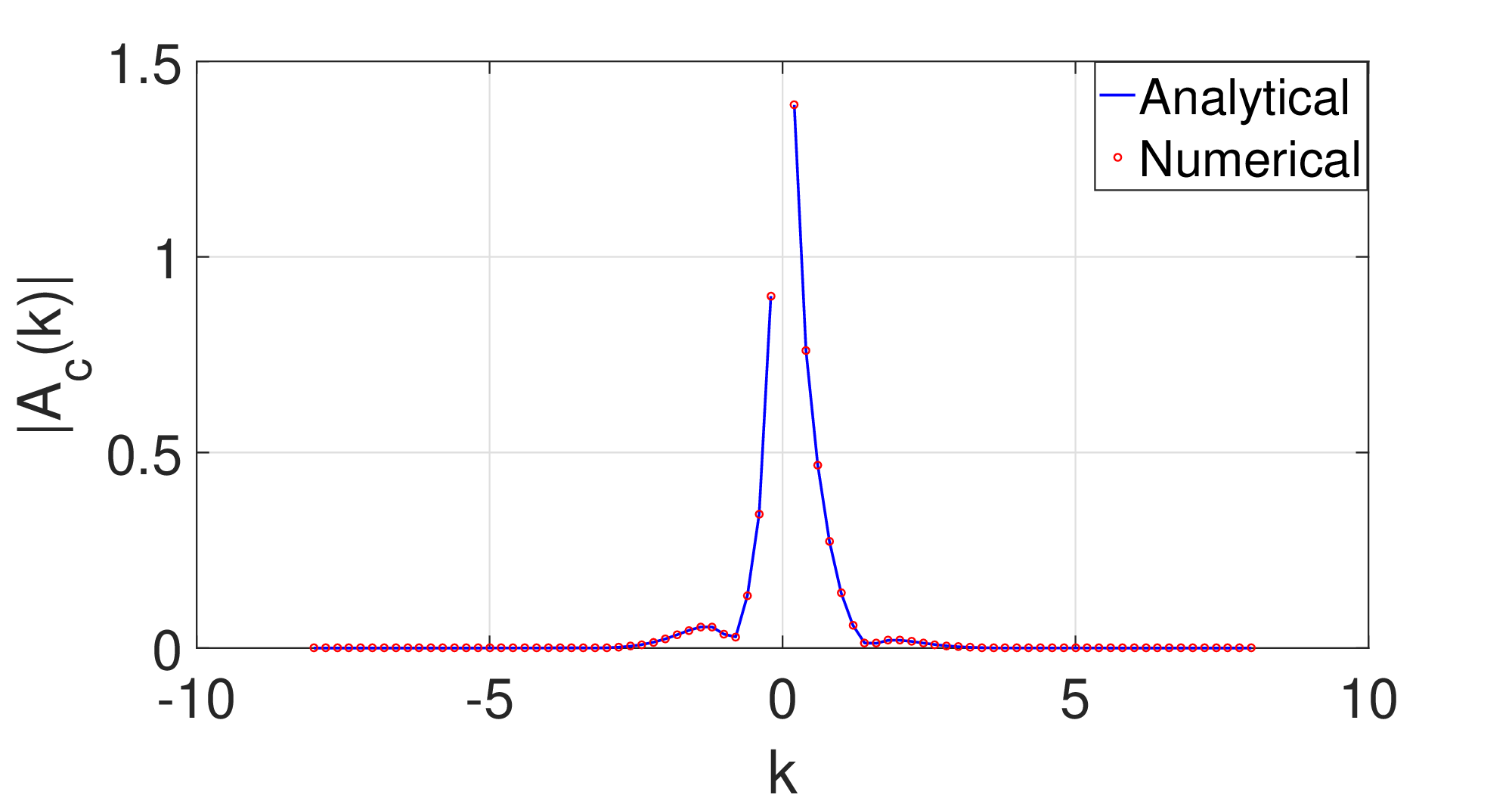}

    \small (b)
\end{minipage}

\par\vspace{8pt}


\begin{minipage}[c]{0.48\textwidth}
    \centering
    \includegraphics[
        width=\linewidth,
    ]{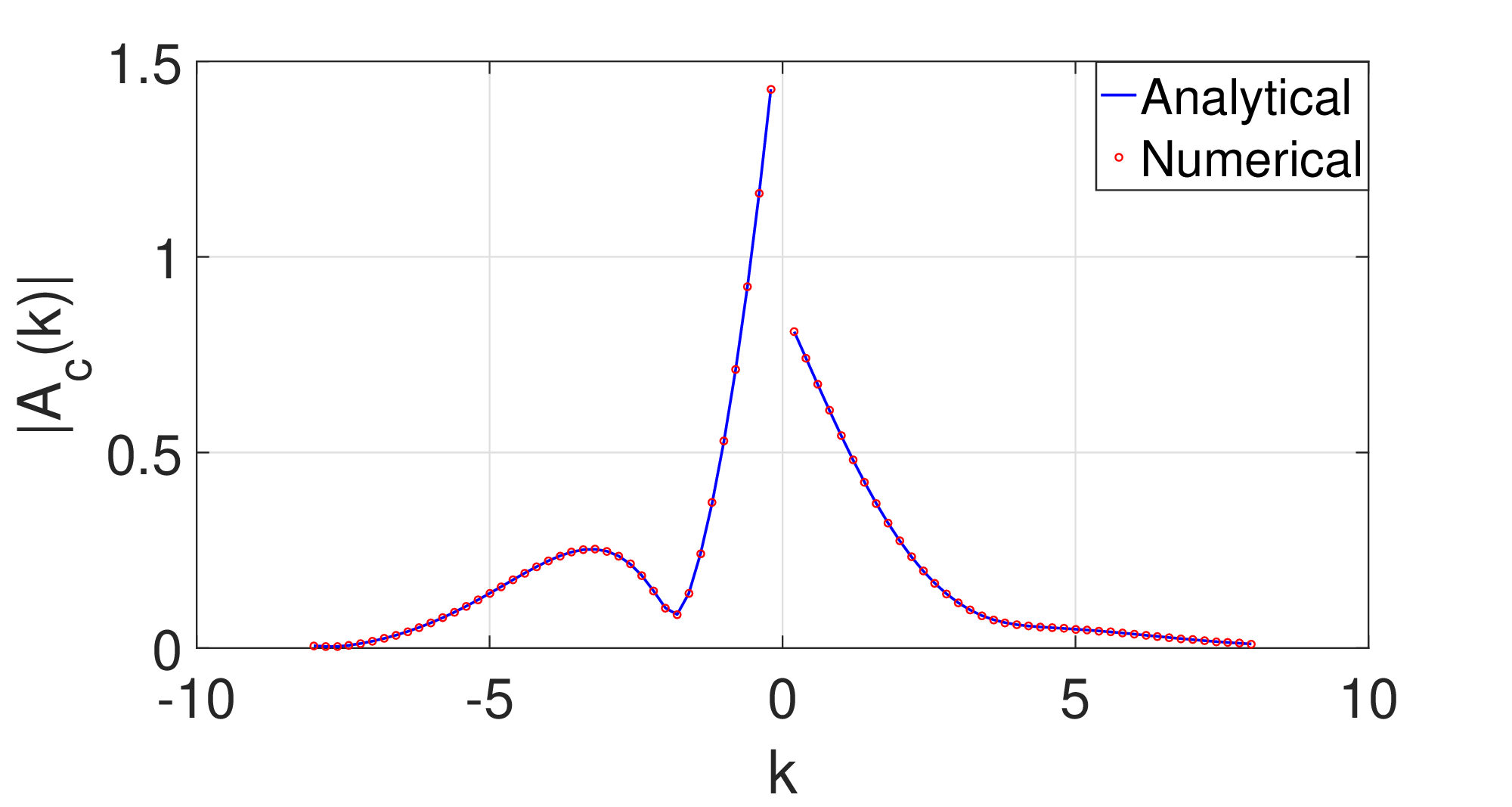}

    \small (c)
\end{minipage}
\hfill
\begin{minipage}[c]{0.48\textwidth}
    \centering
    \includegraphics[
        width=\linewidth,
    ]{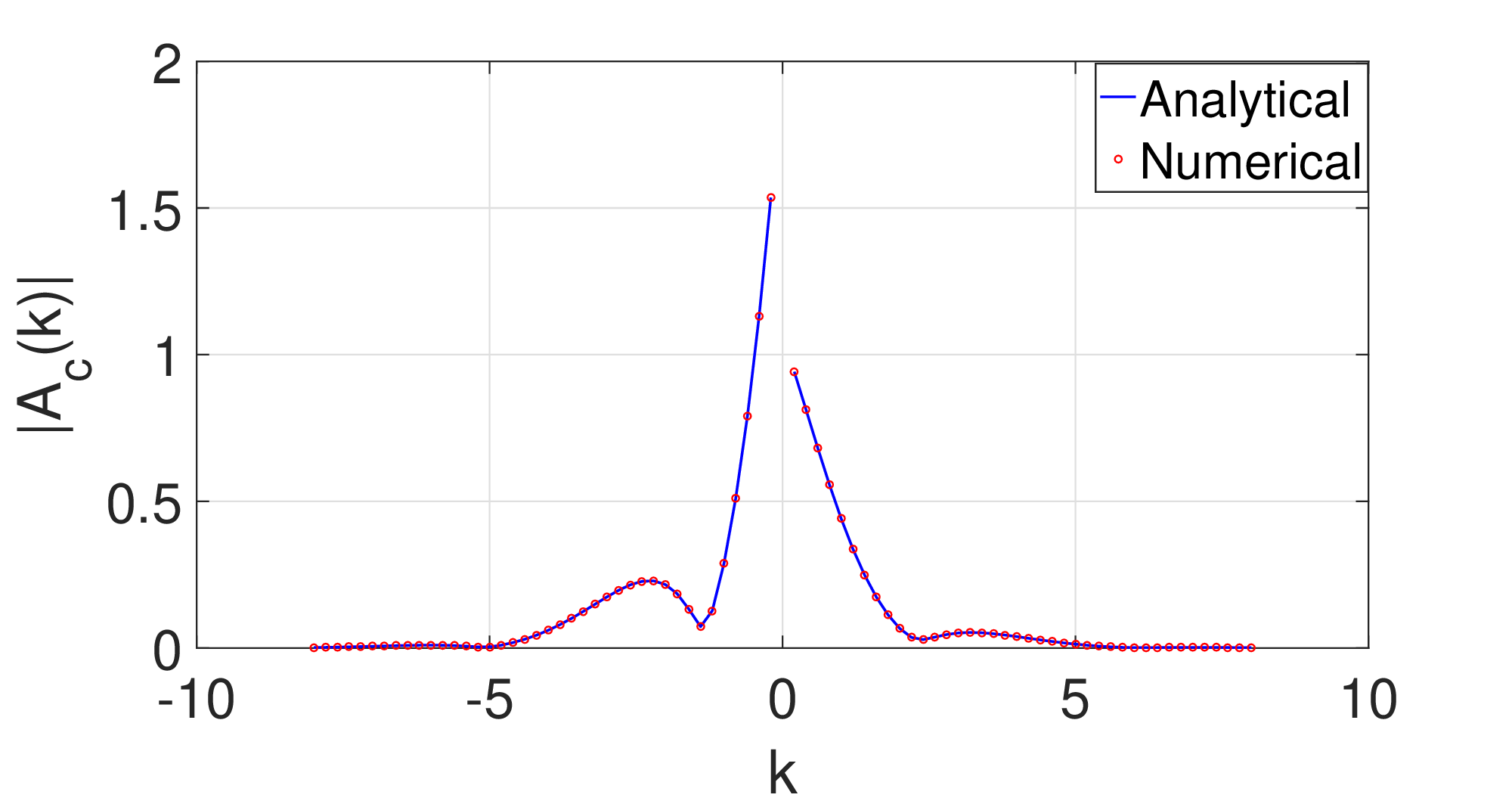}

    \small (d)
\end{minipage}

\caption{
Comparison of the exact spectra with independent numerical Fourier integration at $t=0$. (a) AB discrete spectrum; (b) KM-like continuous spectrum; (c), (d) continuous spectra of the first and second rogue waves. The lines (or discrete stems) represent analytical results, and the open circles represent numerical results. For the continuous spectra, $|k|<0.2$ is excluded and the background distributions at $k=0$ are not plotted.}
\label{fig:verification}

\end{figure*}

\section{Conclusion}

We derived the MI regions of the reverse-space nonlocal NLS equation and specialized the algebraic relation between Lax root differences and MI dispersion to its reflection-constrained background. For the focusing case, we obtained the exact discrete spectra of ABs and continuous spectra of KM-like waves and two first-order rogue waves. We distinguished the nondegenerate KM-like branch from the even-symmetric KM branch with a strictly periodic envelope and related rogue-wave spectral degeneracy to long-wavelength MI.

The complex poles determine characteristic exponential spectral decay scales, while interference between even and odd field components explains spectral asymmetry. Different spatial far-field structures yield distinct low-wavenumber behaviors. Independent numerical Fourier integration confirms the analytical spectral formulas for the representative solutions considered here.

Although MI also occurs in the defocusing case, the construction and regularity of the corresponding localized waves require further analysis. Their spectral properties will be investigated in future work.


\appendix
\renewcommand{\thesection}{\Alph{section}}
\renewcommand{\thesubsection}{\thesection.\arabic{subsection}}

\section{Polynomial coefficients in the exact physical spectra of ABs, KM-like waves, and rogue waves}

This appendix provides the explicit coefficients used in Secs.~IV~B, V~B, and VI~B. The coefficients in Secs.~A.1--A.3 follow from the two-step composed Darboux transformation (DT) in Eqs.~\eqref{eq:3.11}--\eqref{eq:3.20}. The first-order rogue-wave polynomials in Sec.~A.4 are taken from Eqs.~(121)--(126) of Wang and He \cite{WangHe-2024}. They use the notation of Eq.~\eqref{eq:6.8}. To avoid lengthy polynomial expansions, we introduce auxiliary bilinear and intermediate coefficients. All expressions involve finite algebraic operations.


\subsection{Common notation and coefficient normalization}

We consider the plane-wave background and two Lax spectral roots:
\begin{widetext}
\[
u_0(x,t)=ce^{i(ax+bt)},\qquad
\mu_2=\mu_1+\alpha-i\beta,
\qquad
b=-\frac{a^2}{2}+2\sigma c^2.
\]
\end{widetext}
Here, $u_0$ is the plane-wave background used in the main text. We define
\[
\begin{aligned}
\kappa_j&=\frac{i\sigma c}{\mu_j-\lambda-a},&
\nu_j&=\frac{i\sigma c}{\mu_j-\lambda+a},\\
\Delta&=\lambda-\overline{\lambda},&
\Sigma&=\lambda+\overline{\lambda},
\qquad j=1,2.
\end{aligned}
\]

For $j,k\in\{1,2\}$, we introduce two sets of bilinear coefficients:
\begin{equation}
\begin{aligned}
\mathcal{L}_{jk}
&=1+\sigma\left(
\kappa_j\overline{\kappa_k}
+\nu_j\overline{\nu_k}
\right),\\
\mathcal{T}_{jk}
&=\sigma\left(
\kappa_j\overline{\nu_k}
+\nu_j\overline{\kappa_k}
\right)-1.
\end{aligned}
\tag{A.1}
\label{eq:A.1}
\end{equation}

For ABs, we take $\beta=0$, $Z=e^{i\alpha x}$, and $h=e^{i\rho_A t}$, where
\[
\rho_A=\alpha\left(
\lambda-\mu_1-\frac{\alpha}{2}
\right).
\]

For KM-like solutions, we take $\alpha=0$, $Z=e^{\beta x}$, and $h=e^{\rho_Kt}$, where
\[
\rho_K=\beta\left(
\lambda-\mu_1+\frac{i\beta}{2}
\right).
\]

In both cases, we have
\[
\frac{\phi_2(x,t)}{\phi_1(x,t)}=hZ,
\qquad
\frac{\phi_2(-x,t)}{\phi_1(-x,t)}
=hZ^{-1},
\]
and
\[
H(t)=
\left|\phi_1(x,t)\phi_1(-x,t)\right|^2.
\]

We denote the Laurent coefficients of the normalized matrix elements $m_{11}$, $m_{22}$, $m_{12}$, and $m_{21}$ by $\ell_r$, $d_r$, $m_r$, and $n_r$, respectively:
\[
\begin{aligned}
\ell(Z)&=\sum_r\ell_rZ^r,&
d(Z)&=\sum_rd_rZ^r,\\
m(Z)&=\sum_rm_rZ^r,&
n(Z)&=\sum_rn_rZ^r.
\end{aligned}
\]
More precisely,
\[
\begin{aligned}
m_{11}&=|\phi_1(x,t)|^2\ell(Z),\\
m_{22}&=|\phi_1(-x,t)|^2d(Z),\\
m_{12}&=\overline{\phi_1(x,t)}
\phi_1(-x,t)m(Z),\\
m_{21}&=\overline{\phi_1(-x,t)}
\phi_1(x,t)n(Z).
\end{aligned}
\]
Thus,
\begin{equation}
\frac{\Xi(x,t)}{H(t)}
=\ell(Z)d(Z)-m(Z)n(Z).
\tag{A.2}
\label{eq:A.2}
\end{equation}

We use the normalized denominator $D(Z,t)=Z^2\Xi/H$ and numerator $N(Z,t)=-2i\sigma Z^2P/(u_0H)$. These definitions agree with Eqs.~\eqref{eq:4.17}, \eqref{eq:5.22}, and \eqref{eq:5.23}. They give
\begin{widetext}
\begin{equation}
\begin{aligned}
N(Z,t)&=\sum_{j=0}^{4}B_j(t)Z^j,\\
D(Z,t)&=C_2(t)Z^4+C_1(t)Z^3+C_0(t)Z^2+C_1(t)Z+C_2(t).
\end{aligned}
\tag{A.3}
\label{eq:A.3}
\end{equation}
\end{widetext}

To derive the numerator coefficients, we introduce two auxiliary Laurent polynomials:
\[
E(Z)=\sum_{r=-2}^{1}E_rZ^r,
\qquad
J(Z)=\sum_{r=-1}^{2}J_rZ^r.
\]
They satisfy
\begin{equation}
\frac{P(x,t)}{u_0(x,t)H(t)}
=
\frac{
(1+hZ)E(Z)-(1+hZ^{-1})J(Z)
}{c}.
\tag{A.4}
\label{eq:A.4}
\end{equation}

For both AB and KM-like branches, the five numerator coefficients are
\begin{equation}
\begin{aligned}
B_0&=g(E_{-2}-hJ_{-1}),\\
B_1&=g(E_{-1}+hE_{-2}-J_{-1}-hJ_0),\\
B_2&=g(E_0+hE_{-1}-J_0-hJ_1),\\
B_3&=g(E_1+hE_0-J_1-hJ_2),\\
B_4&=g(hE_1-J_2),\\
g&=-\frac{2i\sigma}{c}.
\end{aligned}
\tag{A.5}
\label{eq:A.5}
\end{equation}

We now give all coefficients needed in Eq.~\eqref{eq:A.5}, together with the denominator coefficients $C_0$, $C_1$, and $C_2$. Any Laurent coefficient not listed below is zero. The overbar denotes complex conjugation.


\subsection{Akhmediev breathers in Sec.~IV~B}

We take $\beta=0$, $\alpha\neq0$, $Z=e^{i\alpha x}$, and $h=e^{i\rho_A t}$. Since $|Z|=1$, we have $\overline{Z}=Z^{-1}$. The Laurent coefficients follow from Eq.~\eqref{eq:A.1}:
\begin{widetext}
\begin{equation}
\begin{aligned}
\ell_{-1}&=\frac{\bar h\mathcal{L}_{12}}{\Delta},\qquad \ell_0=\frac{\mathcal{L}_{11}+|h|^2\mathcal{L}_{22}}{\Delta},\qquad \ell_1 =\frac{h\mathcal{L}_{21}}{\Delta},\\
d_{-1}&=-\ell_1,\qquad d_0=-\ell_0, \qquad d_1=-\ell_{-1},\\
m_{-2}&=\frac{|h|^2\mathcal{T}_{22}}{\Sigma},\qquad m_{-1}=\frac{h\mathcal{T}_{21}+\bar h\mathcal{T}_{12}}{\Sigma},\qquad m_0=\frac{\mathcal{T}_{11}}{\Sigma},\\
n_0&=-m_0, \qquad n_1=-m_{-1},\qquad n_2=-m_{-2}.
\end{aligned}
\tag{A.6}
\label{eq:A.6}
\end{equation}
\end{widetext}

We define
\begin{equation*}
E(Z)={}
d(Z)\left(
\overline{\kappa_1}
+\bar h\overline{\kappa_2}Z^{-1}
\right)
+m(Z)\left(
\overline{\nu_1}
+\bar h\overline{\nu_2}Z
\right).
\end{equation*}
Its four nonzero coefficients are
\begin{equation}
\begin{aligned}
E_{-2}={}&
d_{-1}\bar h\overline{\kappa_2}
+m_{-2}\overline{\nu_1},\\
E_{-1}={}&
d_{-1}\overline{\kappa_1}
+d_0\bar h\overline{\kappa_2}+m_{-2}\bar h\overline{\nu_2}+m_{-1}\overline{\nu_1},\\
E_0={}&
d_0\overline{\kappa_1}
+d_1\bar h\overline{\kappa_2}+m_{-1}\bar h\overline{\nu_2}+m_0\overline{\nu_1},\\
E_1={}&
d_1\overline{\kappa_1}
+m_0\bar h\overline{\nu_2}.
\end{aligned}
\tag{A.7}
\label{eq:A.7}
\end{equation}

Similarly, we define
\begin{equation*}
J(Z)={}n(Z)\left(\overline{\kappa_1}+\bar h\overline{\kappa_2}Z^{-1}\right)+\ell(Z)\left(\overline{\nu_1}+\bar h\overline{\nu_2}Z\right).
\end{equation*}
This gives
\begin{equation}
\begin{aligned}
J_{-1}={}&
n_0\bar h\overline{\kappa_2}
+\ell_{-1}\overline{\nu_1},\\
J_0={}&
n_0\overline{\kappa_1}
+n_1\bar h\overline{\kappa_2}+\ell_{-1}\bar h\overline{\nu_2}+\ell_0\overline{\nu_1},\\
J_1={}&
n_1\overline{\kappa_1}+n_2\bar h\overline{\kappa_2}+\ell_0\bar h\overline{\nu_2}+\ell_1\overline{\nu_1},\\
J_2={}&
n_2\overline{\kappa_1}
+\ell_1\bar h\overline{\nu_2}.
\end{aligned}
\tag{A.8}
\label{eq:A.8}
\end{equation}

Substituting Eqs.~\eqref{eq:A.7} and \eqref{eq:A.8} into Eq.~\eqref{eq:A.5} gives the coefficients $B_0^{(A)},\ldots,B_4^{(A)}$ in Eq.~\eqref{eq:4.17}. The three denominator coefficients are
\begin{widetext}
\begin{equation}
\begin{aligned}
C_2^{(A)}
={}&\ell_{-1}d_{-1}-m_{-2}n_0,\\
C_1^{(A)}
={}&\ell_{-1}d_0+\ell_0d_{-1}-m_{-2}n_1-m_{-1}n_0,\\
C_0^{(A)}
={}&\ell_{-1}d_1+\ell_0d_0+\ell_1d_{-1}-m_{-2}n_2-m_{-1}n_1-m_0n_0.
\end{aligned}
\tag{A.9}
\label{eq:A.9}
\end{equation}
\end{widetext}

The relation $\Xi(-x,t)=\Xi(x,t)$ ensures that the coefficients of $Z^{-2}$ and $Z^2$ are equal. The same holds for $Z^{-1}$ and $Z$. Thus, Eq.~\eqref{eq:A.9} gives the palindromic quartic denominator in Eq.~\eqref{eq:4.17}. The superscript $(A)$ distinguishes the AB coefficients from those of KM-like solutions. It is omitted in Sec.~IV~B.


\subsection{Nondegenerate KM-like localized oscillatory solutions in Sec.~V~B}

We take $\alpha=0$, $\beta>0$, $Z=e^{\beta x}$, and $h=e^{\rho_Kt}$. In this case, $Z$ is real and positive. Hence, $\overline{Z}=Z$. The Laurent coefficients are
\begin{widetext}
\begin{equation}
\begin{aligned}
\ell_0&=\frac{\mathcal{L}_{11}}{\Delta},\qquad \ell_1=\frac{h\mathcal{L}_{21}+\bar h\mathcal{L}_{12}}{\Delta},\qquad \ell_2=\frac{|h|^2\mathcal{L}_{22}}{\Delta},\\
d_{-2}&=-\ell_2,\qquad d_{-1}=-\ell_1,\qquad d_0=-\ell_0,\\
m_{-1}&=\frac{h\mathcal{T}_{21}}{\Sigma},\qquad m_0=\frac{\mathcal{T}_{11}+|h|^2\mathcal{T}_{22}}{\Sigma},\qquad m_1=\frac{\bar h\mathcal{T}_{12}}{\Sigma},\\
n_{-1}&=-m_1,\qquad n_0=-m_0, \qquad n_1=-m_{-1}.
\end{aligned}
\tag{A.10}
\label{eq:A.10}
\end{equation}
\end{widetext}

We define
\begin{equation*}
E(Z)={}d(Z)\left(\overline{\kappa_1}+\bar h\overline{\kappa_2}Z\right)+m(Z)\left(\overline{\nu_1}+\bar h\overline{\nu_2}Z^{-1}
\right).
\end{equation*}
Expanding this expression gives
\begin{equation}
\begin{aligned}
E_{-2}={}&d_{-2}\overline{\kappa_1}+m_{-1}\bar h\overline{\nu_2},\\
E_{-1}={}&d_{-1}\overline{\kappa_1}+d_{-2}\bar h\overline{\kappa_2}+m_{-1}\overline{\nu_1}+m_0\bar h\overline{\nu_2},\\
E_0={}&d_0\overline{\kappa_1}+d_{-1}\bar h\overline{\kappa_2}+m_0\overline{\nu_1}+m_1\bar h\overline{\nu_2},\\
E_1={}&d_0\bar h\overline{\kappa_2}+m_1\overline{\nu_1}.
\end{aligned}
\tag{A.11}
\label{eq:A.11}
\end{equation}

Similarly, we define
\begin{equation*}
J(Z)={}n(Z)\left(\overline{\kappa_1}+\bar h\overline{\kappa_2}Z\right)+\ell(Z)\left(\overline{\nu_1}+\bar h\overline{\nu_2}Z^{-1}\right).
\end{equation*}
Its coefficients are
\begin{equation}
\begin{aligned}
J_{-1}={}&n_{-1}\overline{\kappa_1}+\ell_0\bar h\overline{\nu_2},\\
J_0={}&n_0\overline{\kappa_1}+n_{-1}\bar h\overline{\kappa_2}+\ell_0\overline{\nu_1}+\ell_1\bar h\overline{\nu_2},\\
J_1={}&n_1\overline{\kappa_1}+n_0\bar h\overline{\kappa_2}+\ell_1\overline{\nu_1}+\ell_2\bar h\overline{\nu_2},\\
J_2={}&n_1\bar h\overline{\kappa_2}+\ell_2\overline{\nu_1}.
\end{aligned}
\tag{A.12}
\label{eq:A.12}
\end{equation}

Substituting Eqs.~\eqref{eq:A.11} and \eqref{eq:A.12} into Eq.~\eqref{eq:A.5} gives the coefficients $B_0^{(K)},\ldots,B_4^{(K)}$ in Eq.~\eqref{eq:5.19}. The three denominator coefficients are
\begin{widetext}
\begin{equation}
\begin{aligned}
C_2^{(K)}={}&\ell_0d_{-2}-m_{-1}n_{-1},\\
C_1^{(K)}={}&\ell_0d_{-1}+\ell_1d_{-2}-m_{-1}n_0-m_0n_{-1},\\
C_0^{(K)}={}&\ell_0d_0+\ell_1d_{-1}+\ell_2d_{-2}-m_{-1}n_1-m_0n_0-m_1n_{-1}.
\end{aligned}
\tag{A.13}
\label{eq:A.13}
\end{equation}
\end{widetext}

Here, $C_r^{(K)}$ denotes the denominator coefficients of the rational function in Sec.~V~B. These coefficients differ from the constants $C_r$ in the elimination equation of Sec.~V~A. Eqs.~\eqref{eq:A.10}--\eqref{eq:A.13} also give
\[
D_K(Z,t)=Z^4D_K(Z^{-1},t).
\]
The above expressions apply to the nondegenerate two-step composed DT branch. The even-symmetric special solution with a strictly periodic envelope is discussed separately in Sec.~V~C. It should not be substituted directly into formulas requiring $\Delta\Sigma\neq0$.


\subsection{Polynomial expressions for two types of first-order rogue waves}

For the two first-order rogue waves in Eq.~\eqref{eq:6.8}, we take $\sigma=c=1$, $a_1=1$, $a_2=\sqrt{2}/2$, and $\gamma_0=0$ in the notation of Wang and He \cite{WangHe-2024}. Their normalized forms are
\begin{equation}
\frac{u_R^{(j)}(x,t)}{u_0^{(j)}(x,t)}
=
1+\frac{F_j(x,t)+iG_j(x,t)}{D_j(x,t)},
\qquad j=1,2.
\tag{A.14}
\label{eq:A.14}
\end{equation}

\noindent\textbf{First type: $a_1=1$.}

The explicit polynomials correspond to Eqs.~(121) and (122) of Wang and He \cite{WangHe-2024}:
\begin{widetext}
\begin{equation}
F_1(x,t)=3\bigl[-3x^4-\sqrt{3}x^3+3\sqrt{3}\,tx^2+3x^2+3\sqrt{3}\,t^2x+3tx+\sqrt{3}x-9t^4-3\sqrt{3}\,t^3-3t^2\bigr].
\tag{A.15}
\label{eq:A.15}
\end{equation}
\end{widetext}
The imaginary numerator is
\begin{widetext}
\begin{equation}
G_1(x,t)=3\bigl[\sqrt{3}x^4-x^3+3tx^2-\sqrt{3}x^2+3t^2x+\sqrt{3}\,tx+x+3\sqrt{3}\,t^4+9t^3+3\sqrt{3}\,t^2+2t\bigr].
\tag{A.16}
\label{eq:A.16}
\end{equation}
\end{widetext}
The denominator agrees with Eq.~\eqref{eq:6.14}:
\begin{equation}
D_1(x,t)
=
6x^4+2\left(
3t^2+\sqrt{3}\,t+1
\right)^2.
\tag{A.17}
\label{eq:A.17}
\end{equation}

\medskip
\noindent\textbf{Second type: $a_2=\sqrt{2}/2$.}

This case corresponds to Eqs.~(125) and (126) of Wang and He \cite{WangHe-2024}. The original polynomials $\bar F_1$ and $\bar G_1$ are denoted by $F_2$ and $G_2$ here:
\begin{widetext}
\begin{equation}
F_2(x,t)={}-4x^4-4\sqrt{2}\,x^3-4t^2x^2+4tx^2+8x^2+2\sqrt{2}\,t^2x+4\sqrt{2}\,x-5t^4-2t^3+4t.
\tag{A.18}
\label{eq:A.18}
\end{equation}
\end{widetext}
The imaginary numerator is
\begin{widetext}
\begin{equation}
G_2(x,t)={}4x^4+4t^2x^2+8tx^2-8x^2+4\sqrt{2}\,tx+4\sqrt{2}\,x+5t^4+12t^3+12t^2+4t.
\tag{A.19}
\label{eq:A.19}
\end{equation}
\end{widetext}
The denominator agrees with Eq.~\eqref{eq:6.16}:
\begin{equation}
\begin{aligned}
&D_2(x,t)={}(2x^2+t^2+2t)^2\\
&+4\left[(t^2+t+1)^2+(t+1)^2\right].
\end{aligned}
\tag{A.20}
\label{eq:A.20}
\end{equation}

The polynomials $F_j$, $G_j$, and $D_j$ can be substituted directly into Eqs.~\eqref{eq:6.18} and \eqref{eq:6.19} to calculate the residues at the complex poles. Their leading terms also give the normalized far-field backgrounds:
\begin{equation}
\begin{aligned}
\lim_{|x|\to\infty}
\left(1+\frac{F_1+iG_1}{D_1}\right)
&=\frac{-1+i\sqrt{3}}{2},\\
\lim_{|x|\to\infty}
\left(1+\frac{F_2+iG_2}{D_2}\right)
&=i.
\end{aligned}
\tag{A.21}
\label{eq:A.21}
\end{equation}


\subsection*{Notes on the coefficient formulas}

The coefficients $B_j$ and $C_j$ in Secs.~A.1--A.3 depend on the nondegenerate spectral parameters of the DT. We first calculate $\kappa_j$, $\nu_j$, $\mathcal{L}_{jk}$, and $\mathcal{T}_{jk}$. We then obtain the Laurent coefficients $\ell_r$, $d_r$, $m_r$, and $n_r$ for each branch. Finally, we calculate $E_r$ and $J_r$ and substitute them into Eqs.~\eqref{eq:A.5}, \eqref{eq:A.9}, and \eqref{eq:A.13}.

The unregularized formulas require $\Delta\neq0$, $\Sigma\neq0$, and $\mu_j-\lambda\pm a\neq0$. The spectral-root conditions, $\Xi\neq0$, and spatial regularity conditions in the main text must also be satisfied.

The rogue-wave polynomials in Sec.~A.4 correspond to the special case $\gamma_0=0$. They do not represent the full family with arbitrary $\gamma_0$.

\begin{acknowledgments}
We express our sincere thanks to all the persons who have provided valuable suggestions to this paper.
This work is supported
by the National Natural Science Foundation of China under Grant No.12201622
and the Project Funded by China Postdoctoral Science Foundation under Grant No. 2024M753506.

\end{acknowledgments}

\end{document}